\documentclass[12pt,dvipsnames]{article}
\usepackage[top=80pt,bottom=85pt,left=85pt,right=85pt]{geometry}

\pdfoutput=1
\usepackage[utf8]{inputenc}
\usepackage[T1]{fontenc} 
\usepackage[english]{babel} 
\usepackage{braket}
\usepackage{textcomp}
\usepackage[dvipsnames]{xcolor} 
\usepackage{physics}
\usepackage{tabularx} 
\usepackage{ragged2e}
\usepackage{booktabs} 
\usepackage{rotating}
\usepackage{makecell,booktabs}
\usepackage{multirow} 
\usepackage{comment} 
\usepackage{bbm}
\usepackage{amsmath}
\usepackage{cite}
\usepackage[all]{xy}

\usepackage{tabularray}

\usepackage{cite}

\usepackage{tikz}
\usetikzlibrary{math} 
\usetikzlibrary{3d} 
\usepackage{tikz-3dplot}
\usepackage{tikz-cd} 
\usepackage{microtype}
\usepackage{amsthm}
\usepackage{mathrsfs} 
\usepackage[strict]{changepage}
\newcommand\scalemath[2]{\scalebox{#1}{\mbox{\ensuremath{\displaystyle #2}}}}

\tikzcdset{
  cells={font=\everymath\expandafter{\the\everymath\displaystyle}},
}

\newcommand{\xdownarrow}[1]{%
  {\left\downarrow\vbox to #1{}\right.\kern-\nulldelimiterspace}
}

\usepackage{amssymb} 
\usepackage{bbold}
\usepackage{subcaption} 
\DeclareCaptionFormat{custom}

\usepackage[pdftex,colorlinks=true]{hyperref} 
\hypersetup{urlcolor=RedOrange, citecolor=burntorange, linkcolor=OliveGreen}

\usepackage{float} 
\usepackage{todonotes}
\usepackage{pdflscape}

\usepackage{cleveref}
\makeatletter
\AddToHook{cmd/appendix/before}{\def\cref@section@alias{appendix}\def\cref@subsection@alias{appendix}}
\makeatother

\newcolumntype{E}{>{\hfil$}p{0.65cm}<{$\hfil}}

\newcolumntype{L}{>{\hfil$}p{16cm}<{$\hfil}}

\newcolumntype{D}{>{\hfil$}p{7.4cm}<{$\hfil}}
\newcolumntype{C}{>{\hfil$}p{3cm}<{$\hfil}}
\newcolumntype{P}{>{\hfil$}p{7.7cm}<{$\hfil}}
\newcolumntype{F}{>{\hfil$}p{5.7cm}<{$\hfil}}
\newcolumntype{S}{>{\hfil$}p{1.8cm}<{$\hfil}}
\newcolumntype{R}{>{\hfil$}p{5.2cm}<{$\hfil}}
\newcolumntype{U}{>{\hfil$}p{4.2cm}<{$\hfil}}
\newcolumntype{Q}{>{\hfil$}p{6.4cm}<{$\hfil}}
\newcolumntype{T}{>{\hfil$}p{1.9cm}<{$\hfil}}
\newcolumntype{V}{>{\hfil$}p{5.8cm}<{$\hfil}}
\newcolumntype{H}{>{\hfil$}p{1.8cm}<{$\hfil}}
\newcolumntype{A}{>{\hfil$}p{6cm}<{$\hfil}}
\newcolumntype{B}{>{\hfil$}p{2cm}<{$\hfil}}

\makeatletter
\newcommand\xleftrightarrow[2][]{%
  \ext@arrow 9999{\longleftrightarrowfill@}{#1}{#2}}
\newcommand\longleftrightarrowfill@{%
  \arrowfill@\leftarrow\relbar\rightarrow}
\makeatother

\DeclareMathOperator{\Irr}{Irr}

\DeclareMathOperator{\Spec}{Spec}
\DeclareMathOperator{\Gl}{GL}

\DeclareMathOperator{\SL}{SL}
\DeclareMathOperator{\SO}{SO}

\numberwithin{equation}{section}

\definecolor{burntorange}{rgb}{0.8, 0.33, 0.0}
\definecolor{cambridgeblue}{rgb}{0.64, 0.76, 0.68}
\definecolor{caribbeangreen}{rgb}{0.0, 0.8, 0.6}
\definecolor{celadon}{rgb}{0.67, 0.88, 0.69}
\definecolor{champagne}{rgb}{0.97, 0.91, 0.81}
\definecolor{cream}{rgb}{1.0, 0.99, 0.82}
\definecolor{cyan(process)}{rgb}{0.0, 0.72, 0.92}
\definecolor{brilliantlavender}{rgb}{0.96, 0.73, 1.0}
\definecolor{candypink}{rgb}{0.89, 0.44, 0.48}

\begin{document}

\begin{titlepage}

\vspace{-1cm}

\begin{center}

{\Huge {\bf 5d SCFTs from Untwisted Orbifolds}}

\vspace{0.5 cm}

{\Huge {\bf of the Conifold}}

\vspace{1cm}

{\Large  Darius Dramburg$^*$, Shani Nadir Meynet$^{\ddagger}$ \\
and Andrea Sangiovanni$^{\sharp,\dagger,**}$}

\vspace{1cm}

{\footnotesize\itshape
\begin{minipage}[c]{0.48\textwidth}\centering
$^{*}$ Kavli IPMU (WPI), UTIAS,\\ The University of Tokyo,\\ Kashiwa, Chiba 277-8583, Japan\\[0.2cm]
$^{\ddagger}$ Department of Physics and Astronomy,\\ University of Pennsylvania,\\ Philadelphia, PA 19104, USA
\end{minipage}\hfill
\begin{minipage}[c]{0.48\textwidth}\centering
$^{\sharp}$ Mathematics Institute, Uppsala University,\\ Box 480, SE-75106 Uppsala, Sweden\\[0.2cm]
$^{\dagger}$ Department of Physics and Astronomy,\\ Uppsala University,\\ Box 516, SE-75120 Uppsala, Sweden\\[0.2cm]
$^{**}$ Center for Geometry and Physics,\\ Uppsala University,\\ Box 516, SE-75120 Uppsala, Sweden
\end{minipage}\par}

\vspace{0.5cm}

{\footnotesize \tt  darius.dramburg@ipmu.jp  \hspace{1cm} smeynet@sas.upenn.edu \hspace{1cm} andrea.sangiovanni@math.uu.se}

\vskip 1cm
     	{\bf Abstract }
\vskip .1in

\end{center}

\noindent Orbifolds of the conifold by finite, generally non-abelian, groups provide a natural class of non-toric Calabi-Yau threefold singularities beyond orbifolds of $\mathbb{C}^3$. In this work we study the 5d SCFTs engineered by M-theory on orbifolds of the conifold by groups that preserve its Calabi-Yau structure and its two small resolutions, which we dub untwisted. In full generality, these groups lift to finite subgroups of $(U(1)_B\times SU(2)\times SU(2))/\mathbb{Z}_2$ acting on the conifold quiver, and we construct the corresponding BPS quivers through the Chan-Paton projection. The lift is not always faithful: in this case the quiver splits into disconnected components, and an abelian group may only admit non-abelian lifts. On the geometric side, we study the crepant resolutions of these orbifolds starting from the small resolution of the conifold, highlighting the differences with respect to the well-known cases of orbifolds of $\mathbb{C}^3$. In all the examples we consider, which include pure SYM theories with ADE gauge groups, the rank one Seiberg theories, and several other non-abelian orbifolds, the geometry agrees with the BPS quiver. Finally, we show that the anomaly coefficient of the one-form symmetry computed by the BPS quiver vanishes for all untwisted orbifolds with an isolated singularity.

\end{titlepage}

{
  \hypersetup{linkcolor=black, linktoc=all}
  \setcounter{tocdepth}{2}
  \tableofcontents
}
\newpage

\section{Introduction}

Geometric engineering in M-theory provides a dictionary between local Calabi-Yau threefold singularities and five-dimensional superconformal field theories (5d SCFTs) \cite{Seiberg:1996bd,Morrison:1996xf,Douglas:1996xp,Intriligator:1997pq,Katz:1996fh} (see \cite{Argyres:2022mnu} for a review of SCFTs in various dimensions). M-theory on a canonical threefold singularity $X$ \cite{reidyoungpersonsing} is conjectured to engineer a 5d SCFT \cite{Xie:2017pfl}, and a crepant resolution $\tilde{X}$ of $X$ encodes its main features: the compact divisors parametrize the Coulomb branch, the non-compact ones are associated with the flavor symmetry, and M2-branes wrapping holomorphic curves give rise to BPS particles \cite{Xie:2017pfl,DelZotto:2017pti,Jefferson:2017ahm,Jefferson:2018irk,Closset:2018bjz,Bhardwaj:2018vuu,Apruzzi:2019opn,Apruzzi:2019enx,Apruzzi:2019kgb,Closset:2020scj}. In recent years this dictionary has been extended to the generalized global symmetries of the 5d theory \cite{Gaiotto:2014kfa}, whose defect group and anomalies are read off from the geometry at the boundary $\partial X$ and are captured by a symmetry topological field theory (SymTFT) \cite{DelZotto:2015isa,Morrison:2020ool,Albertini:2020mdx,Bhardwaj:2020phs,Cvetic:2021sxm,Apruzzi:2021nmk,Apruzzi:2021vcu,DelZotto:2022fnw,DelZotto:2022joo,Heckman:2022muc,Apruzzi:2022rei,DelZotto:2024tae,Cvetic:2024dzu,Cvetic:2024frozen,DeMarco:2025pza,Banerjee:2026sym,Chakrabhavi:2026bbi,Hubner:2026cqt}.\footnote{We refer the reader to \cite{Sharpe:2015mja,McGreevy:2022oyu,Cordova:2022ruw,Freed:2022iao,Schafer-Nameki:2023jdn,Bhardwaj:2023kri,Brennan:2023mmt,Gomes:2023ahz,Shao:2023gho,Carqueville:2023jhb,Costa:2024wks} for recent reviews on generalized symmetries.}

This dictionary between geometric and field-theoretic data has been thoroughly explored for two classes of singularities. For toric singularities, the resolution and the 5d theory are encoded in toric polygons and five-brane webs \cite{Aharony:1997bh,Saxena:2019wuy,Bourget:2023wlb,Arguz:2026}. For orbifolds of type $\mathbb{C}^3/\Gamma$, with $\Gamma$ a finite subgroup of $SU(3)$, the McKay correspondence of Ito and Reid \cite{MR604577,Gonzalez1983,ItoReid,Ito1998McKayCA} identifies the crepant divisors with the conjugacy classes of $\Gamma$ of age one, and the generalized symmetries of the 5d theory can be computed from group-theoretic data \cite{Tian:2021cif,DelZotto:2022fnw,Cvetic:2022imb}. In both cases, an algebraic description of the 5d theory is provided by the BPS quiver of the theory placed on a circle, obtained from the quiver gauge theory of D-branes probing the singularity \cite{Douglas:1996sw,Alim:2011ae,Closset:2019juk,Duan:2020qjy,Bridgeland:2024saj}. For the $\mathbb{C}^3/\Gamma$ case this quiver corresponds to the McKay quiver of $\Gamma$, whose antisymmetrized adjacency matrix encodes the rank of the 5d theory, the rank of its flavor symmetry and its defect group \cite{Closset:2019juk,DelZotto:2022fnw}.

Beyond these two classes the understanding is less systematic. The study of non-toric singularities that are not orbifolds of $\mathbb{C}^3$ has so far focused on specific classes, such as isolated hypersurface and complete intersection singularities, as well as some families of non-toric non-complete intersections \cite{Closset:2020scj,Closset:2020afy,Closset:2021lwy,Mu:2023uws,DeMarco:2023irn,DeMarco:2025ugw,Bourget:2026ono,DeMarco:2026tnc,DelZotto:2026muu,Wang:2026hgz}, or compound Du Val singularities and their orbifolds \cite{Collinucci:2020jqd,Collinucci:2021ofd,Collinucci:2021wty,DeMarco:2021try,Collinucci:2022rii,DeMarco:2022dgh,Moleti,Dramburg:2025tlb}. A largely unexplored route to produce novel canonical threefolds, which serves as the core of this work, is to consider orbifolds of the conifold, i.e.\ the simplest toric singularity which is not an orbifold of $\mathbb{C}^3$. The orbifolds we consider are produced by finite groups which are in general non-abelian, so that the resulting threefolds are generically non-toric (and often also non-complete intersections). The study of D-branes at orbifolds of the conifold dates back to the early days of the AdS/CFT correspondence, mostly for abelian groups and from the point of view of the 4d gauge theory on D3-branes \cite{Uranga:1998vf,Gubser:1998ia,Morrison:1998cs,Oh:1999sk,Feng:2000pc,Berenstein:2000mb}. However, both tools described above are not applicable in this setting. On the geometric side, the conifold is itself singular, and the orbifold group acts on the Zariski tangent space $\mathbb{C}^4$ at its singular point, where the age underlying the McKay correspondence no longer clearly yields the relevant geometric information. On the quiver side, the quiver of the conifold has two nodes, the Chan-Paton projection requires two representations of the orbifold group, and the same geometric action can admit different lifts to the arrows of the quiver.

The aim of this work is to develop both sides of the dictionary for orbifolds of the conifold, and to use them to study the 5d SCFTs engineered by M-theory on these threefolds. We focus on the orbifolds whose action preserves the two small resolutions of the conifold, which we dub untwisted, and we leave the twisted ones, which exchange the two small resolutions, to a separate article.

\subsection*{Summary of results}
Our main results can be cast as follows:
\begin{itemize}
    \item We characterize the finite groups acting linearly on the conifold which preserve its holomorphic volume form and its two small resolutions, producing canonical threefolds that can be used as backgrounds for M-theory geometric engineering: up to conjugation, these are the finite subgroups of $\SO_4(\mathbb{C})$. On the conifold quiver, they lift to finite subgroups of:
    \begin{equation*}
     (U(1)_B\times SU(2)_L\times SU(2)_R)/\mathbb{Z}_2,    
    \end{equation*}
    which we classify by means of Goursat's lemma.
    \item We show that the lift of a geometric action to the quiver can be non-faithful, since the baryonic symmetry $U(1)_B$ and the central element $(-\mathbbm{1},-\mathbbm{1})$ of $SU(2)_L\times SU(2)_R$ act trivially on the geometry, but not on the quiver. In this case the BPS quiver obtained from the Chan-Paton projection splits into disconnected components, each describing the same geometry. An abelian group acting on the conifold can even admit only non-abelian lifts to the quiver: we argue that one such example, a $\mathbb{Z}_2^3$ orbifold, engineers Seiberg's rank-one $E_7$ theory. We also show that the quivers we obtain come from an NCCR of the singularity. 
    \item We study the crepant resolutions of the orbifolded conifold starting from the small resolution $\tilde{\mathcal{C}}$ of the ordinary conifold, which is smooth and on which every untwisted action is well defined, in order to extract data about the 5d SCFTs engineered by these threefolds. Near each of its fixed points the group acts linearly on a local chart $\mathbb{C}^3$, and the ages can be computed in each chart, in the same way as for $\mathbb{C}^3/\Gamma$ \cite{ItoReid,Tian:2021cif,DelZotto:2022fnw}. A difference with respect to the $\mathbb{C}^3/\Gamma$ case is that a single group element can fix two points of the exceptional curve, with different ages. Arranging the fixed components into sectors, we obtain the Betti numbers of the crepant resolution from the orbifold cohomology of the orbifolded conifold \cite{batyrev1996strong}, and hence we compute the rank $r$ of the Coulomb branch and the rank $f$ of the flavor symmetry of the 5d SCFT.
    \item We compare $r$ and $f$ with the values read off from the BPS quiver in a series of examples, which are: the binary polyhedral groups acting on a single doublet, which engineer pure SYM theories with ADE gauge groups; the $\mathbb{Z}_2^3$ orbifold above; a Goursat subgroup of $\hat{E}_6\times\hat{E}_6$, which engineers a rank-three theory; the diagonal Goursat subgroups, which engineer rank-zero theories on compound Du Val singularities; and several of Seiberg's rank-one $E_n$ theories. We find agreement in all cases, and we also detect the defect groups from the BPS quivers.
    \item We compute the anomalies of the one-form symmetry of the 5d SCFTs studied above by following the quiver approach laid down in \cite{Chakrabhavi:2026iku}, which extracts the combination of coefficients $\alpha = \beta+\gamma$ of the cubic anomaly and of the mixed anomaly with gravity from the matrix-valued Hilbert series of the quiver, and reproduces the relative $\eta$-invariants of the boundary geometry \cite{Cvetic:2025lat}. We show that $\alpha$ vanishes for every untwisted orbifold of the conifold with an isolated singularity, as a consequence of the fact that the conifold is a quadric hypersurface. Since $\alpha = 0$ does not by itself exclude anomalies, we also compute $\beta$ and $\gamma$ separately from the crepant resolution of the cone over $\mathbb{F}_0$, and we find that they are both non zero, but their value is unphysical, see \cref{sec: anomalies}, and thus the one-form symmetry is free of anomalies. As a by-product, we show that for orbifolds $\mathbb{C}^3/\Gamma$ with an isolated singularity the coefficient $\alpha$ is given by the pseudo-inverse of the antisymmetrized adjacency matrix of the BPS quiver, which therefore determines both the defect group and its anomaly.
\end{itemize}
All the quivers and defect groups of this work can be computed with the companion notebook \texttt{Conifold.ipynb}.

\subsection*{Outlook}
There are several directions that follow from this work and that we plan on addressing. The most natural is arguably the analysis of \textit{twisted} orbifolds, whose action exchanges the two nodes of the conifold quiver. It would also be interesting to explore the Higgs branch of the 5d SCFTs engineered here, shifting focus from the Coulomb branch analysis provided in this work, as well as the generalization of our philosophy to more general threefolds (such as other compound Du Val singularities) invariant under some orbifold action, which are due to produce many more classes of non-toric non-complete intersection threefolds. Finally, the analysis of the world-volume theories of D3-branes probing the threefolds constructed in this work would constitute an interesting setting for holographic and duality considerations.

\subsection*{Acknowledgments}
SNM would like to thank Jonathan J. Heckman and Max H\"ubner for discussions on related topics.
The research of AS is funded by the VR Centre for Geometry and Physics (VR grant No.\ 2022-06593) at Uppsala University. The work of DD is funded by the Swedish Foundation for International Cooperation in Research and Higher Education (STINT). The work of SNM is supported by DOE (HEP) Award DE-SC0013528, BSF grant 2022100, and partially by a University Research Foundation grant at the University of Pennsylvania. AI tools (Claude, Anthropic and Gemini, Google) have been employed to cross-check computations and revise the draft. The authors retain full responsibility for the entirety of the content of this work.

\subsection*{Outline}
We start in section~\ref{sec: automorphisms} by characterizing the finite groups acting on the conifold which preserve its volume form, distinguishing untwisted and twisted actions, and by classifying the untwisted actions on the conifold quiver. In section~\ref{sec: Chan-Paton} we review the Chan-Paton projection, extending it to the conifold as initial threefold, and we discuss the quivers obtained from non-faithful orbifolds. Section~\ref{sec: M-theory} contains the core of the geometric analysis: in section~\ref{sec: small resolution} we study the crepant resolutions of orbifolds of the conifold starting from its small resolution, and we derive the 5d SCFT data such as the Coulomb branch rank and flavor symmetry rank, while in sections~\ref{sec: ADE}--\ref{sec: Goursat} we apply it to a series of abelian and non-abelian examples, comparing the results with the BPS quivers. In section~\ref{sec: examples} we list the Goursat subgroups of products of binary polyhedral groups, we show that the diagonal ones engineer compound Du Val singularities, whose quivers are mass deformations of $\mathcal{N}=2$ quivers, and we present further examples, including Seiberg's rank-one theories and an orbifold with a non-trivial defect group. Finally, in section~\ref{sec: anomalies} we compute the anomalies of the one-form symmetry from the quiver.

\subsection*{Conventions}
We collect here a few of the conventions used throughout this work. We denote by $\mathcal{C}$ the conifold and by $A = (A_1,A_2)^T$ and $B = (B_1,B_2)^T$ the two doublets of bifundamental fields of its quiver. A finite group $\Gamma$ acts on the arrows through pairs $(L,R)$ of $2\times2$ matrices, which we call left and right matrices, as $A\to LA$ and $B\to RB$. We also denote by $\mathcal{K}\subseteq\Gamma$ the subgroup acting trivially on $\mathcal{C}$, by $\hat{\Gamma} = \Gamma/\mathcal{K}$ the group acting faithfully on $\mathcal{C}$, by $X = \mathcal{C}/\hat{\Gamma}$ the orbifolded threefold and by $\tilde{X}$ one of its crepant resolutions.

\section{From automorphisms of the conifold to automorphisms of the quiver and back}\label{sec: automorphisms}
In this section we discuss which group actions we consider throughout this work. Differently from the case of $\mathbb{C}^3/\Gamma$, there are two natural objects on which the orbifold group can act: the conifold geometry, and the quiver of D-branes probing it. Furthermore, for the same threefold, conifold geometry and the quiver will typically have different groups acting on them. We discuss both, starting from the geometry in section~\ref{sec: automorphisms conifold} and moving to the quiver in section~\ref{Sec: Untwisted orbifolds}.  

We show that both approaches describe the same threefolds. The group acting on the quiver can be larger than the one acting on the geometry, since some of its elements act trivially on the latter. This difference plays an important role in the rest of this work, and the examples of the following sections show how the two viewpoints are related.

\subsection{Automorphisms of the conifold}\label{sec: automorphisms conifold}
In this section we study group actions on the conifold, and we explain how to lift them to the quiver. We impose two natural conditions, which single out the finite subgroups of $\SO_4(\mathbb{C})$ and give rise to what we dub \textit{untwisted} orbifolds. Relaxing the second condition leads to a wider class of orbifolds, the \textit{twisted} ones, whose structure we outline in section~\ref{sec: twisted} without entering into details.

We denote by $\mathcal{C} = \Spec\,\mathbb{C}[\mathcal{C}]$ the conifold, where 
\begin{equation}
   \mathbb{C}[\mathcal{C}] = \mathbb{C}[x,y,z,w]/(xy-zw) 
\end{equation}
is its coordinate ring. It is convenient to arrange the coordinates into the matrix:
\begin{equation}\label{eq: M matrix}
    M = \begin{pmatrix} x & z \\ w & y \end{pmatrix}, \qquad \det M = xy-zw \equiv q\,,
\end{equation}
so that $\mathcal{C}$ is the locus of $2\times2$ matrices of rank at most one. Indeed, \eqref{eq: M matrix} provides the well-known matrix factorization of the conifold, which encodes its small crepant resolution \cite{Aspinwall:2010mw}. The conifold is a singular non-compact Calabi-Yau threefold, and its holomorphic volume form is given by the residue along $\mathcal{C}$:
\begin{equation}\label{eq: Omega}
    \Omega = \operatorname{Res}_{\mathcal{C}}\frac{\mathrm{d}x\wedge\mathrm{d}y\wedge\mathrm{d}z\wedge\mathrm{d}w}{q}\,.
\end{equation}

We now consider a finite group $G \leq \Gl_4(\mathbb{C})$ acting faithfully on $\mathbb{C}[\mathcal{C}]$ by linear transformations of the variables, which means that $G$ preserves the ideal generated by $q$ in $\mathbb{C}[x,y,z,w]$. We also require $G$ to satisfy the following two conditions:
\begin{enumerate}
    \item $G$ preserves the form $\Omega$, i.e.\ for every element $g \in G$ we have that $g (\Omega) = \Omega$;
    \item $G$ preserves the two rulings of the quadric surface $Q = \{q = 0\}\subset\mathbb{P}^3$, or equivalently the two small resolutions of $\mathcal{C}$.
\end{enumerate}
The first condition ensures that $\mathcal{C}/G$ is a singular Calabi-Yau threefold, whose holomorphic volume form is inherited from $\Omega$. The second one, instead, is not required by the Calabi-Yau property, and it selects the orbifolds whose action on the quiver does not permute its nodes. We now discuss the role of both conditions. \\

\indent Since we wish to study Calabi-Yau quotients, we need $\mathcal{C}/G$ to carry a nowhere-vanishing holomorphic three-form. Thanks to the first condition, the volume form $\Omega$ descends from $\mathcal{C}$ to $\mathcal{C}/G$. 
Concretely, every $g\in G$ maps the ideal $(q)$ to itself and acts linearly, and hence we get:
\begin{equation}
   g(q) = \sigma_g\,q  
\end{equation}
for some $\sigma_g \in \mathbb{C}^*$. Since $g$ rescales the four-form:
\begin{equation}
\mathrm{d}x\wedge\mathrm{d}y\wedge\mathrm{d}z\wedge\mathrm{d}w
\end{equation} by the determinant of $g$, eq.~\eqref{eq: Omega} gives:
\begin{equation}\label{eq: Omega transformation}
    \Omega\longmapsto\frac{\det(g)}{\sigma_g}\,\Omega\,.
\end{equation}
Therefore, $G$ preserves $\Omega$ if and only if $\det(g) = \sigma_g$ for every $g\in G$. In section~\ref{Sec: Untwisted orbifolds} we will see that the same factor controls the transformation of the superpotential of the conifold quiver: this condition thus also ensures that the superpotential is invariant under the orbifold action.

Notice that the condition that $G$ preserves $\Omega$ is strictly stronger than requiring that $\mathcal{C}/G$ is a Calabi-Yau threefold. As an example, consider the map
\begin{equation}\label{tau map}
   \tau \colon z \leftrightarrow w,
\end{equation}
that exchanges $z$ and $w$. The group $G = \langle \tau \rangle$ of order $2$ generated by $\tau$ does not preserve $\Omega$, because $\tau$ acts trivially on $q$ but has determinant $-1$. However, the invariants of $G$ are
\begin{equation}
   x, \quad y, \quad  s = z+w, \quad p = zw,
\end{equation}
subject to the relation $p = xy$. The invariant ring is thus freely generated by $x$, $y$ and $s$, and $\mathcal{C}/G \cong \mathbb{C}^3$. This is clearly a Calabi-Yau threefold, but since $\tau$ maps $\Omega$ to $-\Omega$, the Calabi-Yau structure of $\mathbb{C}^3$ is not inherited from the conifold. Notice that $\tau$ fixes pointwise the divisor $\mathcal{C}\cap\{z = w\} = \{xy = z^2\}$, which makes it a pseudo-reflection of $\mathcal{C}$. As we now show, this is not a coincidence.\\

\indent One may expect that we should also exclude pseudo-reflections, namely the elements $1\neq g\in G$ whose fixed locus
\begin{equation}
  \mathcal{C}^g = \{ x \in \mathcal{C} \mid g(x) = x\}
\end{equation}
contains an irreducible divisor of $\mathcal{C}$. This is not necessary, since preserving the volume form already excludes them. To see this, suppose that $\mathcal{C}^g$ contains an irreducible divisor $\mathcal{D}$. Then $g$ fixes a generic point $p\in\mathcal{D}$, which is smooth both on $\mathcal{D}$ and on $\mathcal{C}$, since the only singular point of $\mathcal{C}$ is the origin. At the point $p$, $g$ acts linearly on the three-dimensional tangent space $T_p(\mathcal{C})$, and it fixes the two-dimensional subspace $T_p(\mathcal{D})$. Its eigenvalues are therefore $(1,1,\varepsilon)$ for some root of unity $\varepsilon$. We must have $\varepsilon\neq1$, since otherwise $g$ would act trivially on $T_p(\mathcal{C})$, and hence on all of $\mathcal{C}$. But $\varepsilon$ is the determinant of $g$ on $T_p(\mathcal{C})$, namely the scalar by which $g$ acts on $\Omega$, and therefore $g$ does not preserve $\Omega$.

The reader familiar with Watanabe's theorem \cite{watanabe1974GorensteinI} may notice the following analogy. According to this theorem, the holomorphic $n$-form $\mathrm{d}x_1 \wedge \ldots \wedge \mathrm{d}x_n$ on $\mathbb{C}^n$ descends to $\mathbb{C}^n/G$ if $G \leq \SL_n(\mathbb{C})$. If $G$ preserves this form, then $G$ cannot contain pseudo-reflections, because otherwise the unique non-trivial eigenvalue of such a pseudo-reflection $1 \neq g \in G$ would show that $\det(g) \neq 1$. 

Note however that the converse implication, i.e.\ that $\mathbb{C}^n/G$ being Calabi-Yau implies that $G \leq \SL_n(\mathbb{C})$, \emph{does require} that $G$ contains no pseudo-reflections, and the same is true in the case of the conifold. \\

\indent We now turn to the second condition, which concerns the two rulings of the quadric. Recall that $\mathcal{C}$ is the affine cone over the quadric surface $Q\subset\mathbb{P}^3$. The points of $Q$ are the matrices~\eqref{eq: M matrix} of rank one, which can be written as $M = uv^T$, with $u,v\in\mathbb{C}^2\setminus\{0\}$ defined up to the $\mathbb{C}^*$ action:
\begin{equation}\label{mu action}
 (u,v)\to(\mu u,\mu^{-1}v), \mu\in\mathbb{C}^*.   
\end{equation}
Hence $Q\cong\mathbb{P}^1\times\mathbb{P}^1$, with $[M]\mapsto([u],[v])$. Fixing $[u]$, i.e.\ the image of $M$, and letting $v$ vary, one obtains a line in $Q$, and the lines obtained in this way form the first ruling of $Q$. Fixing instead $[v]$, which determines the kernel of $M$, one obtains the second ruling. Every linear automorphism of $Q$ either preserves the two families of lines or exchanges them.

The data of the two small resolutions of $\mathcal{C}$ is equivalent to the two rulings: the exceptional $\mathbb{P}^1$ of the resolution $\tilde{\mathcal{C}}_+$ is parametrized by $[u]$, while that of $\tilde{\mathcal{C}}_-$ is parametrized by $[v]$, and the two resolutions are related by a flop. In the gauged linear sigma model description of section~\ref{sec: small resolution}, they correspond to opposite signs of the FI parameter $\zeta$. An element preserving the rulings acts on $[u]$ and $[v]$ separately; on the contrary, an element exchanging the rulings maps $\tilde{\mathcal{C}}_+$ to $\tilde{\mathcal{C}}_-$. On the quiver, this is the difference between actions that fix its two nodes and actions that exchange them. For instance, the element $i\tau$, which acts as
\begin{equation}\label{i tau}
    i\tau:\quad (x,y,z,w)\mapsto(ix,iy,iw,iz),
\end{equation}
fixes only the origin and preserves $\Omega$, since $\sigma = -1$ and $\det(i\tau) = -1$. Thus, it satisfies the first condition, and $\mathcal{C}/\langle i\tau\rangle$ is a perfectly good Calabi-Yau orbifold. However, $i\tau$ exchanges the two rulings, and we do not consider such actions in the rest of this work.\\

\indent Under the two conditions above, the orbifold group $G$ is conjugate to a finite subgroup of $\SO_4(\mathbb{C})$. The conjugation stems from our choice of equation for the conifold. Indeed, $q = xy-zw$ is a nondegenerate quadratic form on $\mathbb{C}^4$, whereas $\operatorname{O}_4(\mathbb{C})$ usually refers to the standard form $x^2+y^2+z^2+w^2$. Since all nondegenerate quadratic forms over $\mathbb{C}$ are equivalent, the two orthogonal groups are conjugate, and in what follows we denote by $\operatorname{O}(q)$ the one preserving $q$, and by:
\begin{equation}
 \SO(q) = \{g\in\operatorname{O}(q)\mid\det g = 1\}
\end{equation}
its subgroup conjugate to $\SO_4(\mathbb{C})$.

We now show that $G\leq\SO(q)$. Since $g(q) = \sigma_g\,q$, every $g\in G$ belongs to:
\begin{equation}
   \mathbb{C}^*\operatorname{O}(q) \subseteq \operatorname{GL}_4(\mathbb{C}),  
\end{equation}
and we can (non-uniquely) write $g = \lambda_g g'$, with $g'\in\operatorname{O}(q)$ and $\lambda_g^2 = \sigma_g$. Recall that by eq.~\eqref{eq: Omega transformation}, the invariance of $\Omega$ reads as:
\begin{equation}\label{eq: CY lambda}
    1 = \frac{\det(g)}{\sigma_g} = \frac{\lambda_g^4\det(g')}{\lambda_g^2} = \lambda_g^2\det(g') = \sigma_g \det(g') \,.
\end{equation}
Since $g'\in\operatorname{O}(q)$, we have either $\det(g') = 1$ or $\det(g') = -1$. In the first case $\lambda_g = \pm1$, and since $-\mathbbm{1}\in\SO(q)$ in four dimensions, we conclude that $g = \pm g'\in\SO(q)$. In the second case, $\det(g') = -1$ means that $g'$ lies in the non-identity component of $\operatorname{O}(q)$ and therefore exchanges the two rulings of the quadric. Since the scalar $\lambda_g$ acts trivially on the projective quadric, $g = \lambda_g g'$ also exchanges the two rulings, which is excluded by the second condition (imposing in addition the invariance of $\Omega$ would force $\lambda_g = \pm i$, leading to the twisted orbifolds discussed in section~\ref{sec: twisted}.)

Conversely, every finite subgroup of $\SO(q)$ satisfies the two conditions above. Indeed, $\SO(q)$ is connected and therefore preserves the two rulings, and it preserves the volume form by construction. \\

\indent We now lift these actions to the quiver, using the standard double covering of $\SO_4(\mathbb{C})$ by $\SL_2(\mathbb{C})\times\SL_2(\mathbb{C})$. In terms of the matrix~\eqref{eq: M matrix}, the group $\SL_2(\mathbb{C})\times\SL_2(\mathbb{C})$ acts on the conifold as:
\begin{equation}\label{eq: SL2xSL2 action}
    (L,R)\colon\ M\longmapsto L\,M\,R^T,
\end{equation}
which preserves $\det M$. This gives a projection:
\begin{equation}
\varphi\colon\SL_2(\mathbb{C})\times\SL_2(\mathbb{C})\to\SO(q),  
\end{equation}
whose kernel is:
\begin{equation}
    \{(\mathbbm{1},\mathbbm{1}),(-\mathbbm{1},-\mathbbm{1})\}\cong\mathbb{Z}_2.
\end{equation}
Thus, for any finite subgroup $G\leq\SO(q)$, the preimage $\varphi^{-1}(G)$ is a finite subgroup of $\SL_2(\mathbb{C})\times\SL_2(\mathbb{C})$ of order $2|G|$.

The matrix factorization $M = AB^T$, which we review in section~\ref{Sec: Untwisted orbifolds}, allows us to lift the action of $\varphi^{-1}(G)$ to the arrows of the conifold quiver, as $A\to LA$ and $B\to RB$. Notice that such a lift is not unique: $\varphi^{-1}(G)$ always contains the element $(-\mathbbm{1},-\mathbbm{1})$, which acts trivially on $\mathcal{C}$ but flips the sign of all the arrows. In section~\ref{sec: unfaithful orbifolds} we show that such a trivially acting element makes the orbifold quiver split into disconnected components. Whenever the extension 
\begin{equation}
    \mathbb{Z}_2\to\varphi^{-1}(G)\to G
\end{equation} 
splits, one can instead lift $G$ to a subgroup of $\varphi^{-1}(G)$ isomorphic to $G$, which yields a connected quiver\footnote{\label{foot: rescaled lift}A faithful lift can exist even when the extension does not split, since the lifts can also be rescaled by the baryonic symmetry of section~\ref{Sec: Untwisted orbifolds} given by $(L,R)\to(tL,t^{-1}R)$, which leaves the action on $\mathcal{C}$ unchanged. For instance, the $\mathbb{Z}_2$ generated by $(x,y,z,w)\mapsto(-x,-y,z,w)$ has lifts $\pm(I,I)$, with $I = \mathrm{diag}(i,-i)$, which both square to $(-\mathbbm{1},-\mathbbm{1})$, and the extension does not split. Nevertheless, the rescaled lift $(iI,-iI)$ acts on $(A_1,A_2,B_1,B_2)$ with signs $(-1,1,1,-1)$: it has order two, and it acts faithfully on the arrows. In section~\ref{sec: E7 Seiberg} we discuss an example in which no faithful lift exists, even allowing for this rescaling.}. The orbifolds that we will examine in section~\ref{sec: ADE} admit a faithful lift, while the one presented in section~\ref{sec: E7 Seiberg} does not. As we have mentioned, in the rest of this work we denote by $\Gamma$ the group acting on the arrows of the quiver, and by $\hat{\Gamma}$ its image acting on the geometry, which plays the role of $G$ discussed above. As we show in section~\ref{Sec: Untwisted orbifolds}, $\Gamma$ may also contain elements of the baryonic symmetry~\eqref{barionic U1}, which act trivially on the geometry and enlarge the kernel of the map $\Gamma\to\hat{\Gamma}$.

\subsection{A note on twisted orbifolds}\label{sec: twisted}

We can now investigate what happens when we relax the second condition, and consider groups $G$ satisfying only the first, so that $\mathcal{C}/G$ is still a singular Calabi-Yau threefold, but where the orbifold action can act non-trivially on the two small resolutions, exchanging them. We call the resulting orbifolds \textit{twisted}, and their action on the quiver exchanges its two nodes, as we show below. The full study of twisted orbifolds will be the subject of a separate work, and here we only explain how they fit into the context reviewed above.

We start by identifying the elements that exchange the two rulings of the conifold threefold. Recall that every $g\in G$ lies in $\mathbb{C}^*\operatorname{O}(q)$, and that we wrote $g = \lambda_g g'$ with $g'\in\operatorname{O}(q)$. The orthogonal group has two connected components, $\SO(q)$ and $\tau\SO(q)$, where $\tau$ is any element with $\det(\tau) = -1$. A suitable choice is the exchange $\tau\colon z\leftrightarrow w$ that we used above, which preserves $q$ and acts on the matrix~\eqref{eq: M matrix} as the transposition $M\mapsto M^T$. On a matrix of rank one, the transposition acts as $uv^T\mapsto vu^T$ and exchanges $[u]$ with $[v]$, i.e.\ the two factors of $Q$, that we defined below \eqref{mu action}. Thus, $\tau$ exchanges the two rulings. On the other hand, $\SO(q)$ is connected, and it must act trivially on the discrete set formed by the two rulings. Therefore, the elements of $\SO(q)$ preserve the two rulings, while all the elements of $\tau\SO(q)$ swap them.

We then impose the Calabi-Yau condition. For $\det(g') = -1$, eq.~\eqref{eq: CY lambda} requires $\lambda_g = \pm i$, and using $-\mathbbm{1}\in\SO(q)$ we conclude that $g\in i\tau\SO(q)$. The simplest example is the element $i\tau$ discussed in \eqref{i tau}, which fixes only the origin. Taking both components together, the linear automorphisms of $\mathcal{C}$ preserving $\Omega$ form the group:
\begin{equation}\label{eq: twisted group}
    \SO(q)\cup i\tau\SO(q)\,,
\end{equation}
given by the kernel of the homomorphism $g\mapsto\det(g)/\sigma_g$ on $\mathbb{C}^*\operatorname{O}(q)$. Its elements are untwisted or twisted depending on whether they are contained in the first or in the second component.

Twisted elements make the analysis of the corresponding orbifolds different from the one carried out in the rest of this work, both on the geometric and on the quiver side. Geometrically, a twisted element maps the small resolution $\tilde{\mathcal{C}}_+$ to $\tilde{\mathcal{C}}_-$, i.e.\ it flips the sign of the FI parameter $\zeta$. Hence, it does not act on either small resolution, and the method of section~\ref{sec: small resolution}, which studies the crepant resolution of $\mathcal{C}/G$ from a $G$-equivariant small resolution of $\mathcal{C}$, does not apply directly. On the quiver side, the factorization $M = AB^T$ gives $M^T = BA^T$, so that $\tau$ exchanges the doublets $A$ and $B$, and hence the two nodes of the conifold quiver. This is consistent with the action on the resolutions, since the FI parameters of the two nodes are opposite, $(\zeta_1,\zeta_2) = (\zeta,-\zeta)$, and exchanging the nodes flips the sign of $\zeta$. As for $\SO(q)$, the lift to the quiver is obtained by covering the group~\eqref{eq: twisted group}, and the elements of $i\tau\SO(q)$ combine a transformation of the doublets with the exchange of the two nodes. We leave the detailed analysis of this kind of transformations to future work.

\subsection{Automorphisms of the quiver}\label{Sec: Untwisted orbifolds}
We now take the opposite approach to the previous section, and consider which groups can act on the quiver of D-branes probing the conifold. Of course we will impose the analogue of the conditions from before on the quiver level. 

Recall that the conifold is the threefold:
\begin{equation}\label{conifold threefold}
    \mathcal{C}\colon\quad xy = zw\,,\quad\subset\mathbb{C}^4,
\end{equation}
which can be written as $\det M = 0$, with $M$ the mesonic matrix:
\begin{equation}\label{conifold MF}
    M = \begin{pmatrix} x & z \\ w & y \end{pmatrix} = \begin{pmatrix} A_1 B_1 & A_1 B_2 \\ A_2 B_1 & A_2 B_2 \end{pmatrix} = A B^T,
\end{equation}
where $A = (A_1,A_2)^T$ and $B = (B_1,B_2)^T$ are the two doublets of bifundamental fields of the conifold quiver \cite{Klebanov:1998hh}. The quiver has two nodes, with the arrows $A_i$ going from node $1$ to node $2$ and the arrows $B_i$ going from node $2$ to node $1$, and its superpotential reads:
\begin{equation}\label{eq: conifold W}
    W = \frac{1}{2}\,\epsilon^{ij}\epsilon^{kl}\,\mathrm{tr}\left(A_iB_kA_jB_l\right) = \mathrm{tr}\left(A_1B_1A_2B_2 - A_1B_2A_2B_1\right).
\end{equation}
Untwisted orbifold actions as before correspond to linear transformations of the doublets $A$ and $B$ that do not exchange the two nodes, so we now impose this condition. Since every action of a finite group can be made unitary, we can implement such an action by matrices $L,R\in U(2)$:
\begin{equation}\label{eq: LR action}
    A\to LA\,,\qquad B\to RB\,,
\end{equation}
which act on the mesonic matrix as $M\to LMR^T$. The superpotential~\eqref{eq: conifold W} transforms as: 
\begin{equation}
   W\to\det(L)\det(R)\,W. 
\end{equation}
We require now that this scaling of $W$ is trivial, which is the quiver analogue of the first condition from before. Indeed, on the geometry, the action
\begin{equation}
  M\to LMR^T   
\end{equation}
rescales $q = \det M$ by $\sigma$, which is defined as:
\begin{equation}
  \sigma= \det(L)\det(R).   
\end{equation}
The four-form $\mathrm{d}x\wedge\mathrm{d}y\wedge\mathrm{d}z\wedge\mathrm{d}w$ is also rescaled by $\sigma^2$, so that by eq.~\eqref{eq: Omega transformation} the holomorphic three-form transforms with the same factor:
\begin{equation}
    \Omega\to\det(L)\det(R)\,\Omega.
\end{equation}
Both the invariance of the superpotential and the Calabi-Yau condition thus impose:
\begin{equation}\label{eq: CY condition}
    \det(L)\det(R) = 1\,.
\end{equation}
Therefore, the maximal group acting untwistedly on the quiver and preserving the Calabi-Yau condition is:
\begin{equation}
    G_{\text{max}} = \left\{(L,R)\in U(2)\times U(2)\ \middle|\ \det(L)\det(R) = 1\right\}.
\end{equation}

We now show that, at the level of the conifold, this gives back the finite subgroups of $\SO_4(\mathbb{C})$ found in section~\ref{sec: automorphisms conifold}. Since $\det(L)\det(R) = 1$, we have that $\det (L) = \det (R)^{-1}$. We then factor out the determinant, i.e. we write:
\begin{equation}
 L_0 =  \det (L) ^{-\frac{1}{2}}  L,\quad\quad R_0 = \det (R)^{-\frac{1}{2}} R.    
\end{equation}
Note that this involves choosing a square root of $\det(L)$. Then $L_0$ and $R_0$ have unit determinant, and every element of $G_{\text{max}}$ can be written as:
\begin{equation}\label{eq: LR decomposition}
    (L,R) = \left( \det (L)^{\frac{1}{2}} L_0,\, \det (R)^{\frac{1}{2}} R_0\right),\qquad L_0,\,R_0\in SU(2)\,.
\end{equation}
The determinants are simply non-zero scalars, i.e.\ values in $U(1)$. Hence, $G_{\text{max}}$ is generated by the baryonic symmetry $U(1)_B$, with $t \in U(1)_B$ acting as
\begin{equation}\label{barionic U1}
  t \cdot  (A,B)\to( t A, t^{-1} B),
\end{equation}
and by the two flavor groups $SU(2)_L\times SU(2)_R$. However, having to choose a square root has introduced some redundancy, because we could also use $-(\det (L))^\frac{1}{2}$ instead of $\det (L )^\frac{1}{2}$. Equivalently, an element
\begin{equation}
  (t,L_0,R_0)\in U(1)_B\times SU(2)_L\times SU(2)_R   
\end{equation}
acts trivially on the doublets if and only if $L_0 = t^{-1}\mathbbm{1}$ and $R_0 = t\,\mathbbm{1}$, which requires $t = \pm1$. The kernel of the map to $G_{\text{max}}$ is thus generated by
\begin{equation}
    (-1,-\mathbbm{1},-\mathbbm{1})\in U(1)_B\times SU(2)_L\times SU(2)_R\,,
\end{equation}
and therefore we see that the maximal subgroup acting on the quiver is:
\begin{equation}
    G_{\text{max}}\cong\frac{U(1)_B\times SU(2)_L\times SU(2)_R}{\mathbb{Z}_2}\,.
\end{equation}
Notice that $U(1)_B$ acts trivially on the mesons, and the group acting on the geometry is:
\begin{equation}
    G_{\text{max}}/U(1)_B\cong\frac{SU(2)_L\times SU(2)_R}{\mathbb{Z}_2}\cong SO(4)\,,
\end{equation}
in agreement with section~\ref{sec: automorphisms conifold}.\\

We can now explore the observation that an untwisted orbifold of the conifold is specified by a finite subgroup $\Gamma\subset G_{\text{max}}$. As is well-known, the finite subgroups of $SU(2)$ are the cyclic groups $\mathbb{Z}_n$ and the binary polyhedral groups $\hat{D}_n$, $\hat{E}_6$, $\hat{E}_7$, $\hat{E}_8$, labeled by the corresponding ADE algebras through the McKay correspondence, while the finite subgroups of $U(1)$ are cyclic. The classification of $\Gamma$ thus boils down to the classification of the finite subgroups of products of these groups, modulo the $\mathbb{Z}_2$ quotient above. The main tool is Goursat's lemma \cite{goursat1889substitutions}: a subgroup of a direct product $G_1\times G_2$ is uniquely determined by a subgroup $H_1\subseteq G_1$, a subgroup $H_2\subseteq G_2$, normal subgroups $N_1\trianglelefteq H_1$ and $N_2\trianglelefteq H_2$, and an isomorphism:
\begin{equation}
  \phi\colon H_1/N_1\to H_2/N_2.   
\end{equation}
The corresponding subgroup is the pullback of the graph of $\phi$:
\begin{equation}\label{eq: Goursat}
    \Gamma = \left\{(h_1,h_2)\in H_1\times H_2\ \middle|\ \phi(h_1N_1) = h_2N_2\right\}.
\end{equation}
Applied to $SU(2)_L\times SU(2)_R$, Goursat's lemma tells us that the finite subgroups are the so-called \textit{Goursat groups}, obtained by pairing two ADE groups $H_L$ and $H_R$ sharing a common quotient, glued along an isomorphism between the quotients. One can then apply the lemma again between the selected Goursat subgroup of $G_1 \times G_2$ and a cyclic subgroup of $U(1)_B$, thus accounting for all possible groups acting on the conifold. In what follows we denote by $\mathcal{K} = \Gamma\cap U(1)_B$ the subgroup of $\Gamma$ acting trivially on the geometry, and by $\hat{\Gamma} = \Gamma/\mathcal{K}$ the group acting faithfully on $\mathcal{C}$.

\section{McKay correspondence from Chan-Paton analysis}\label{sec: Chan-Paton}

In this section we review how the quiver gauge theory of an orbifold is obtained from the one of its parent geometry by means of the Chan-Paton projection \cite{Douglas:1996sw,Douglas:1997de,Lawrence:1998ja,Kachru:1998ys}. From an algebraic viewpoint, the construction of the quiver associated with an orbifold of the conifold can be extracted through a modified version of the McKay correspondence \cite{MR604577,Gonzalez1983} based on the skew group algebra of the path algebra with potential \cite{ReitenRiedtmann:1985,Demonet:2010}, i.e.\ producing a skewed quiver and potential. Physically, this algebraic procedure directly translates into the invariant projection on the Chan-Paton factors of the probing D-branes \cite{Feng:2000pc,Berenstein:2000mb}.

The resulting quivers admit two distinct physical interpretations. On the one hand, they describe the 4d $\mathcal{N}=1$ world-volume gauge theory of D3-branes probing the singularity. On the other hand, their dimensional reduction to one dimension yields the BPS quiver of the 5d theory engineered by M-theory on the same Calabi-Yau threefold, compactified on a circle \cite{Closset:2019juk,Duan:2020qjy}. In the following we analyze BPS quivers via the field-theoretic Chan-Paton approach, which allows us to obtain the quiver and its superpotential directly in terms of the brane gauge theory.

We first review the construction for $\mathbb{C}^3/\Gamma$, and then extend it to the conifold, whose quiver has two nodes and therefore requires two Chan-Paton representations. Finally, we discuss what happens when a subgroup of the orbifold action acts trivially on the geometry. We will explore the BPS quiver interpretation in section~\ref{sec: M-theory}, and the 4d gauge theory on D3-branes in section~\ref{sec: anomalies}.

\subsection{General setup}

Consider a stack of D-branes probing the threefold geometry before any orbifold action is implemented, with gauge group $U(n)$ and fields $\Phi$ in the adjoint representation, which can carry an additional index upon which the isometries of the geometry act. In order to describe the orbifold by the group $\Gamma$, one considers the branes along with their images on the covering space, and considers the action of $\Gamma$ both on the Chan-Paton space $\mathcal{V}\cong\mathbb{C}^n$, via a representation $\gamma$, and on the fields, through their geometric representation $\rho_\Phi$. The fields of the orbifolded theory are then those which are invariant under the combined action given by:
\begin{equation}\label{eq: CP projection}
    \gamma(g)^{-1}\,\Phi\,\gamma(g) = \rho_\Phi(g)\,\Phi\,,\qquad\forall\,g\in\Gamma\,,
\end{equation}
where $\rho_\Phi(g)$ acts on the (suppressed) geometric index of $\Phi$. Decomposing the Chan-Paton space into irreducible representations $\rho_i$ of $\Gamma$,
\begin{equation}
    \mathcal{V} = \bigoplus_i\rho_i\otimes\mathbb{C}^{N_i}\,,
\end{equation}
the gauge group is broken to $\prod_iU(N_i)$, and each field $\Phi$ splits into bifundamental blocks $\Phi_{ij}$. In our conventions the block $\Phi_{ij}$ transforms in the representation $(\mathbf{N}_i,\overline{\mathbf{N}}_j)$, and is drawn as an arrow from node $i$ to node $j$. The number of such arrows equals the multiplicity of $\rho_j$ in $\rho_i\otimes\rho_\Phi$:
\begin{equation}\label{eq: McKay rule}
    \rho_i\otimes\rho_\Phi = \bigoplus_j a^{\Phi}_{ij}\,\rho_j\,,
\end{equation}
i.e.\ the quiver is the McKay quiver of $\Gamma$ with respect to $\rho_\Phi$. The superpotential of the orbifold theory can be retrieved by plugging the projected fields into the superpotential of the parent theory and tracing over the Chan-Paton indices. Choosing $\gamma$ to be $N$ copies of the regular representation, i.e.\ $N_i = N\dim\rho_i$, describes $N$ branes which can move away from the singular point, while other choices of ranks describe fractional branes.

\subsection{Orbifolds of $\mathbb{C}^3$}

As a warm-up, let us consider D3-branes probing  the threefold $\mathbb{C}^3/\mathbb{Z}_n$, where the generator $g$ of $\mathbb{Z}_n\subset SU(3)$ acts on the coordinates of $\mathbb{C}^3$ as $(\omega^a,\omega^b,\omega^c)$, with:
\begin{equation}
  \omega = e^{2\pi i/n},\quad\quad a+b+c = 0\mod n,   
\end{equation}
which ensures that the quotient is Calabi-Yau. The parent theory is the $\mathcal{N}=4$ super Yang-Mills theory on $nN$ D3-branes, whose fields are the vector multiplet $V$ and three adjoint chiral multiplets $X,Y,Z$, with superpotential:
\begin{equation}\label{eq: N=4 W}
    W = \mathrm{tr}\,X[Y,Z]\,.
\end{equation}
The projection~\eqref{eq: CP projection} for the generator, with $\gamma = \gamma(g)$, reads:
\begin{equation}
    \gamma^{-1}V\gamma = V\,,\quad\gamma^{-1}X\gamma = \omega^aX\,,\quad\gamma^{-1}Y\gamma = \omega^bY\,,\quad\gamma^{-1}Z\gamma = \omega^cZ\,,
\end{equation}
where $\gamma$ is given by $N$ copies of the regular representation of $\mathbb{Z}_n$.

\begin{figure}[H]
    \centering
    \scalemath{0.85}{
    \begin{tikzpicture}[
        gauge/.style={circle, draw, minimum size=7.5mm, inner sep=1pt, thick},
        arr/.style={->, thick, >=stealth},
        lab/.style={font=\small, inner sep=2pt}
    ]
    \def\rad{2.8}
    \node[gauge] (1) at (90:\rad)  {$1$};
    \node[gauge] (2) at (-30:\rad) {$2$};
    \node[gauge] (3) at (210:\rad) {$3$};
    \draw[arr] (1) to[bend left=14] node[lab, auto] {$X_{12}$} (2);
    \draw[arr] (2) to[bend left=14] node[lab, auto] {$X_{23}$} (3);
    \draw[arr] (3) to[bend left=14] node[lab, auto] {$X_{31}$} (1);
    \draw[arr] (1) to[bend left=14] node[lab, auto] {$Y_{13}$} (3);
    \draw[arr] (3) to[bend left=14] node[lab, auto] {$Y_{32}$} (2);
    \draw[arr] (2) to[bend left=14] node[lab, auto] {$Y_{21}$} (1);
    \draw[arr] (1) to[out=60, in=120, looseness=7] node[lab, above] {$Z_{11}$} (1);
    \draw[arr] (2) to[out=-60, in=0, looseness=7] node[lab, below right] {$Z_{22}$} (2);
    \draw[arr] (3) to[out=180, in=240, looseness=7] node[lab, below left] {$Z_{33}$} (3);
    \end{tikzpicture}
    }
    \caption{Quiver for the $\mathbb{C}^3/\mathbb{Z}_3$ orbifold with action $(1,2,0)$. The block $\Phi_{ij}$ is drawn as an arrow from node $i$ to node $j$.}
    \label{fig: C3Z3 quiver}
\end{figure}
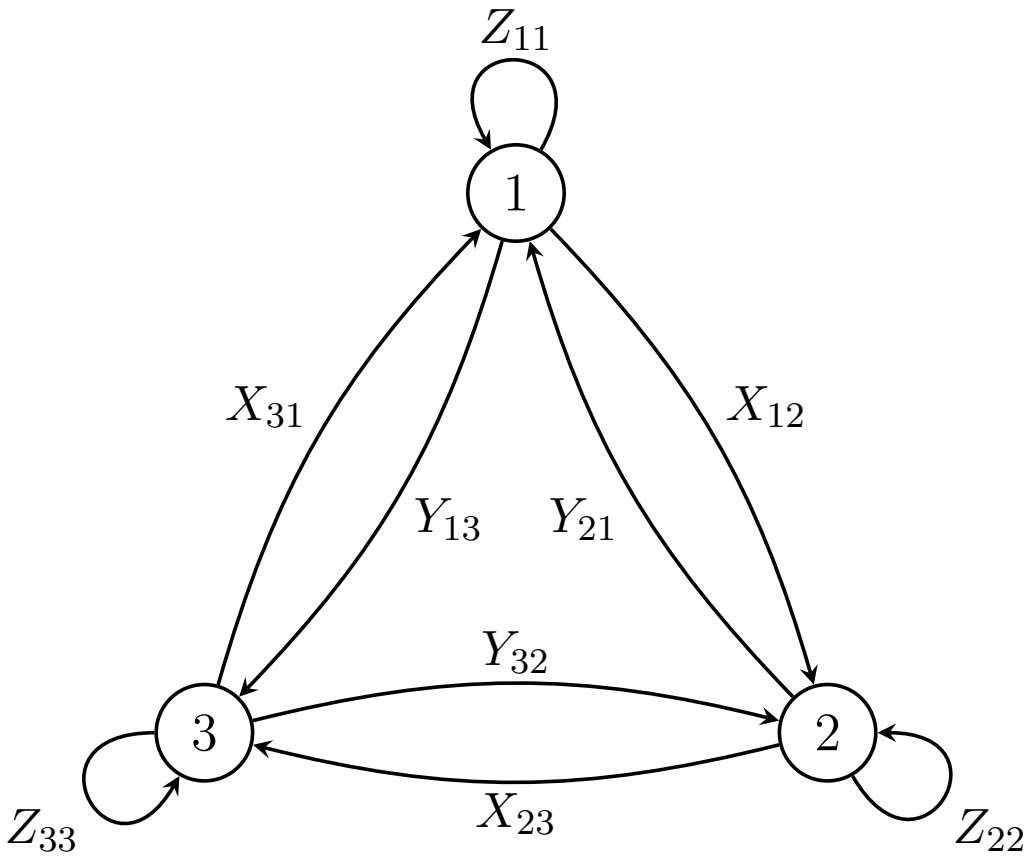

Consider for example $\mathbb{C}^3/\mathbb{Z}_3$ with $(a,b,c) = (1,2,0)$ and:
\begin{equation}
  \gamma = \mathrm{diag}(1,\omega,\omega^2)\otimes\mathbbm{1}_N. 
\end{equation} 
Since
\begin{equation}
    (\gamma^{-1}\Phi\gamma)_{ij} = \omega^{j-i}\Phi_{ij},
\end{equation}
the block $X_{ij}$ survives if and only if $j = i+1\mod3$, the block $Y_{ij}$ if and only if $j = i+2\mod 3$, while $V$ and $Z$ are block-diagonal. The fields of the orbifold theory are then:
\begin{equation}\label{eq:orbi_mat}
\begin{split}
    &V = \begin{pmatrix} V_{11} & 0 & 0 \\ 0 & V_{22} & 0 \\ 0 & 0 & V_{33}\end{pmatrix},\quad X = \begin{pmatrix} 0 & X_{12} & 0 \\ 0 & 0 & X_{23} \\ X_{31} & 0 & 0\end{pmatrix},\\
    &Y = \begin{pmatrix} 0 & 0 & Y_{13} \\ Y_{21} & 0 & 0 \\ 0 & Y_{32} & 0\end{pmatrix},\quad Z = \begin{pmatrix} Z_{11} & 0 & 0 \\ 0 & Z_{22} & 0 \\ 0 & 0 & Z_{33}\end{pmatrix},
\end{split}
\end{equation}
where each block is an $N\times N$ matrix. The gauge group is $U(N)^3$, and the quiver is depicted in figure~\ref{fig: C3Z3 quiver}. Plugging~\eqref{eq:orbi_mat} into~\eqref{eq: N=4 W} we obtain the superpotential of the orbifold theory:
\begin{equation}
    W = \sum_{i=1}^3\mathrm{tr}\left[Z_{ii}\left(X_{i,i+1}Y_{i+1,i} - Y_{i,i-1}X_{i-1,i}\right)\right],
\end{equation}
where the indices are understood modulo 3. As expected for $c = 0$, this is the $\mathcal{N}=2$ quiver gauge theory of $\mathbb{C}^2/\mathbb{Z}_3\times\mathbb{C}$, in which $Z_{ii}$ are the adjoint chiral multiplets of the $\mathcal{N}=2$ vector multiplets and $(X,Y)$ form bifundamental hypermultiplets.

\subsection{Orbifolds of the conifold}
\begin{figure}[H]
    \centering
    \begin{tikzpicture}[
        gauge1/.style={circle, draw, minimum size=7.5mm, inner sep=1pt, fill=blue!10, thick},
        gauge2/.style={circle, draw, minimum size=7.5mm, inner sep=1pt, fill=red!10, thick},
        Aarrow/.style={->, thick, >=stealth, blue},
        Barrow/.style={->, thick, >=stealth, red},
        lab/.style={font=\small, text=black, inner sep=2pt}
    ]
    \node[gauge1] (1) at (0,0) {$1$};
    \node[gauge2] (2) at (3.6,0) {$2$};
    \draw[Aarrow] (1.45) to[bend left=36] node[lab, above] {$A_1$} (2.135);
    \draw[Aarrow] (1.18) to[bend left=14] node[lab, above] {$A_2$} (2.162);
    \draw[Barrow] (2.198) to[bend left=14] node[lab, below] {$B_2$} (1.342);
    \draw[Barrow] (2.225) to[bend left=36] node[lab, below] {$B_1$} (1.315);
    \end{tikzpicture}
    \caption{The conifold quiver: the $A$-fields (blue arrows) go from node $1$ (blue) to node $2$ (red), and the $B$-fields (red arrows) go from node $2$ to node $1$.}
    \label{fig: conifold quiver}
\end{figure}
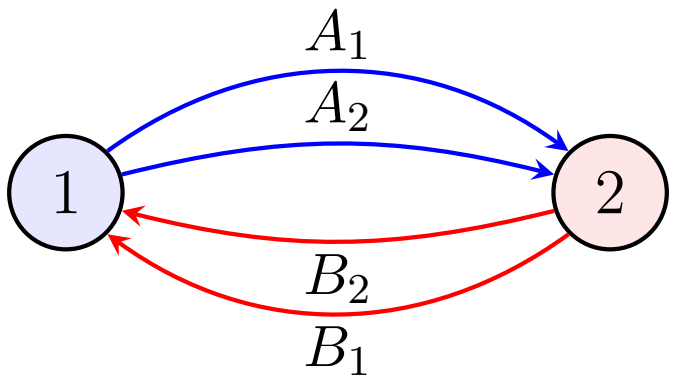

The conifold quiver, depicted in figure~\ref{fig: conifold quiver}, has two nodes, with gauge fields $V_1$ and $V_2$, and the bifundamental doublets $A$ and $B$ described in section~\ref{Sec: Untwisted orbifolds}.

Since the parent quiver has two nodes, the orbifold action requires a choice of two Chan-Paton representations, $\gamma_1$ on $\mathcal{V}_1\cong\mathbb{C}^{n_1}$ and $\gamma_2$ on $\mathcal{V}_2\cong\mathbb{C}^{n_2}$. For an untwisted action, an element $g\in\Gamma$ acts on the doublets through the pair $(L(g),R(g))\in G_{\text{max}}$ of eq.~\eqref{eq: LR action}, and the projection conditions read:
\begin{equation}\label{eq: CP conifold}
    \gamma_1(g)^{-1}A_i\,\gamma_2(g) = \sum_jL(g)_{ij}\,A_j\,,\qquad\gamma_2(g)^{-1}B_i\,\gamma_1(g) = \sum_jR(g)_{ij}\,B_j\,,
\end{equation}
together with $\gamma_k(g)^{-1}V_k\gamma_k(g) = V_k$ for the gauge fields. We denote by $\rho_A$ and $\rho_B$ the two-dimensional representations of $\Gamma$ respectively given by 
\begin{equation}
  g\mapsto L(g),\quad\quad g\mapsto R(g).  
\end{equation}
Notice that decomposing $\mathcal{V}_1$ and $\mathcal{V}_2$ into irreducible representations of $\Gamma$, each $\rho_i$ appearing in $\gamma_1$ gives a node $1_i$, and each $\rho_j$ appearing in $\gamma_2$ gives a node $2_j$. Following eq.~\eqref{eq: McKay rule}, the number of $A$-arrows from $1_i$ to $2_j$ is the multiplicity of $\rho_j$ in $\rho_i\otimes\rho_A$, and the number of $B$-arrows from $2_j$ to $1_i$ is the multiplicity of $\rho_i$ in $\rho_j\otimes\rho_B$. Choosing both $\gamma_1$ and $\gamma_2$ to be $N$ copies of the regular representation, the resulting quiver has $2|\Irr(\Gamma)|$ nodes, and it is bipartite: one can see that arrows only connect nodes of type $1$ with nodes of type $2$.

We show the construction at work choosing $\Gamma = \mathbb{Z}_2$, with $N=1$ and $\gamma_1 = \gamma_2 = \mathrm{diag}(1,-1)$. Concretely, we consider two different geometric actions of the generator on the arrows $(A_1,A_2,B_1,B_2)$, and in both cases we label each block by the $\mathbb{Z}_2$ charges of its source and of its target: for example, the arrow $A_1^{(01)}$ goes from node $1_0$ to node $2_1$.

\subsubsection*{Action $(-1,-1,1,1)$}

\begin{figure}[H]
    \centering
    \begin{tikzpicture}[
        gauge1/.style={circle, draw, minimum size=8mm, inner sep=0.5pt, fill=blue!10, thick},
        gauge2/.style={circle, draw, minimum size=8mm, inner sep=0.5pt, fill=red!10, thick},
        Aarrow/.style={->, thick, >=stealth, blue},
        Barrow/.style={->, thick, >=stealth, red},
        lab/.style={font=\footnotesize, text=black, inner sep=2pt}
    ]
    \node[gauge1] (1_0) at (0, 3.6) {$1_0$};
    \node[gauge2] (2_1) at (3.6, 3.6) {$2_1$};
    \node[gauge1] (1_1) at (3.6, 0) {$1_1$};
    \node[gauge2] (2_0) at (0, 0) {$2_0$};
    \draw[Aarrow] (1_0.22) -- node[lab, above] {$A_1^{(01)}$} (2_1.158);
    \draw[Aarrow] (1_0.338) -- node[lab, below] {$A_2^{(01)}$} (2_1.202);
    \draw[Barrow] (2_1.292) -- node[lab, right] {$B_1^{(1)}$} (1_1.68);
    \draw[Barrow] (2_1.248) -- node[lab, left] {$B_2^{(1)}$} (1_1.112);
    \draw[Aarrow] (1_1.202) -- node[lab, below] {$A_1^{(10)}$} (2_0.338);
    \draw[Aarrow] (1_1.158) -- node[lab, above] {$A_2^{(10)}$} (2_0.22);
    \draw[Barrow] (2_0.112) -- node[lab, left] {$B_1^{(0)}$} (1_0.248);
    \draw[Barrow] (2_0.68) -- node[lab, right] {$B_2^{(0)}$} (1_0.292);
    \end{tikzpicture}
    \caption{Quiver for the orbifold of the conifold by $\mathbb{Z}_2$ with action $(-1,-1,1,1)$ on $(A_1,A_2,B_1,B_2)$, i.e.\ the cone over $\mathbb{F}_0$. Nodes of type $1$ (blue) and type $2$ (red) are connected by the $A$-fields (blue arrows) and $B$-fields (red arrows).}
    \label{fig: F0 quiver}
\end{figure}
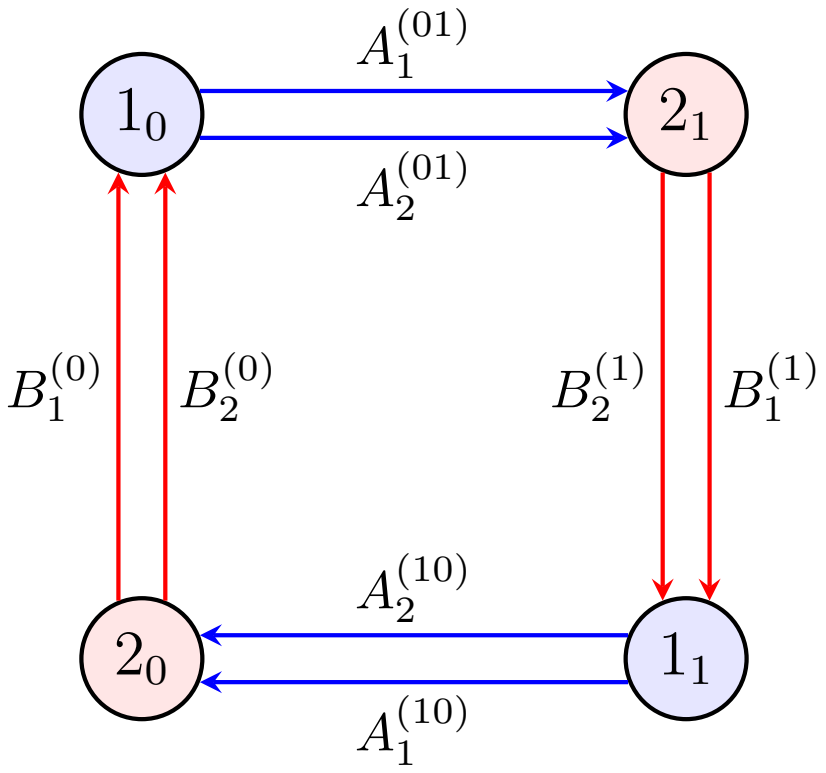

Consider first $L = -\mathbbm{1}$ and $R = \mathbbm{1}$, acting as $A_i\to-A_i$ and $B_i\to B_i$, which acts on the mesons as $M\to-M$. The conditions~\eqref{eq: CP conifold} force the gauge fields $V_k$ and the fields $B_k$ to be block-diagonal, and the fields $A_k$ to be block-off-diagonal:
\begin{equation}
    V_k = \begin{pmatrix} V_k^{(0)} & 0 \\ 0 & V_k^{(1)}\end{pmatrix},\quad B_k = \begin{pmatrix} B_k^{(0)} & 0 \\ 0 & B_k^{(1)}\end{pmatrix},\quad A_k = \begin{pmatrix} 0 & A_k^{(01)} \\ A_k^{(10)} & 0\end{pmatrix}.
\end{equation}
The resulting quiver has four nodes $1_0,1_1,2_0,2_1$, and it is depicted in figure~\ref{fig: F0 quiver}. The $B_k$ fields preserve the $\mathbb{Z}_2$ label, while the $A_k$ fields flip it, and the arrows form an oriented square with doubled edges. This is the quiver of the complex cone over $\mathbb{F}_0 = \mathbb{P}^1\times\mathbb{P}^1$ \cite{Hanany:2005ve,Franco:2005rj,Garcia-Valdecasas:2019cqn}, as expected, since the quotient of the conifold by $M\to-M$ is precisely this cone.

\subsubsection*{Action $(-1,1,-1,1)$}

\begin{figure}[H]
    \centering
    \begin{tikzpicture}[
        gauge1/.style={circle, draw, minimum size=8mm, inner sep=0.5pt, fill=blue!10, thick},
        gauge2/.style={circle, draw, minimum size=8mm, inner sep=0.5pt, fill=red!10, thick},
        Aarrow/.style={->, thick, >=stealth, blue},
        Barrow/.style={->, thick, >=stealth, red},
        lab/.style={font=\footnotesize, text=black, inner sep=2pt}
    ]
    \node[gauge1] (1_0) at (0, 3.6) {$1_0$};
    \node[gauge2] (2_1) at (3.6, 3.6) {$2_1$};
    \node[gauge1] (1_1) at (3.6, 0) {$1_1$};
    \node[gauge2] (2_0) at (0, 0) {$2_0$};
    \draw[Aarrow] (1_0.22) -- node[lab, above] {$A_1^{(01)}$} (2_1.158);
    \draw[Barrow] (2_1.202) -- node[lab, below] {$B_1^{(10)}$} (1_0.338);
    \draw[Barrow] (2_1.292) -- node[lab, right] {$B_2^{(1)}$} (1_1.68);
    \draw[Aarrow] (1_1.112) -- node[lab, left] {$A_2^{(1)}$} (2_1.248);
    \draw[Aarrow] (1_1.202) -- node[lab, below] {$A_1^{(10)}$} (2_0.338);
    \draw[Barrow] (2_0.22) -- node[lab, above] {$B_1^{(01)}$} (1_1.158);
    \draw[Barrow] (2_0.112) -- node[lab, left] {$B_2^{(0)}$} (1_0.248);
    \draw[Aarrow] (1_0.292) -- node[lab, right] {$A_2^{(0)}$} (2_0.68);
    \end{tikzpicture}
    \caption{Quiver for the orbifold of the conifold by $\mathbb{Z}_2$ with action $(-1,1,-1,1)$ on $(A_1,A_2,B_1,B_2)$, i.e.\ the threefold $L^{2,2,2}$. Nodes of type $1$ (blue) and type $2$ (red) are connected by the $A$-fields (blue arrows) and $B$-fields (red arrows).}
    \label{fig: L222 quiver}
\end{figure}
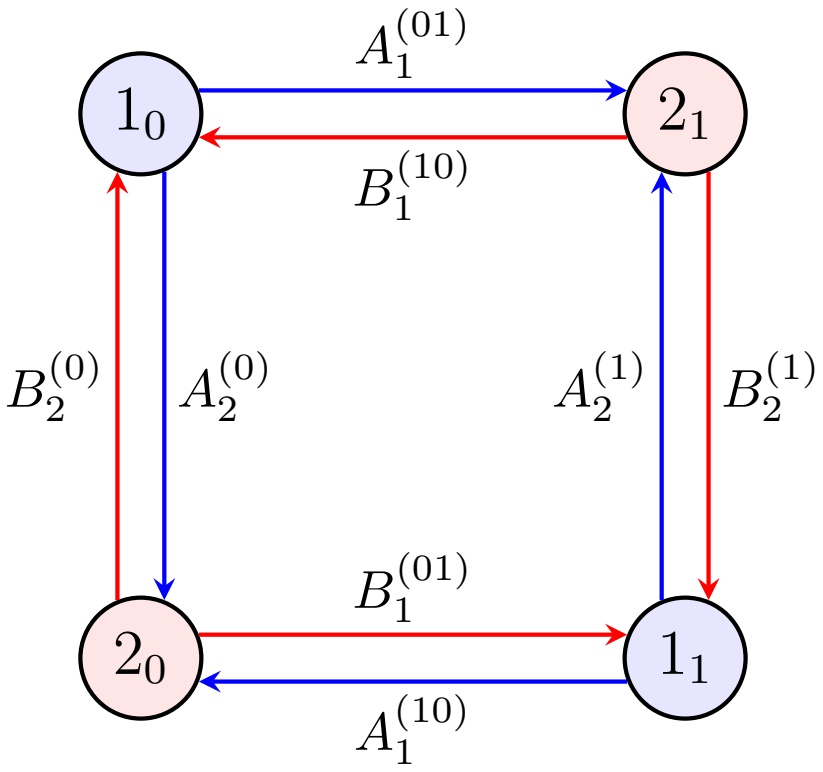

Consider now $L = R = \mathrm{diag}(-1,1)$, which flips the sign of $A_1$ and $B_1$ and leaves $A_2$ and $B_2$ invariant. On the mesons it acts as $(x,y,z,w)\to(x,y,-z,-w)$. The gauge fields $V_k$ are again block-diagonal, as are $A_2$ and $B_2$, while $A_1$ and $B_1$ are block-off-diagonal:
\begin{equation}
\begin{split}
    &A_1 = \begin{pmatrix} 0 & A_1^{(01)} \\ A_1^{(10)} & 0\end{pmatrix},\quad A_2 = \begin{pmatrix} A_2^{(0)} & 0 \\ 0 & A_2^{(1)}\end{pmatrix},\\
    &B_1 = \begin{pmatrix} 0 & B_1^{(01)} \\ B_1^{(10)} & 0\end{pmatrix},\quad B_2 = \begin{pmatrix} B_2^{(0)} & 0 \\ 0 & B_2^{(1)}\end{pmatrix}.
\end{split}
\end{equation}
The quiver, depicted in figure~\ref{fig: L222 quiver}, has again four nodes, but now every edge of the square carries a pair of opposite arrows. The invariants of this action are:
\begin{equation}
    x,\quad y,\quad Z = z^2,\quad W = w^2.
\end{equation}
They are subject to the relation:
\begin{equation}
    ZW = x^2y^2,
\end{equation}
which is the toric threefold usually denoted $L^{2,2,2}$~\cite{Franco:2005sm,Benvenuti:2005ja,Butti:2005sw}.

\subsection{Non-faithful orbifolds}\label{sec: unfaithful orbifolds}

We can now move on to consider orbifold actions which do not act faithfully on the geometry. In practice, in the case of $\mathbb{C}^3/\Gamma$ this means that the representation
\begin{equation}
  \rho\colon\Gamma\to SU(3)
\end{equation}
has a non-trivial kernel $\ker\rho$. In this case the McKay quiver of the orbifolded threefold becomes disconnected, and the number of its connected components equals the number of conjugacy classes of $\Gamma$ contained in $\ker\rho$. Indeed, since $\rho$ is trivial on $\ker\rho$, tensoring with $\rho$ does not change the restriction of a representation to $\ker\rho$, so that the arrows never connect representations whose restrictions to $\ker\rho$ differ. The component containing the trivial representation reproduces the McKay quiver of the group $\Gamma/\ker\rho$, which acts faithfully on $\mathbb{C}^3$, while the other components are the quivers related to orbifolds with discrete torsion~\cite{Aspinwall:1995xy,Aspinwall:2000xv,Feng:2000af,Feng:2000mw,Robbins:2021ibx,Meynet:2022bsg,Braeger:2025rov}. We now extend these considerations to the conifold, where, as we will see, the bipartite structure of the quiver makes the situation richer.\\

For the conifold, the kernel of the action on the geometry is the subgroup $\mathcal{K}$ of section~\ref{Sec: Untwisted orbifolds}. As a concrete example, consider the orbifold group: 
\begin{equation}
\Gamma = Q_8\times\mathbb{Z}_2,    
\end{equation}
where $Q_8\cong\hat{D}_2$ is the quaternion group, also known as the binary dihedral group of order 8. Let $Q_8$ act on the doublet $A$ through its two-dimensional irreducible representation $\rho_{Q_8}\subset SU(2)$, and let the generator $t$ of $\mathbb{Z}_2$ act on $B$ by a simultaneous sign flip. Therefore we have that $\rho_A = \rho_{Q_8}$ and $\rho_B$ is twice the sign representation of $\mathbb{Z}_2$. Both $\rho_A$ and $\rho_B$ have unit determinant, and the condition~\eqref{eq: CY condition} is satisfied.\footnote{The analogous construction with the dihedral group of order 8 would violate eq.~\eqref{eq: CY condition}, since its reflections have determinant $-1$ in the two-dimensional representation. Such a reflection $L$ fixes pointwise the divisor of the rank-one matrices $M$ whose image is the eigenline of $L$ with eigenvalue $1$, and it maps $\Omega$ to $-\Omega$, thus violating the first condition of section~\ref{sec: automorphisms}.}

We recall that the mesons $x,y,z,w$ transform under the tensor product of representations $\rho_A\otimes\rho_B$, and we consider the central element:
\begin{equation}
c = (-\mathbbm{1},t)\in Q_8\times\mathbb{Z}_2.    
\end{equation}
Clearly, the element $-\mathbbm{1}$ of $Q_8$ acts on the doublet as $-\mathbbm{1}_{2\times2}$, while $t$ acts on $B$ as $-1$. Hence, $c$ acts on the arrows as:
\begin{equation}
    A_i\to-A_i\,,\qquad B_i\to-B_i\,.
\end{equation}
However, the two signs cancel once we translate this action on the mesons, since e.g.\:
\begin{equation}
 x = A_1B_1\to(-A_1)(-B_1) = x,    
\end{equation}
and similarly for $y,z,w$. Therefore, $c$ acts trivially on the geometry, so that the kernel of the orbifold action is $\mathcal{K} = \langle c\rangle\cong\mathbb{Z}_2$, and the group acting faithfully on the conifold is:
\begin{equation}
  \hat{\Gamma} = (Q_8\times\mathbb{Z}_2)/\langle c\rangle\cong Q_8,  
\end{equation}
acting as $M\to\rho_{Q_8}(h)M$ with $h\in Q_8$.

At the level of the quiver, this unfaithful action leads to a disconnected quiver, but the mechanism by which it decouples is distinct from the $\mathbb{C}^3$ case. For $\mathbb{C}^3/\Gamma$, an element acting trivially on the geometry acts trivially on the arrows, so that the arrows only connect representations with the same central character. Here, instead, the element $c$ acts on the arrows by flipping their sign, $A \to -A$ and $B \to -B$. Since $c$ is central and satisfies $c^2 = 1$, by Schur's lemma it acts as $\pm 1$ on every irreducible representation of $\Gamma$. The irreducible representations of $\Gamma$ then split into two disjoint sets according to their $c$-eigenvalue:
\begin{equation}
    \Irr(\Gamma) = \Irr_+(\Gamma) \sqcup \Irr_-(\Gamma)\,.
\end{equation}
Since $c$ acts with eigenvalue $-1$ on both $\rho_A$ and $\rho_B$, tensoring with either representation flips the $c$-eigenvalue. In the conifold quiver, however, the arrows are bipartite: the $A$-arrows only go from node $1$ to node $2$, while the $B$-arrows only go from node $2$ to node $1$. Any closed path from node $1$ back to node $1$ involves an even number of arrows, and hence going through a closed loop flips the $c$-eigenvalue twice, leaving it invariant. Consequently, a node of type $1$ with eigenvalue $+1$ can only connect to nodes of type $2$ with eigenvalue $-1$, which in turn only connect back to nodes of type $1$ with eigenvalue $+1$. All in all, the quiver decouples into two disconnected components:
\begin{itemize}
    \item a first component $\mathcal{Q}_+$, where the nodes of type $1$ carry the representations in $\Irr_+(\Gamma)$ and the nodes of type $2$ those in $\Irr_-(\Gamma)$;
    \item a second component $\mathcal{Q}_-$, where the nodes of type $1$ carry the representations in $\Irr_-(\Gamma)$ and the nodes of type $2$ those in $\Irr_+(\Gamma)$.
\end{itemize}
In this example, the two components are isomorphic, since tensoring with the sign representation of $\mathbb{Z}_2$ exchanges $\Irr_+(\Gamma)$ and $\Irr_-(\Gamma)$, mapping the nodes and arrows of $\mathcal{Q}_+$ onto those of $\mathcal{Q}_-$.\\

\begin{figure}[H]
    \centering
    \scalebox{0.85}{
    \begin{tikzpicture}[
        gauge1/.style={circle, draw, minimum size=8.5mm, inner sep=0.5pt, fill=blue!10, thick, font=\scriptsize},
        gauge2/.style={circle, draw, minimum size=8.5mm, inner sep=0.5pt, fill=red!10, thick, font=\scriptsize},
        Aarrow/.style={->, thick, >=stealth, blue},
        Barrow/.style={->, thick, >=stealth, red}
    ]
    \node[gauge1] (1_2) at (0, 0.8) {$\mathbf{2}^{(1)}$};
    \node[gauge2] (2_2) at (0, -0.8) {$\mathbf{2}^{(2)}$};
    \draw[Barrow] (2_2.110) -- (1_2.250);
    \draw[Barrow] (2_2.70) -- (1_2.290);

    \node[gauge1] (1_pp) at (-3.8, 2.2) {$\mathbf{1}_{++}^{(1)}$};
    \node[gauge2] (2_pp) at (-3.8, 0.6) {$\mathbf{1}_{++}^{(2)}$};
    \draw[Barrow] (2_pp.110) -- (1_pp.250);
    \draw[Barrow] (2_pp.70) -- (1_pp.290);

    \node[gauge1] (1_pm) at (-3.8, -0.6) {$\mathbf{1}_{+-}^{(1)}$};
    \node[gauge2] (2_pm) at (-3.8, -2.2) {$\mathbf{1}_{+-}^{(2)}$};
    \draw[Barrow] (2_pm.110) -- (1_pm.250);
    \draw[Barrow] (2_pm.70) -- (1_pm.290);

    \node[gauge1] (1_mp) at (3.8, 2.2) {$\mathbf{1}_{-+}^{(1)}$};
    \node[gauge2] (2_mp) at (3.8, 0.6) {$\mathbf{1}_{-+}^{(2)}$};
    \draw[Barrow] (2_mp.110) -- (1_mp.250);
    \draw[Barrow] (2_mp.70) -- (1_mp.290);

    \node[gauge1] (1_mm) at (3.8, -0.6) {$\mathbf{1}_{--}^{(1)}$};
    \node[gauge2] (2_mm) at (3.8, -2.2) {$\mathbf{1}_{--}^{(2)}$};
    \draw[Barrow] (2_mm.110) -- (1_mm.250);
    \draw[Barrow] (2_mm.70) -- (1_mm.290);

    \foreach \node in {pp, pm, mp, mm} {
        \draw[Aarrow] (1_\node) -- (2_2);
        \draw[Aarrow] (1_2) -- (2_\node);
    }
    \end{tikzpicture}
    }
    \caption{One of the two disconnected components of the McKay quiver for the non-faithful orbifold of the conifold by $Q_8\times\mathbb{Z}_2$. Every node of the affine $D_4$ Dynkin diagram is replaced by a Kronecker subquiver (red arrows, representing the $B$-fields), while the $A$-fields (blue arrows) connect the central subquiver to the four peripheral ones according to the affine adjacency matrix. The other component is isomorphic, with the opposite assignment of $\mathbb{Z}_2$ charges.}
    \label{fig: Q8xZ2 quiver}
\end{figure}
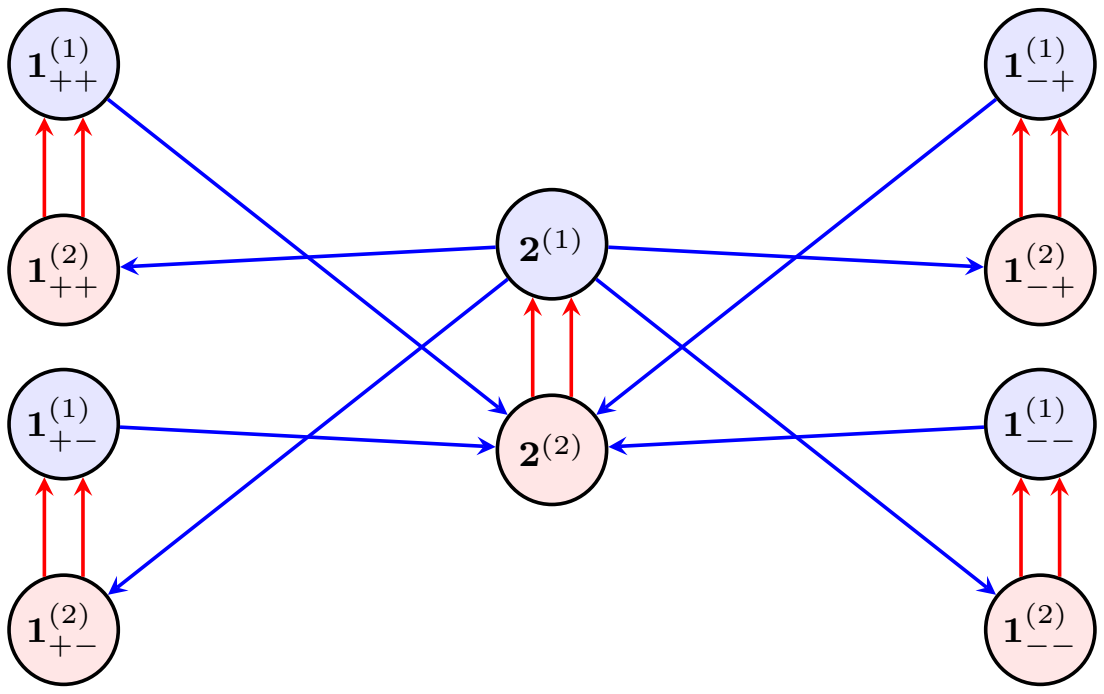

\indent We now describe the component $\mathcal{Q}_+$ in detail for our $Q_8 \times \mathbb{Z}_2$ example. The quaternion group $Q_8$ has five irreducible representations: four are one-dimensional representations $\mathbf{1}_{\pm\pm}$, on which the center $-\mathbbm{1}$ acts as $+1$, and one is a two-dimensional representation $\mathbf{2}$, on which $-\mathbbm{1}$ acts as $-1$. Denoting by $\mathbf{1}_0$ and $\mathbf{1}_1$ the trivial and sign representations of $\mathbb{Z}_2$, we see that the central element $c = (-\mathbbm{1},t)$ acts on $\rho \otimes \chi$ with eigenvalue $\rho(-\mathbbm{1})\chi(t)$. Explicitly, the set $\Irr_+(\Gamma)$ consists of five representations:
\begin{equation}
    \Irr_+(\Gamma) = \left\{ \mathbf{1}_{\pm\pm} \otimes \mathbf{1}_0,\ \mathbf{2} \otimes \mathbf{1}_1 \right\},
\end{equation}
while the set $\Irr_-(\Gamma)$ contains the other five:
\begin{equation}
    \Irr_-(\Gamma) = \left\{ \mathbf{1}_{\pm\pm} \otimes \mathbf{1}_1,\ \mathbf{2} \otimes \mathbf{1}_0 \right\}.
\end{equation}
In the component $\mathcal{Q}_+$, the nodes of type $1$ carry the representations in $\Irr_+(\Gamma)$, and the nodes of type $2$ carry those in $\Irr_-(\Gamma)$. The arrows are then determined via the McKay rule:
\begin{itemize}
    \item the $B$-arrows follow from $\rho_B = 2\,(\mathbf{1}_{++} \otimes \mathbf{1}_1)$: tensoring with $\rho_B$ acts trivially on the $Q_8$ factor and flips the $\mathbb{Z}_2$ representation. This pairs each node $2_i$, carrying $\rho\otimes\chi\in\Irr_-(\Gamma)$, with the node $1_i$ carrying $\rho\otimes\chi'\in\Irr_+(\Gamma)$, where $\chi'\neq\chi$ is the other irreducible representation of $\mathbb{Z}_2$. This gives two vertical arrows from $2_i$ to $1_i$ for each of the five representations $\rho\in\Irr(Q_8)$.
    \item since $\rho_A = \mathbf{2} \otimes \mathbf{1}_0$, tensoring with $\rho_A$ preserves the $\mathbb{Z}_2$ factor and acts on $Q_8$ via its two-dimensional representation. By the McKay correspondence for $Q_8 \cong \hat{D}_2$, this connects each of the four one-dimensional representations to the two-dimensional one, reproducing the affine $D_4$ Dynkin diagram.
\end{itemize}
The resulting component is depicted in figure~\ref{fig: Q8xZ2 quiver}, and it coincides with the quiver obtained from the faithful lift $\Gamma = Q_8$ acting on $A$ only. This provides a direct consistency check: both lifts describe the same geometry, which is the $Q_8$ orbifold studied in section~\ref{sec: ADE}, and the trivially acting symmetry simply manifests as a doubling of the quiver into identical decoupled components.

\subsection{Noncommutative crepant resolutions}\label{sec: NCCR}
One way of interpreting the quivers we obtain is via the theory of noncommutative crepant resolutions (NCCRs) \cite{vandenbergh2002noncommutative}. This gives another consistency check that the quivers indeed describe the correct geometry, and that they yield the BPS quivers of the orbifolded threefolds \cite{Bridgeland:2024saj}. 

For an orbifold of $\mathbb{C}^3$ by a finite subgroup $\hat{\Gamma} \subseteq SU(3)$, the lift to the quiver is $\Gamma = \hat{\Gamma}$, and the skewed polynomial ring $\mathbb{C}[x,y,z] \ast \Gamma$ is an NCCR of the orbifold $\mathbb{C}^3/\Gamma$. This noncommutative algebra is given (up to Morita equivalence) by the McKay quiver $Q$ of $\Gamma$ and relations induced from commutativity of polynomial functions, i.e.\ we have
\begin{equation}
 \mathbb{C}[x,y,z] \ast \Gamma \sim_M \mathbb{C}Q/J   
\end{equation}
for the McKay quiver $Q$ and an ideal $J$ not containing any arrows. 

For orbifolds of the conifold, essentially the same is true, with the following modifications:
\begin{enumerate}
    \item the conifold is itself singular, and its NCCR $\Lambda$ is the path algebra of the conifold quiver with its relations, which can also be obtained from the torus $T = \mathbb{C}^*$ acting on $\mathbb{C}^4$ that defines the GLSM of section~\ref{sec: small resolution};
    \item the orbifold group does not act on $\Lambda$ directly, but its lift $\Gamma$ to $\SL_2(\mathbb{C})\times\SL_2(\mathbb{C})$ does, and including it enlarges $T$ to the group $T' = T \cdot \Gamma$, with $\mathbb{C}^4/\!\!/T' = \mathcal{C}/\Gamma = \mathcal{C}/\hat{\Gamma}$;
    \item the general results of \cite{SpenkoVdB:2017Reductive} then produce an NCCR of $\mathcal{C}/\Gamma$, which coincides with one of the two blocks of the skew group algebra $\Lambda\ast \hat{\Gamma}$, i.e.\ with one connected component of the orbifold quiver.
\end{enumerate}
We now go through these steps in turn. To begin with, the conifold itself is singular, and its standard NCCR $\Lambda$ has quiver $Q$ coming from the mesonic matrix factorisation \eqref{conifold MF}, represented in Figure \ref{fig: conifold quiver}. 

In terms of NCCRs, denote the coordinate ring as:
\begin{equation}\label{conifold NCCR}
    R = \mathbb{C}[\mathcal{C}] = \mathbb{C}[x,y,z,w]/(xy-zw).
\end{equation}
Then we have $\Lambda = \operatorname{End}_R(R \oplus I)$ for the ideal $I = (x,z)$. 

Let us now add a group action on $R$. Recall from \Cref{sec: automorphisms}, that a group $\hat{\Gamma}$ acting on the conifold does not necessarily act on $\Lambda$. Instead, we replace it by its preimage $\Gamma = \varphi^{-1}(\hat{\Gamma})$ under the covering by $\SL_2(\mathbb{C})\times\SL_2(\mathbb{C})$, which does act on $\Lambda$, and we take the skew-group algebra $\Lambda \ast \Gamma$. Following the general recipe for computing the skewed quiver \cite{ReitenRiedtmann:1985,Demonet:2010}, see for example \cite[Appendix A]{Dramburg:2025tlb}, we see that the quiver $Q \ast \Gamma$ of $ \Lambda ' = \Lambda \ast \Gamma$ has vertices indexed by $\{1,2\} \times \Irr(\Gamma)$, because we have to keep track not only of the irreducible representations of $\Gamma$ but also of whether they came from the original vertex $1$ or $2$. The argument about the central character values on $(-\mathbb{1}, -\mathbb{1}) \in \Gamma$ outlined above shows that $Q \ast \Gamma$ has two connected components. Furthermore, because all relations are induced from the conifold, it follows that we can decompose $\Lambda' = \Lambda'_+ \oplus \Lambda'_- $, according to the connected components.

To see that $\Lambda'_+$ is an NCCR of the orbifold $\mathcal{C}/\hat{\Gamma}$, we apply results from \v{S}penko\--Van den Bergh \cite{SpenkoVdB:2017Reductive}: we know that $\Lambda$ itself can be recovered as a module of covariants for the $1$-dimensional torus $T = \mathbb{C}^\ast$ acting on 
\begin{equation}
   S = \mathbb{C}[A_1, A_2, B_1, B_2] 
\end{equation}
with weights $(1,1,-1,-1)$. More precisely, for $U = \mathbb{C}_0 \oplus \mathbb{C}_1$ we have:
\begin{equation}\label{M_T}
    \Lambda = M_{T} (\operatorname{End}_\mathbb{C}(U)),  \quad\quad  M_T(\operatorname{End}_\mathbb{C}(U)) = (\operatorname{End}_\mathbb{C}(U) \otimes S )^T,
\end{equation}
with $S^T \cong R$ and $I = (x,z)$, as below eq.~\eqref{conifold NCCR}.
Here, $U$ is the $2$-dimensional representation of $T$, acting with weights $0$ and $1$ on the indicated summands, and $M_T(\--)$ is the operation of turning the input vector space into a module of covariants. Because $T$ acts generically, we recover the familiar way of computing the NCCR as 
\[  \Lambda = M_{T} (\operatorname{End}_\mathbb{C}(\mathbb{C}_0 \oplus \mathbb{C}_1)) =  \operatorname{End}_{S^T}(M_{T}(\mathbb{C}_0) \oplus M_T(\mathbb{C}_1)) = \operatorname{End}_{S^T}(S^T \oplus I) \]
for $S^T \cong \mathbb{C}[x,y,z,w]/(xy-zw)$ and the ideal $I = (x,z)$. 

Adding the group $\Gamma$ or $\hat{\Gamma}$  to this is now easy. We consider the algebraic group:
\begin{equation}
  T' = T \cdot \Gamma \subseteq GL(4).   
\end{equation}
Two things are important to note here. First, this is not a direct product because $\Gamma$ and $T$ share the element $-\mathbb{1}$. Second, it does not matter whether we take $\Gamma$ or $\hat{\Gamma}$ in this step because $T \cdot \Gamma = T \cdot \hat{\Gamma}$. Now consider again $U = \mathbb{C}_0 \oplus \mathbb{C}_1$, which is a $T'$-invariant $T$-representation. The arguments from \cite[Section 4.5]{SpenkoVdB:2017Reductive} then show that inducing from $T$ to $T'$ produces an NCCR, i.e.\ we go from $M_T(\operatorname{End}_\mathbb{C}(U))$ in \eqref{M_T} to:
\begin{equation}\label{NCCR induced}
  M_{T'}(\operatorname{End}_{\mathbb{C}}(\operatorname{Ind}_T^{T'}(U))),   
\end{equation}
which is an NCCR of $\mathbb{C}^4/T' = \mathcal{C}/\hat{\Gamma}$. 

To see that \eqref{NCCR induced} is isomorphic to $\Lambda'_+$, we only have to track how the induced representation $\operatorname{Ind}_T^{T'}(U)$ decomposes and compute the Hom-spaces between the modules of covariants induced by these summands. But this is precisely the computation we performed before, where the two summands $\mathbb{C}_0$ and $\mathbb{C}_1$ of $U$ get replaced by several irreducible representations of $\Gamma$, and arrows by intertwiners between tensor products of $\Gamma$-representations. However, because the kernel of $\Gamma \to \hat{\Gamma}$ is contained in $T$, the kernel does not contribute to the induction and hence $\operatorname{Ind}_T^{T'}(U)$ contributes only one of the connected components.

\section{Orbifolds and M-theory geometric engineering}\label{sec: M-theory}

After having classified the untwisted actions on the conifold quiver and determined the resulting quivers through the Chan-Paton projection, we now employ them to study the corresponding 5d theories and their BPS quivers.

In this section we focus on M-theory geometric engineering on the singular threefolds $X = \mathcal{C}/\hat{\Gamma}$, where $\hat{\Gamma} = \Gamma/\mathcal{K}$ is the group acting faithfully on the geometry, as defined in section~\ref{Sec: Untwisted orbifolds}.

According to the geometric engineering dictionary (see e.g.\ \cite{Closset:2018bjz,Closset:2020scj} and references therein), a crepant resolution $\tilde{X}\to X$ of the singular threefold encodes the main features of the 5d SCFT,\footnote{In this work we do not discuss the deformations of the engineering threefolds, which capture salient features of the Higgs branch of the 5d SCFT.} such as the rank $r$ of its Coulomb branch and the rank $f$ of its flavor symmetry. Explicitly:
\begin{equation}\label{r f homology}
    r = \dim H_4\left(\tilde{X},\mathbb{Q}\right),\qquad f = \dim H_2\left(\tilde{X},\mathbb{Q}\right) - \dim H_4\left(\tilde{X},\mathbb{Q}\right).
\end{equation}
Physically, the compact divisors of the resolution parametrize the Coulomb branch of the 5d theory, while the non-compact ones are associated with its continuous flavor symmetry.

The same physical data can be read off from the BPS quiver of the 5d theory on a circle, obtained from the McKay/Chan-Paton construction of section~\ref{sec: Chan-Paton}. We denote by $\mathcal{A}$ its adjacency matrix, whose entry $\mathcal{A}_{ij}$ counts the arrows from node $i$ to node $j$, and by $\mathcal{B} = \mathcal{A}-\mathcal{A}^T$ its antisymmetrization, which represents the Dirac pairing between the BPS charges of the nodes. Then the number $n$ of nodes of the quiver and the rank of $\mathcal{B}$ are given by \cite{Alim:2011ae,Closset:2019juk,Duan:2020qjy}:
\begin{equation}\label{nodes formula}
    n = 2r+f+1\,,
\end{equation}
\begin{equation}\label{rank B formula}
    \operatorname{rank}\mathcal{B} = 2r\,,
\end{equation}
so that the kernel of $\mathcal{B}$ has dimension $f+1$, accounting for the $f$ flavor charges and for the Kaluza-Klein charge.\footnote{For non-faithful lifts, the quiver splits into connected components, as discussed in section~\ref{sec: unfaithful orbifolds}. Each component describes the same geometry, and the formulae~\eqref{nodes formula} and~\eqref{rank B formula} hold for each connected component separately.} Moreover, the torsion part of the cokernel of $\mathcal{B}$ gives the defect group $\mathbb{D}$ of the 5d theory, which captures its generalized symmetries \cite{DelZotto:2015isa,DelZotto:2022fnw,Chakrabhavi:2026bbi}.

The main objective of this section is to develop a systematic recipe to study the crepant resolutions $\tilde{X}$ of these orbifolds of the conifold, by computing the homology of the resolved threefold. We compare the geometric values of $r$ and $f$ with those extracted from the BPS quivers, providing a check of both the quiver construction and the geometric engineering machinery. In section~\ref{sec: small resolution} we lay down the general strategy to extract some useful data of the crepant resolution, starting from the small resolution of the conifold. In section~\ref{sec: ADE} we then apply it to the binary polyhedral groups acting on a single doublet, which engineer pure SYM theories with ADE gauge groups, and in section~\ref{sec: E7 Seiberg} we discuss non-faithful lifts through an orbifold engineering Seiberg's $E_7$ theory. We conclude in section~\ref{sec: Goursat} by studying a Goursat group that acts on both arrow doublets.

\subsection{Crepant resolution from the orbifold action}\label{sec: small resolution}

In this section we explain the tools that we need to study the features of the crepant resolution of the orbifolds $\mathcal{C}/\hat{\Gamma}$, namely to extract the Betti numbers of the resolved threefold. This will allow us to predict the ranks $r$ and $f$ of the 5d SCFT engineered by M-theory on $\mathcal{C}/\hat{\Gamma}$, and to compare them with the BPS quiver. Our strategy can be summarized as follows:
\begin{enumerate}
    \item we replace the conifold by its small resolution $\tilde{\mathcal{C}}$, which is smooth and on which $\hat{\Gamma}$ acts, so that $\tilde{\mathcal{C}}/\hat{\Gamma}$ has only quotient singularities;
    \item for every element of $\hat{\Gamma}$ we determine its fixed locus on $\tilde{\mathcal{C}}$, and we compute the age of the element on each connected component of the fixed locus, making use of local coordinates in which the action is linear;
    \item we collect all of these data into sectors, labeled by conjugacy classes of $\hat{\Gamma}$ and by orbits of fixed components, and we compute the Betti numbers of the crepant resolution through the orbifold cohomology of the partially resolved threefold $\tilde{\mathcal{C}}/\hat{\Gamma}$ \cite{batyrev1996strong};
    \item finally we read off the ranks $r$ and $f$ from the Betti numbers through the standard geometric engineering dictionary eq.~\eqref{r f homology}.
\end{enumerate}
We remark that, except for a few selected examples that we highlight in the text, most of the orbifolds of the conifold constructed in this way are non-toric non-complete intersections (as can be straightforwardly checked constructing the coordinates that are invariant under the orbifold action and listing their relations), for which the technology proposed above provides an efficient way to extract homological data, as opposed to more standard resolution techniques.

\subsubsection*{The small resolution and fixed loci}
We start by explaining why the first step in the above recipe is necessary. For an orbifold $\mathbb{C}^3/\Gamma$, with $\Gamma\subset SU(3)$, the McKay correspondence of Ito and Reid \cite{ItoReid,Ito1998McKayCA} states that the crepant divisors of a crepant resolution are in one-to-one correspondence with the conjugacy classes of $\Gamma$ of age one. The age of an element $g$ of order $m$ is defined by diagonalizing its action on $\mathbb{C}^3$:
\begin{equation}\label{eq: age C3}
    g\sim\mathrm{diag}\left(e^{2\pi i k_1/m},e^{2\pi i k_2/m},e^{2\pi i k_3/m}\right),\quad 0\leq k_j<m\,,\qquad\text{age}(g) = \frac{k_1+k_2+k_3}{m}\,,
\end{equation}
and it is an integer since $\det g = 1$. Geometrically, the age of the element minus one is the discrepancy of the exceptional divisor of the weighted blow-up of $\mathbb{C}^3$ with weights $(k_1,k_2,k_3)/m$, and this divisor is crepant if and only if the age equals one \cite{ItoReid}. Note that the age is a property of a \textit{linear} action of $g$ on a \textit{three-dimensional} space, which is the tangent space at a fixed smooth point. For $\mathbb{C}^3/\Gamma$ this is automatic, since the origin is a smooth point of $\mathbb{C}^3$, fixed by the whole group, and $\Gamma$ acts linearly on its tangent space $\mathbb{C}^3$.

For the conifold this property no longer holds. In fact, the origin of $\mathcal{C}$ is a singular point, whose Zariski tangent space is the whole $\mathbb{C}^4$, and $\mathcal{C}$ is not locally isomorphic to $\mathbb{C}^3$ there. The group acts on $\mathbb{C}^4$ through the $4\times4$ matrices $L\otimes R$ acting on $(x,y,z,w)$, but their eigenvalues do not define an age with the above meaning. As an example, consider the $\mathbb{Z}_2$ generated by $M\to-M$, whose quotient is the cone over $\mathbb{F}_0$, as in figure~\ref{fig: F0 quiver}. Its four eigenvalues on $\mathbb{C}^4$ are all equal to $-1$, which would naively give an ``age'' equal to $2$, whereas the quotient has a single compact crepant divisor, the surface $\mathbb{F}_0$ itself, as for an element of age one. The correct approach is to first consider a smooth model of the conifold on which the group acts, i.e.\ its small resolution $\tilde{\mathcal{C}}\to\mathcal{C}$. In particular:
\begin{itemize}
    \item $\tilde{\mathcal{C}}$ is smooth, and every point $P\in\tilde{\mathcal{C}}$ has tangent space $T_P\tilde{\mathcal{C}}\cong\mathbb{C}^3$;
    \item the resolution is small, hence crepant, implying that a crepant resolution of $\tilde{\mathcal{C}}/\hat{\Gamma}$ is also a crepant resolution of $\mathcal{C}/\hat{\Gamma}$;
    \item for untwisted actions the resolution is $\hat{\Gamma}$-equivariant, as we show below.
\end{itemize}
At a point $P$ fixed by an element $g$, one can always choose local coordinates around $P$ in which $g$ acts linearly, since $g$ has finite order. Consequently, locally around $P$, $\tilde{\mathcal{C}}/\hat{\Gamma}$ looks like $\mathbb{C}^3$ divided by the stabilizer of $P$, so that the age of $g$ at $P$ is defined by eq.~\eqref{eq: age C3} using the eigenvalues of $g$ on $T_P\tilde{\mathcal{C}}$, and the machinery of $\mathbb{C}^3/\Gamma$ applies point by point. As we will now see, for the conifold the charts of $\tilde{\mathcal{C}}$ make this linearization explicit. Note, however, that the age of a given element may now depend on the fixed point at which it is computed, which is a new feature compared with $\mathbb{C}^3/\Gamma$.\\
 
We can describe the small resolution in local coordinates, using the matrix factorization~\eqref{conifold MF} of the conifold~\eqref{conifold threefold}, which we rewrite as:
\begin{equation}\label{M uv}
    M = u\,v^T,\qquad u = \begin{pmatrix} A_1 \\ A_2\end{pmatrix},\qquad v = \begin{pmatrix} B_1 \\ B_2\end{pmatrix},
\end{equation}
where $A_i,B_i$ are the arrows of the conifold quiver. We denote by $A\cong\mathbb{C}^2$ and $B\cong\mathbb{C}^2$ the spaces spanned by $u$ and $v$, respectively. The conifold can be presented as a gauged linear sigma model (GLSM) in the ambient space $\mathbb{C}^4$, with coordinates $(A_1,A_2,B_1,B_2)$ and $\mathbb{C}^*$ action:
\begin{equation}\label{GLSM}
    \begin{array}{ccccc}
         & A_1 & A_2 & B_1 & B_2 \\
         \hline
        \mathbb{C}^* & 1 & 1 & -1 & -1
    \end{array}
\end{equation}
which identifies:
\begin{equation}\label{C star action}
    (u,v)\sim(\lambda u,\lambda^{-1}v)\,,\qquad\lambda\in\mathbb{C}^*\,.
\end{equation}
The conifold and its small resolutions are obtained by imposing the moment map constraint
\begin{equation}\label{moment map}
    |u|^2-|v|^2 = \zeta\,,\qquad\zeta\in\mathbb{R}\,,
\end{equation}
and quotienting by the $U(1)\subset\mathbb{C}^*$. The singular conifold is recovered for $\zeta = 0$, whereas the phases with opposite signs of $\zeta$ are related by a flop transition. Choosing $\zeta>0$ implies that $u$ cannot vanish, and this small resolution of the conifold, denoted by $\tilde{\mathcal{C}}_+$ in section~\ref{sec: automorphisms} and simply by $\tilde{\mathcal{C}}$ in what follows, reads:
\begin{equation}\label{res conifold}
    \tilde{\mathcal{C}} = \left\{(u,v)\ :\ u\neq0\right\}/\mathbb{C}^* = \operatorname{Tot}\left(\mathcal{O}(-1)\otimes B\to\mathbb{P}(A)\right),
\end{equation}
where $u$ is a homogeneous coordinate on the base $\mathbb{P}(A)\cong\mathbb{P}^1$, and $v$, having charge $-1$, parametrizes the fiber $\mathcal{O}(-1)\otimes B$, which is isomorphic to $\mathcal{O}(-1)^{\oplus2}$. The base $\mathbb{P}^1$, which is the zero section $v = 0$, is the exceptional curve of the small resolution.

We can now make the smoothness of $\tilde{\mathcal{C}}$ explicit. Given that $u = (A_1,A_2)\neq0$, we see that $\tilde{\mathcal{C}}$ is covered by the two open sets $U_1 = \{A_1\neq0\}$ and $U_2 = \{A_2\neq0\}$. In $U_1$ we can use the $\mathbb{C}^*$ action~\eqref{C star action} with $\lambda = A_1^{-1}$ to fix $A_1 = 1$, and every point has a unique representative of the form:
\begin{equation}\label{eq: chart U1}
    (A_1,A_2,B_1,B_2)\sim\left(1,\frac{A_2}{A_1},A_1B_1,A_1B_2\right) = (1,\xi_1,x,z)\,.
\end{equation}
Hence $U_1\cong\mathbb{C}^3$, with coordinates $(\xi_1,x,z)$, and the remaining coordinates of the conifold are determined by the relations $w = A_2B_1 = \xi_1x$ and $y = A_2B_2 = \xi_1z$. Similarly, in $U_2$ we fix $A_2 = 1$:
\begin{equation}\label{eq: chart U2}
    (A_1,A_2,B_1,B_2)\sim\left(\frac{A_1}{A_2},1,A_2B_1,A_2B_2\right) = (\xi_2,1,w,y)\,,
\end{equation}
so that $U_2\cong\mathbb{C}^3$, with coordinates $(\xi_2,w,y)$ and relations:
\begin{equation}\label{eq: chart relations}
    x = \xi_2\,w\,,\qquad z = \xi_2\,y\,.
\end{equation}
On the overlap $U_1\cap U_2$ the two charts are glued by:
\begin{equation}
   \xi_2 = 1/\xi_1,\quad\quad(w,y) = \xi_1(x,z),  
\end{equation}
which are the transition functions of $\mathcal{O}(-1)^{\oplus2}$ over $\mathbb{P}^1$. The blow-down map $\tilde{\mathcal{C}}\to\mathcal{C}$ in $U_1$ reads:
\begin{equation}
  (\xi_1,x,z)\mapsto(x,y,z,w) = (x,\xi_1z,z,\xi_1x),   
\end{equation}
and it satisfies $xy = zw$ identically. It is an isomorphism away from the locus $\{x = z = 0\}\subset U_1$ and $\{w = y = 0\}\subset U_2$, which is the exceptional $\mathbb{P}^1$ with affine coordinates $\xi_1$ and $\xi_2$. This implies that $\tilde{\mathcal{C}}$ is smooth, as it is covered by two copies of $\mathbb{C}^3$, and that its Betti numbers are:
\begin{equation}
    b_2(\tilde{\mathcal{C}}) = 1\,,\qquad b_4(\tilde{\mathcal{C}}) = 0\,.
\end{equation}

In order to use $\tilde{\mathcal{C}}/\hat{\Gamma}$ as a smooth model for the orbifold, the orbifold group must act on the small resolution $\tilde{\mathcal{C}}$, compatibly with the blow-down map $\tilde{\mathcal{C}}\to\mathcal{C}$, and not only on the singular conifold. Only in this case the map
\begin{equation}
  \tilde{\mathcal{C}}/\hat{\Gamma}\to\mathcal{C}/\hat{\Gamma}  
\end{equation}
is a crepant partial resolution, on which we can compute ages. This is not automatic, since the twisted actions of section~\ref{sec: twisted} exchange the two small resolutions. However, for untwisted actions it turns out to be the case, as we show momentarily.

Recall that an untwisted orbifold acts on the arrows by pairs $g = (L,R)\in G_{\text{max}}$, i.e.\ with $\det(L)\det(R) = 1$, which we call the left and right matrices of $g$:
\begin{equation}\label{action LR}
    (u,v)\to(Lu,Rv)\,,\qquad M = uv^T\to L\,M\,R^T\,.
\end{equation}
This transformation commutes with the $\mathbb{C}^*$ action~\eqref{C star action}, since $L$ and $R$ are linear, and it preserves the condition $u\neq0$, since $L$ is invertible. Hence, it maps $\mathbb{C}^*$-orbits to $\mathbb{C}^*$-orbits and descends to a well-defined action on $\tilde{\mathcal{C}} = \{u\neq0\}/\mathbb{C}^*$. Furthermore, this action is equivariant with respect to the blow-down map:
\begin{equation}
    \pi\colon\tilde{\mathcal{C}}\to\mathcal{C}, 
\end{equation}
which sends a point $[u,v]\in\tilde{\mathcal{C}}$ to the matrix of mesons $M = uv^T$. The map $\pi$ is well defined, since the mesons are invariant under the $\mathbb{C}^*$ action~\eqref{C star action}, and it is an isomorphism away from the exceptional curve $\{v = 0\}$, which contracts to the singular point $M = 0$. Equivariance means that $\pi$ intertwines the actions on $\tilde{\mathcal{C}}$ and $\mathcal{C}$, namely:
\begin{equation}
    \pi(g\cdot [u,v]) = \pi([Lu, Rv]) = (Lu)(Rv)^T = L(uv^T)R^T = g\cdot\pi([u,v])\,.
\end{equation}
In particular, the pairs which coincide with a transformation~\eqref{C star action}, namely:
\begin{equation}\label{kernel K}
    L = t\,\mathbbm{1}\,,\qquad R = t^{-1}\mathbbm{1}\,,\qquad t\in\mathbb{C}^*\,,
\end{equation}
act trivially both on $\mathcal{C}$ and on $\tilde{\mathcal{C}}$, since they are gauge transformations of the GLSM. The elements of $\Gamma$ of this form are those of $\mathcal{K}$, and the action on $\tilde{\mathcal{C}}$ is an action of $\hat{\Gamma} = \Gamma/\mathcal{K}$.

Finally, $\hat{\Gamma}$ acts on the exceptional curve $\{v = 0\}$, with homogeneous coordinates $u = (A_1,A_2)$, as $[u]\to[Lu]$, i.e.\ through the automorphisms $[L]\in PGL(2)$. These are holomorphic and preserve the orientation of the curve, so that its class is invariant and $b_2(\tilde{\mathcal{C}})^{\hat{\Gamma}} = 1$. This is the contribution of the identity sector to the Betti numbers computed below.\\

We then need to determine the fixed loci of the elements of $\hat{\Gamma}$ on the resolved conifold $\tilde{\mathcal{C}}$. A point $P = [u,v]$ is fixed by $g = (L,R)$ if and only if $g$ maps the representative $(u,v)$ to another representative of the same $\mathbb{C}^*$-orbit~\eqref{C star action}, namely:
\begin{equation}\label{fixed locus def}
    L\,u = a\,u\,,\qquad R\,v = a^{-1}v\,,\qquad a\in\mathbb{C}^*\,.
\end{equation}
Since $u\neq0$, $a$ is an eigenvalue of $L$ and $u$ is a corresponding eigenvector. In the following we denote by $e^L_a$ an eigenvector of $L$ with eigenvalue $a$, satisfying $L\,e^L_a = a\,e^L_a$, and similarly $R\,e^R_b = b\,e^R_b$.

The first condition in eq.~\eqref{fixed locus def} states that the projection of the point $P$ to the exceptional curve is a fixed point of $[L]\in PGL(2)$. Since $L\in SU(2)$ has finite order, it is diagonalizable, with eigenvalues $\lambda$ and $\lambda^{-1}$, and only two cases are possible:
\begin{itemize}
    \item $L = \pm\mathbbm{1}$: then $[L]$ acts trivially on $\mathbb{P}(A)$, and every point of the exceptional curve satisfies the first condition, with $a = \pm1$;
    \item $L\neq\pm\mathbbm{1}$: then $\lambda\neq\lambda^{-1}$, and $[L]$ has exactly two fixed points on $\mathbb{P}(A)$, given by $p_\lambda = [e^L_\lambda]$ and $p_{\lambda^{-1}} = [e^L_{\lambda^{-1}}]$, with $a = \lambda$ and $a = \lambda^{-1}$, respectively, where we use the notation $[e]\in\mathbb{P}(A)$ to identify the point on the exceptional sphere whose homogeneous coordinates are the components of $e\in\mathbb{C}^2$.
\end{itemize}
Therefore, the fixed points of $g$ on the exceptional curve are either two points or the whole resolved sphere, and no other possibility arises.\footnote{The same conclusion holds for a generic element of $G_{\text{max}}$, since $L = e^{i\theta}L_0$ with $L_0\in SU(2)$ and $[L] = [L_0]$. In particular, it also applies to the matrix $\sigma$ of section~\ref{sec: E7 Seiberg}, which has determinant $-1$ and distinct eigenvalues $\pm1$.}

The second condition in eq.~\eqref{fixed locus def} then determines which directions of the fiber $\mathbb{C}^2\ni v$ are fixed over a fixed point of the base with eigenvalue $a$. If $a^{-1}$ is not an eigenvalue of $R$, only $v = 0$ is allowed, and the fixed locus over this point is the point itself. If $a^{-1}$ is an eigenvalue of $R$, all the vectors $v\in\mathbb{C}\,e^R_{a^{-1}}$ are allowed, and the fixed locus over this point is a line in the fiber. The whole fiber would be fixed only for $R = a^{-1}\mathbbm{1}$. However, by eq.~\eqref{eq: CY condition} this forces $\det L = a^2$, so that both eigenvalues of $L$ equal $a$, i.e.\ $L = a\mathbbm{1}$ and $g\in\mathcal{K}$, and this case does not arise for non-trivial elements of $\hat{\Gamma}$. Each eigenvalue $a$ of $L$ thus gives a connected component $W_a$ of the fixed locus, made of the points with $u$ an eigenvector of $L$ with eigenvalue $a$ and $v$ an eigenvector of $R$ with eigenvalue $a^{-1}$ (or $v = 0$). We denote by
\begin{equation}\label{dimensions eigenspaces}
    d_u = \#\{\text{independent eigenvectors }e^L_a\}\,,\qquad d_v = \#\{\text{independent eigenvectors }e^R_{a^{-1}}\}\,,
\end{equation}
the dimensions of the two eigenspaces. Then $W_a$ is a rank-$d_v$ bundle over $\mathbb{P}^{d_u-1}\subseteq\mathbb{P}(A)$, of dimension $d_u-1+d_v$. The cases appearing in this work are:
\begin{equation}\label{fixed locus types}
    \begin{array}{cccc}
        \boldsymbol{(d_u,d_v)} & \textbf{Fixed locus }W_a & \textbf{compact} & \boldsymbol{b_2(W_a)} \\
        \hline
        (2,2) & \tilde{\mathcal{C}}\ \ (g\in\mathcal{K}) & \text{no} & 1 \\
        \hline
        (2,0) & \text{exceptional }\mathbb{P}^1 & \text{yes} & 1 \\
        \hline
        (1,0) & \text{point on the exceptional }\mathbb{P}^1 & \text{yes} & 0 \\
        \hline
        (1,1) & \mathbb{C}\text{ line in the fiber over a point of }\mathbb{P}^1 & \text{no} & 0
    \end{array}
\end{equation}
One can check that the cases $(2,1)$ and $(1,2)$, which would correspond to fixed divisors, never occur when $\det(L)\det(R) = 1$, consistently with the absence of pseudo-reflections discussed in section~\ref{sec: automorphisms}. The component $W_a$ is compact if and only if $d_v = 0$, that is, if and only if it lies in the exceptional curve. Replacing $(L,R)$ by another representative $(tL,t^{-1}R)$ of the same element of $\hat{\Gamma}$ sends $a\to ta$, but leaves the fixed locus unchanged. Note also that every fixed component meets the exceptional curve, either at the point $p_a$ or along the whole curve. Since the age is constant along a connected fixed component, it is enough to compute it at the points of the exceptional curve.

\subsubsection*{Ages and Betti numbers} 
Next, we compute the ages at the fixed points identified in the previous paragraph, which we will then need to derive the Betti numbers of the orbifolded threefold. Consider an element:
\begin{equation}
    g=(L,R).
\end{equation}
Since $L$ and $R$ have finite order, they are diagonalizable, with eigenvectors $e^L_{\lambda_i}$ and $e^R_{\mu_i}$, $i = 1,2$. We expand $u$ and $v$ on these eigenvectors:
\begin{equation}\label{eq: eigenbasis}
    u = A_1\,e^L_{\lambda_1}+A_2\,e^L_{\lambda_2}\,,\qquad v = B_1\,e^R_{\mu_1}+B_2\,e^R_{\mu_2}\,,
\end{equation}
so that $g$ acts diagonally on the new coordinates, as:
\begin{equation}
A_i\to\lambda_iA_i,\quad\quad B_i\to\mu_iB_i.
\end{equation}
In the chart $U_1$ of eq.~\eqref{eq: chart U1} we then have:
\begin{equation}
    (1,\xi_1,x,z)\ \longmapsto\ (\lambda_1,\lambda_2\,\xi_1,\mu_1\,x,\mu_2\,z)\ \sim\ \left(1,\frac{\lambda_2}{\lambda_1}\,\xi_1,\lambda_1\mu_1\,x,\lambda_1\mu_2\,z\right),
\end{equation}
where in the last step we used the $\mathbb{C}^*$ action~\eqref{C star action} with $\lambda = \lambda_1^{-1}$ in order to restore the gauge choice $A_1 = 1$. As a result, $g$ acts linearly and diagonally on $U_1\cong\mathbb{C}^3$:
\begin{equation}\label{eq: chart action U1}
    U_1:\quad(\xi_1,x,z)\ \longmapsto\ \left(\frac{\lambda_2}{\lambda_1}\,\xi_1,\ \lambda_1\mu_1\,x,\ \lambda_1\mu_2\,z\right),
\end{equation}
and similarly on $U_2$:
\begin{equation}\label{eq: chart action U2}
    U_2:\quad(\xi_2,w,y)\ \longmapsto\ \left(\frac{\lambda_1}{\lambda_2}\,\xi_2,\ \lambda_2\mu_1\,w,\ \lambda_2\mu_2\,y\right).
\end{equation}
The origin of $U_1$ is the point $p_{\lambda_1} = [e^L_{\lambda_1}]$ of the exceptional curve, while the origin of $U_2$ is $p_{\lambda_2} = [e^L_{\lambda_2}]$. Both points are fixed by $g$, and the weights of $g$ on their tangent spaces can be read off directly from eqs.~\eqref{eq: chart action U1} and~\eqref{eq: chart action U2}. For $(L,R)\in SU(2)\times SU(2)$, and setting:
\begin{equation}\lambda_1 = \lambda,\quad \lambda_2 = \lambda^{-1}, \quad \mu_1 = \mu, \quad \mu_2 = \mu^{-1},
\end{equation}
we see that the weights read:
\begin{equation}\label{eq: weights SU2}
    p_\lambda:\ \left(\lambda^{-2},\ \lambda\mu,\ \lambda\mu^{-1}\right),\qquad p_{\lambda^{-1}}:\ \left(\lambda^{2},\ \lambda^{-1}\mu,\ \lambda^{-1}\mu^{-1}\right).
\end{equation}
In each chart, the fixed locus of $g$ is the eigenspace of the linear action with weight one. As an example, if $\mu = \lambda$, the coordinate $z$ of $U_1$ has weight one, and $g$ fixes pointwise the line $\{\xi_1 = x = 0\}$, which the blow-down map sends to the $z$-axis $\{x = y = w = 0\}$ of the conifold. This is the line $W_\lambda$ with dimensions $(d_u,d_v) = (1,1)$, passing through the point $p_\lambda$ in the direction $e^R_{\lambda^{-1}}$. Writing the weights as $e^{2\pi ik_j/m}$, with $0\leq k_j<m$ and $m$ the order of $g$, the age at the fixed point is:
\begin{equation}\label{age formula}
    \text{age}(g,W_a) = \frac{k_1+k_2+k_3}{m}\,,
\end{equation}
where the weights equal to one, i.e.\ the directions along the fixed component, do not contribute. The age is an integer since the product of the three weights in eq.~\eqref{eq: chart action U1} is $\lambda_1\lambda_2\mu_1\mu_2 = \det(L)\det(R) = 1$, and the same holds for eq.~\eqref{eq: chart action U2}. Given that the two sets of weights in eq.~\eqref{eq: weights SU2} are inverse to each other, the ages at $p_\lambda$ and $p_{\lambda^{-1}}$ do not necessarily coincide, as we will see explicitly in section~\ref{sec: ADE}.\\

To make this procedure concrete, we go back to the example of the $\mathbb{Z}_2$ action generated by $M\to-M$, which we can represent as $g = (\mathbbm{1},-\mathbbm{1})$. Since $L = \mathbbm{1}$, every point of the exceptional curve is mapped to itself, and since $R = -\mathbbm{1}$ has no eigenvalue $1$, the fixed locus is the whole exceptional $\mathbb{P}^1$, of type $(2,0)$. By eq.~\eqref{eq: chart action U1}, the weights at any of its points are $(1,-1,-1)$, and the age equals one. This sector then produces exactly one compact crepant divisor, which is the surface $\mathbb{F}_0$, as expected.\\

\indent The computation that we have shown using the chart description can also be rephrased in a chart-independent fashion, which will be convenient in the explicit examples. To see it, notice that fixing the gauge as done above amounts to replacing $g$ by the compensated element, using the rescaling freedom:
\begin{equation}\label{compensated g}
    g' = (a^{-1}L,\ a\,R)\,,
\end{equation}
with $a$ the eigenvalue of eq.~\eqref{fixed locus def}, which induces the same map as $g$ on $\tilde{\mathcal{C}}$, but keeps the representative point $(u_0,v_0)\in\mathbb{C}^4$ of $P$ fixed. The tangent direction to the $\mathbb{C}^*$-orbit through $(u_0,v_0)$ is obtained by differentiating eq.~\eqref{C star action} with respect to $\lambda$, which gives $(u_0,-v_0)$, so that:
\begin{equation}\label{tangent space}
    T_P\tilde{\mathcal{C}} = \mathbb{C}^4/\mathbb{C}\cdot(u_0,-v_0)\,.
\end{equation}
Since $g'$ fixes $u_0$ and $v_0$ separately, it acts on $(u_0,-v_0)$ with eigenvalue one. Hence, the weights of $g$ on $T_P\tilde{\mathcal{C}}$ are the four eigenvalues of $g'$ on $\mathbb{C}^4$, with exactly one eigenvalue $1$ removed. In the diagonal basis, the eigenvalues of $g' = (\lambda_1^{-1}L,\lambda_1R)$ are:
\begin{equation}
 (1,\lambda_2/\lambda_1,\lambda_1\mu_1,\lambda_1\mu_2),    
\end{equation}
which indeed reproduce eq.~\eqref{eq: chart action U1}.

From this chart-independent formulation it is easy to show that the age depends solely on the dimension and type of the fixed component $W_a$. For any non-trivial element $g\in\hat{\Gamma}$ we obtain:
\begin{itemize}
    \item if the fixed component $W_a$ is a curve, exactly one of the weights on the tangent space is equal to one, namely the one along $W_a$. The remaining two weights are inverses of each other, hence their normalized exponents sum to $m$ and the age is equal to one.
    This applies both to the exceptional curve $\mathbb{P}^1$ of type $(2,0)$ and to the lines in the fiber of type $(1,1)$.
    \item if $W_a$ consists of isolated points on the exceptional curve, none of the tangent weights equals one. Since the weights at $p_{\lambda^{-1}}$ are the inverses of those at $p_\lambda$, their ages satisfy:
    \begin{equation}
        \text{age}(g,p_\lambda) + \text{age}(g,p_{\lambda^{-1}}) = 3\,.
    \end{equation}
    Consequently, the weight at one of the fixed points has age one, while the other has age two.
\end{itemize}
We summarize the connection between the geometry of the fixed locus and the resulting ages in eq.~\eqref{tab: age summary}:
\begin{equation}\label{tab: age summary}
    \begin{array}{cccc}
        \boldsymbol{(d_u,d_v)} & \textbf{Fixed locus }W_a & \textbf{Dimension} & \textbf{Age} \\
        \hline
        (2,0) & \text{exceptional }\mathbb{P}^1 & 1 & 1 \\
        \hline
        (1,1) & \mathbb{C}\text{ line in the fiber} & 1 & 1 \\
        \hline
        (1,0) & \text{two points on }\mathbb{P}^1 & 0 & 1\text{ and }2
    \end{array}
\end{equation}

We can now use the ages of the elements of $\hat{\Gamma}$ to compute the Betti numbers of the crepant resolution. The counting of divisors differs from the case of $\mathbb{C}^3/\Gamma$, since $\tilde{\mathcal{C}}$ has a non-trivial class in $H_2$, and since the fixed locus of a single element can have several connected components, possibly with different ages. The relevant objects for this computation are the \textit{sectors}. A sector is a pair $(g,W)$, where $g$ is a representative of a conjugacy class of $\hat{\Gamma}$ and $W$ is an orbit, under the centralizer $C_{\hat{\Gamma}}(g)$, of connected components of the fixed locus of $g$ on $\tilde{\mathcal{C}}$. The reason for this definition is the following: two components of the fixed locus of $g$ which are exchanged by an element $h$ commuting with $g$ are mapped to the same locus of $\tilde{\mathcal{C}}/\hat{\Gamma}$, and hence they give rise to a single exceptional divisor. Instead, components related by an element that does not commute with $g$ are fixed by different elements of the conjugacy class of $g$, and they are already accounted for by choosing one representative per class.\\
\indent In terms of the elements of $\Gamma$, the centralizer reads:
\begin{equation}\label{centralizer formula}
    C_{\hat{\Gamma}}(g) = \left\{h\in\Gamma\ \text{ s.t. }\ hgh^{-1}\in g\,\mathcal{K}\right\}/\mathcal{K}\,.
\end{equation}
When $\mathcal{K} = \{\mathbbm{1},c\}\cong\mathbb{Z}_2$, with $c = (-\mathbbm{1},-\mathbbm{1})$, the condition reads $hgh^{-1} = \pm g$. An element $h$ with $hgh^{-1} = c\,g$ maps the eigenvectors of $L$ with eigenvalue $a$ to eigenvectors with eigenvalue $-a$, and hence the component $W_a$ to $W_{-a}$, which is again a fixed component of $g$, since $c\,g$ and $g$ represent the same element of $\hat{\Gamma}$. Conversely, an element with $hgh^{-1} = g$ preserves every component. In particular, two components can be exchanged even when $\hat{\Gamma}$ is abelian, and this happens precisely through the elements with $hgh^{-1} = c\,g$: we will see an example in section~\ref{sec: E7 Seiberg}. Components in the same orbit have the same age, thus every sector has a well-defined age, and we denote the set of sectors of age $k$ by:
\begin{equation}\label{sector sets}
    \mathcal{S}_k = \left\{\text{sectors }(g,W)\ \text{with}\ \text{age}(g,W) = k\right\},\qquad k = 0,1,2\,.
\end{equation}
Since $\hat{\Gamma}$ acts faithfully, the age vanishes only on the \textit{identity sector}, corresponding to the identity element, which fixes the whole resolved conifold: $\mathcal{S}_0 = \{(\mathbbm{1},\tilde{\mathcal{C}})\}$.

The crepant resolution $\tilde{X}$ of $X = \mathcal{C}/\hat{\Gamma}$ is obtained by resolving the quotient singularities of $\tilde{\mathcal{C}}/\hat{\Gamma}$:
\begin{equation}\label{crepant res X}
    \tilde{X}\longrightarrow\tilde{\mathcal{C}}/\hat{\Gamma}\longrightarrow\mathcal{C}/\hat{\Gamma}\,.
\end{equation}
Its Betti numbers coincide with those of the orbifold cohomology of $\tilde{\mathcal{C}}/\hat{\Gamma}$ \cite{batyrev1996strong}, in which each sector contributes the cohomology of its fixed locus, shifted in degree by twice its age:
\begin{equation}\label{orbifold betti}
    b_{2i}(\tilde{X}) = \sum_{k=0}^{2}\ \sum_{(g,W)\in\mathcal{S}_k}b_{2i-2k}(W)^{C_{\hat{\Gamma}}(g)}\,,
\end{equation}
where $b_j(W)^{C_{\hat{\Gamma}}(g)}$ is the dimension of the $C_{\hat{\Gamma}}(g)$-invariant part of $H^j(W,\mathbb{Q})$, and $b_j = 0$ for $j<0$. In our examples, the fixed locus $W$ of any non-trivial element belongs to one of the three geometric types of eq.~\eqref{fixed locus types}: the exceptional curve $\mathbb{P}^1$, an isolated point ``$\text{pt}$'', or a non-compact complex line $\mathbb{C}$ along the fibers. 

We denote by $|\mathcal{S}_k|$ the cardinality of $\mathcal{S}_k$, namely the total number of such sectors. The identity sector is the unique sector of age zero, $\mathcal{S}_0 = \{(\mathbbm{1},\tilde{\mathcal{C}})\}$, so that $|\mathcal{S}_0| = 1$. According to the geometry of the fixed locus $W$, we partition the set of age-one sectors into three disjoint subsets:
\begin{equation}\label{S1 splitting}
    \mathcal{S}_1 = \mathcal{S}_1^{\mathbb{P}^1}\sqcup\mathcal{S}_1^{\text{pt}}\sqcup\mathcal{S}_1^{\text{nc}}\,,
\end{equation}
which are defined as follows:
\begin{itemize}
    \item $\mathcal{S}_1^{\mathbb{P}^1}$ is the set of age-one sectors fixing the exceptional curve $\mathbb{P}^1$ (type $(2,0)$);
    \item $\mathcal{S}_1^{\text{pt}}$ is the set of age-one sectors with fixed isolated points on $\mathbb{P}^1$ (type $(1,0)$);
    \item $\mathcal{S}_1^{\text{nc}}$ is the set of age-one sectors which fix a complex line in the fibers (type $(1,1)$).
\end{itemize}
The total number of age-one sectors is thus:
\begin{equation}
    |\mathcal{S}_1| = |\mathcal{S}_1^{\mathbb{P}^1}|+|\mathcal{S}_1^{\text{pt}}|+|\mathcal{S}_1^{\text{nc}}|.
\end{equation}
Every age-two sector, on the other hand, has isolated fixed points, and therefore we obtain:
\begin{equation}
 \mathcal{S}_2 = \mathcal{S}_2^{\text{pt}}.   
\end{equation}

The age-two sectors are in one-to-one correspondence with $\mathcal{S}_1^{\text{pt}}$ via the inversion $(g,W)\mapsto(g^{-1},W)$. As a result the number of age-two sectors matches the number of isolated age-one fixed points:
\begin{equation}\label{S2 equals S1pt}
    |\mathcal{S}_2| = |\mathcal{S}_1^{\text{pt}}|\,.
\end{equation}

We can now evaluate the orbifold Betti numbers of eq.~\eqref{orbifold betti} explicitly on each type of fixed locus:
\begin{equation}\label{general formula betti}
\begin{split}
    b_2(\tilde{X}) &= \underbrace{b_2(\tilde{\mathcal{C}})^{\hat{\Gamma}}}_{\mathcal{S}_0} + \underbrace{|\mathcal{S}_1^{\mathbb{P}^1}|\,b_0(\mathbb{P}^1) + |\mathcal{S}_1^{\text{pt}}|\,b_0(\text{pt}) + |\mathcal{S}_1^{\text{nc}}|\,b_0(\mathbb{C})}_{\mathcal{S}_1}\,, \\
    b_4(\tilde{X}) &= \underbrace{b_4(\tilde{\mathcal{C}})^{\hat{\Gamma}}}_{\mathcal{S}_0} + \underbrace{|\mathcal{S}_1^{\mathbb{P}^1}|\,b_2(\mathbb{P}^1) + |\mathcal{S}_1^{\text{pt}}|\,b_2(\text{pt}) + |\mathcal{S}_1^{\text{nc}}|\,b_2(\mathbb{C})}_{\mathcal{S}_1} + \underbrace{|\mathcal{S}_2|\,b_0(\text{pt})}_{\mathcal{S}_2}\,.
\end{split}
\end{equation}
Since every connected component has $b_0 = 1$, while $b_2(\mathbb{P}^1) = 1$ and $b_2(\text{pt}) = b_2(\mathbb{C}) = 0$, and recalling that $b_2(\tilde{\mathcal{C}})^{\hat{\Gamma}} = 1$ and $b_4(\tilde{\mathcal{C}}) = 0$, we see that eq.~\eqref{general formula betti} simplifies to:
\begin{equation}
    b_2(\tilde{X}) = 1 + |\mathcal{S}_1|\,,\qquad b_4(\tilde{X}) = |\mathcal{S}_1^{\mathbb{P}^1}| + |\mathcal{S}_2| = |\mathcal{S}_1^{\mathbb{P}^1}| + |\mathcal{S}_1^{\text{pt}}|\,.
\end{equation}
For $\mathbb{C}^3/\Gamma$ the role of $\tilde{\mathcal{C}}$ is played by $\mathbb{C}^3$, which has $b_2 = b_4 = 0$ and no exceptional curve, and every fixed locus is a linear subspace, with $b_2 = 0$. Eq.~\eqref{general formula betti} then reduces to the classic Ito-Reid result \cite{ItoReid}:
\begin{equation}
b_2 = |\mathcal{S}_1|,\quad\quad b_4 = |\mathcal{S}_2|.    
\end{equation}

Each age-one sector in $\mathcal{S}_1$ produces a crepant divisor. This divisor is compact if and only if its image under the blow-down to $\mathcal{C}/\hat{\Gamma}$ is a point, which occurs precisely when $W$ lies in the exceptional curve ($d_v = 0$), that is, for $W\in\mathcal{S}_1^{\mathbb{P}^1}\sqcup\mathcal{S}_1^{\text{pt}}$. Together with eq.~\eqref{r f homology}, the Coulomb branch rank $r$ and flavor symmetry rank $f$ of the engineered 5d SCFT are therefore given by:
\begin{equation}\label{r f sectors}
\begin{split}
    r &= b_4(\tilde{X}) = |\mathcal{S}_1^{\mathbb{P}^1}| + |\mathcal{S}_1^{\text{pt}}| = \#\{\text{compact crepant divisors}\}\,,\\
    f &= b_2(\tilde{X}) - b_4(\tilde{X}) = 1 + |\mathcal{S}_1^{\text{nc}}|\,.
\end{split}
\end{equation}

\subsection{5d pure SYM from ADE orbifolds}\label{sec: ADE}

As a first application of the method of section~\ref{sec: small resolution}, we consider a finite subgroup $\hat{G}\subset SU(2)$ acting only on the doublet $A$, through its defining two-dimensional representation $\rho$, and leaving the doublet $B$ invariant:
\begin{equation}\label{ADE action}
    L = \rho(\gamma)\,,\qquad R = \mathbbm{1}\,,\qquad\gamma\in\hat{G}\,.
\end{equation}
By the McKay correspondence, the finite subgroups of $SU(2)$ are labeled by the simply-laced Lie algebras $\mathfrak{g}$: the cyclic groups $\mathbb{Z}_n$ correspond to $A_{n-1}$, the binary dihedral groups $\hat{D}_n$, of order $4n$, to $D_{n+2}$, and the binary tetrahedral, octahedral and icosahedral groups $\hat{E}_6$, $\hat{E}_7$, $\hat{E}_8$ to $E_6$, $E_7$, $E_8$. In all cases the number $|I|$ of conjugacy classes of $\hat{G}$ equals the number of nodes of the affine Dynkin diagram of $\mathfrak{g}$, i.e.\:
\begin{equation}
   |I| = \operatorname{rk}\mathfrak{g}+1.  
\end{equation}
In this section we show that M-theory on $\mathcal{C}/\hat{G}$ engineers a 5d SCFT with:
\begin{equation}
 r = \operatorname{rk}\mathfrak{g},\quad\quad f = 1,    
\end{equation}
and defect group $\mathbb{D} = Z(G)\oplus Z(G)$, where $Z(G)$ is the center of the simply-connected group $G$ with Lie algebra $\mathfrak{g}$. This is precisely what is expected for the 5d SCFT whose gauge theory phase is the pure $\mathcal{N}=1$ super Yang-Mills (SYM) theory with gauge group $G$ \cite{Katz:1996fh,Intriligator:1997pq}.\\

We start from the analysis of the geometry of the orbifolded threefolds. Notice that by eq.~\eqref{kernel K}, $R = \mathbbm{1}$ forces $t = 1$, so that the kernel $\mathcal{K}$ is trivial and the group acting on the geometry is simply $\Gamma = \hat{\Gamma}\cong\hat{G}$. On the small resolution~\eqref{res conifold}, $\hat{G}$ acts on the base $\mathbb{P}(A)$ as
\begin{equation}
 [u]\to[Lu], 
\end{equation}
while in the flopped resolution, defined by $v\neq0$, the base $\mathbb{P}(B)$ is fixed and $\hat{G}$ only acts on the fibers $\mathcal{O}(-1)\otimes A$. In the latter description, the orbifold is a fibration over $\mathbb{P}^1$ whose fiber is the Du Val singularity $\mathbb{C}^2/\hat{G}$, i.e.\ the standard geometric engineering of the pure SYM theory with gauge algebra $\mathfrak{g}$: the resolution of the fibers produces $\operatorname{rk}\mathfrak{g}$ ruled surfaces over $\mathbb{P}^1$, intersecting as the Dynkin diagram of $\mathfrak{g}$. Moreover, M2-branes wrapping their fibers give the W-bosons, and those wrapping the base give the instantons. Since the Betti numbers of a crepant resolution do not depend on the chosen resolution \cite{batyrev1996strong}, we can equally compute them on $\tilde{\mathcal{C}}/\hat{G}$, where $\hat{G}$ acts on the base, which gives a simple illustration of the method of section~\ref{sec: small resolution}.\\

\indent To see this computation concretely, let $g = (L,\mathbbm{1})$ be a non-trivial element. If $L = -\mathbbm{1}$, which belongs to $\hat{G}$ for all groups except $\mathbb{Z}_n$ with $n$ odd, every point of the exceptional curve is fixed with $a = -1$, while no fiber direction is fixed, since $R = \mathbbm{1}$. The fixed locus is the exceptional $\mathbb{P}^1$, with weights $(1,-1,-1)$ and age one. If instead $L\neq\pm\mathbbm{1}$, its eigenvalues $\lambda^{\pm1}$ are distinct, and $g$ fixes the two points $p_\lambda$ and $p_{\lambda^{-1}}$ of the exceptional curve, with no fixed direction in the fiber. By eq.~\eqref{eq: weights SU2} with $\mu = 1$, the weights read:
\begin{equation}\label{ADE weights}
    p_\lambda:\ \left(\lambda^{-2},\ \lambda,\ \lambda\right),\qquad p_{\lambda^{-1}}:\ \left(\lambda^{2},\ \lambda^{-1},\ \lambda^{-1}\right).
\end{equation}
Choosing $\lambda = e^{2\pi i k/m}$, with $m$ the order of $g$ and $0<k<m/2$, the ages are:
\begin{equation}\label{ADE ages}
    \text{age}(g,p_\lambda) = \frac{(m-2k)+k+k}{m} = 1\,,\qquad\text{age}(g,p_{\lambda^{-1}}) = \frac{2k+(m-k)+(m-k)}{m} = 2\,.
\end{equation}
Because $p_\lambda$ and $p_{\lambda^{-1}}$ have different ages, they are never identified by the centralizer. Hence every conjugacy class of $\hat{G}$ besides $\{\mathbbm{1}\}$ and $\{-\mathbbm{1}\}$ yields one age-one and one age-two point sector, while $\{-\mathbbm{1}\}$ gives $(-\mathbbm{1},\mathbb{P}^1)$. There are no non-compact sectors, and $\mathcal{C}/\hat{G}$ has an isolated singularity. For the groups containing $-\mathbbm{1}$ we find:
\begin{equation}\label{ADE sectors}
    |\mathcal{S}_1^{\mathbb{P}^1}| = 1\,,\qquad|\mathcal{S}_1^{\text{pt}}| = |\mathcal{S}_2| = |I|-2\,,\qquad|\mathcal{S}_1^{\text{nc}}| = 0\,,
\end{equation}
while for $\mathbb{Z}_n$ with $n$ odd one has:
\begin{equation}
 |\mathcal{S}_1^{\mathbb{P}^1}| = 0, \quad\quad |\mathcal{S}_1^{\text{pt}}| = |\mathcal{S}_2| = n-1 = |I|-1.    
\end{equation}
In both cases, eqs.~\eqref{general formula betti} and~\eqref{r f sectors} give:
\begin{equation}\label{ADE ranks}
    b_2 = |I|\,,\qquad b_4 = |I|-1\,,\qquad r = |I|-1 = \operatorname{rk}\mathfrak{g}\,,\qquad f = 1\,,
\end{equation}
which reproduce the rank of the pure $G$ gauge theory, along with its $U(1)$ instanton symmetry.

The BPS quiver for these orbifolds of the conifold has a universal structure. The doublets transform as:
\begin{equation}
  \rho_A = \rho,\quad\quad \rho_B = 2\cdot\mathbf{1},   
\end{equation}
so that the quiver has $2|I|$ nodes $1_i$ and $2_i$, with $i\in I$. Since the $B$-fields transform trivially, there is a pair of arrows $2_i\rightrightarrows1_i$ for each $i\in I$, forming a Kronecker subquiver for each node of the affine Dynkin diagram. By the McKay correspondence, the multiplicity of $\rho_j$ in $\rho_i\otimes\rho$ is the adjacency matrix of the affine Dynkin diagram, so that the $A$-fields give one arrow $1_i\to2_j$ and one arrow $1_j\to2_i$ for every edge between the nodes $i$ and $j$. In other words, the quiver is obtained from the BPS quiver of the 4d $\mathcal{N}=2$ pure SYM theory with gauge algebra $\mathfrak{g}$, which consists of one Kronecker subquiver for each node of the Dynkin diagram of $\mathfrak{g}$, connected according to its edges \cite{Alim:2011kw}, by adding an affine Kronecker subquiver, associated with the affine node of the extended Dynkin diagram and attached to the others through the affine edges.\footnote{This is consistent with the 4d/5d matching of BPS quivers discussed in \cite{Closset:2019juk}.} One finds that the Smith normal form of $\mathcal{B}$ always has exactly two vanishing entries, so that $f+1 = 2$, and eqs.~\eqref{nodes formula} and~\eqref{rank B formula} give:
\begin{equation}
    r = \frac{n-(f+1)}{2} = \frac{2|I|-2}{2} = \operatorname{rk}\mathfrak{g}\,,
\end{equation}
in agreement with eq.~\eqref{ADE ranks}. The torsion entries of the Smith normal form give the defect groups collected in table~\eqref{tab: ADE}, which we discuss family by family below.

\subsubsection*{$A_{n-1}$: cyclic groups and pure $SU(n)$}

Let $\Gamma = \mathbb{Z}_n$ act on $A$ through:
\begin{equation}\label{Zn action}
    L = P_\omega^k\,,\qquad R = \mathbbm{1}\,,\qquad P_\omega = \begin{pmatrix}\omega & 0\\ 0 & \omega^{-1}\end{pmatrix},\qquad\omega = e^{\frac{2\pi i}{n}}\,,\qquad k = 0,\dots,n-1\,.
\end{equation}
The generator $g = (P_\omega,\mathbbm{1})$ acts on the arrows as:
\begin{equation}
 A_1\to\omega A_1, \quad A_2\to\omega^{-1}A_2, \quad B_i\to B_i, 
\end{equation}
and by eq.~\eqref{conifold MF} it acts on the conifold coordinates as:
\begin{equation}\label{Zn mesons}
    (x,y,z,w)\longmapsto(\omega\,x,\ \omega^{-1}y,\ \omega\,z,\ \omega^{-1}w)\,.
\end{equation}
Since the action is diagonal, $\mathcal{C}/\mathbb{Z}_n$ is toric: it is the cone over the Sasaki-Einstein manifold $Y^{n,0}\cong T^{1,1}/\mathbb{Z}_n$ \cite{Martelli:2004wu}, whose toric diagram is a parallelogram with $n-1$ interior points, and which is known to engineer pure $SU(n)$ at vanishing Chern-Simons level \cite{Intriligator:1997pq,Closset:2019juk}.

The standard basis diagonalizes every element, so that the fixed points of $g^k$ with $2k\neq0$ mod $n$ are the origins $p_{\omega^k} = [e_1]$ and $p_{\omega^{-k}} = [e_2]$ of the charts $U_1$ and $U_2$. For $n = 3$, eq.~\eqref{ADE weights} gives the weights $(\omega,\omega,\omega)$ at $[e_1]$ and $(\omega^2,\omega^2,\omega^2)$ at $[e_2]$ for the generator $g$, and the opposite assignment for $g^2$. Thus, around each of the two points the stabilizer $\mathbb{Z}_3$ simply acts as the $\frac13(1,1,1)$ action, whose crepant resolution introduces a compact $\mathbb{P}^2$ divisor, and we find $r = 2$ and $f = 1$. In this resolution the two compact divisors are both isomorphic to $\mathbb{P}^2$, connected by the image of the exceptional curve, whereas in the resolution obtained from the flopped small resolution they are two ruled surfaces intersecting along a curve, which is what we expect from the gauge theory phase of $SU(3)_0$. The two resolutions are related by flops, and they have the same Betti numbers. For $n = 2$ the generator is $(-\mathbbm{1},\mathbbm{1})$, which is equivalent to $(\mathbbm{1},-\mathbbm{1})$, i.e.\ $M\to-M$: in this fashion we recover the cone over $\mathbb{F}_0$, which engineers pure $SU(2)$.

\begin{figure}[H]
    \centering
    \begin{tikzpicture}[
        gauge1/.style={circle, draw, minimum size=7.5mm, inner sep=1pt, fill=blue!10, thick},
        gauge2/.style={circle, draw, minimum size=7.5mm, inner sep=1pt, fill=red!10, thick},
        Aarrow/.style={->, thick, >=stealth, blue},
        Barrow/.style={->, thick, >=stealth, red}
    ]
    \foreach \j/\x/\y in {0/0/2.2, 1/2.8/-1.6, 2/-2.8/-1.6} {
        \node[gauge1] (1_\j) at (\x, \y+0.7) {$1_{\j}$};
        \node[gauge2] (2_\j) at (\x, \y-0.7) {$2_{\j}$};
        \draw[Barrow] (2_\j.110) -- (1_\j.250);
        \draw[Barrow] (2_\j.70) -- (1_\j.290);
    }
    \foreach \src/\dst in {0/1, 0/2} {
        \draw[Aarrow] (1_\src) -- (2_\dst);
        \draw[Aarrow] (1_\dst) -- (2_\src);
    }
    \draw[Aarrow] (1_2.340) -- (2_1.160);
    \draw[Aarrow] (1_1.200) -- (2_2.20);
    \end{tikzpicture}
    \caption{McKay quiver for the orbifold of the conifold by $\mathbb{Z}_3$ acting on the doublet $A$, which engineers pure $SU(3)_0$. Every node of the affine $A_2$ Dynkin diagram is replaced by a Kronecker subquiver $2_j\rightrightarrows1_j$ (red arrows, representing the $B$-fields), while the $A$-fields $1_j\to2_{j\pm1}$ (blue arrows) connect the subquivers along the edges of the diagram.}
    \label{fig: Z3 quiver}
\end{figure}
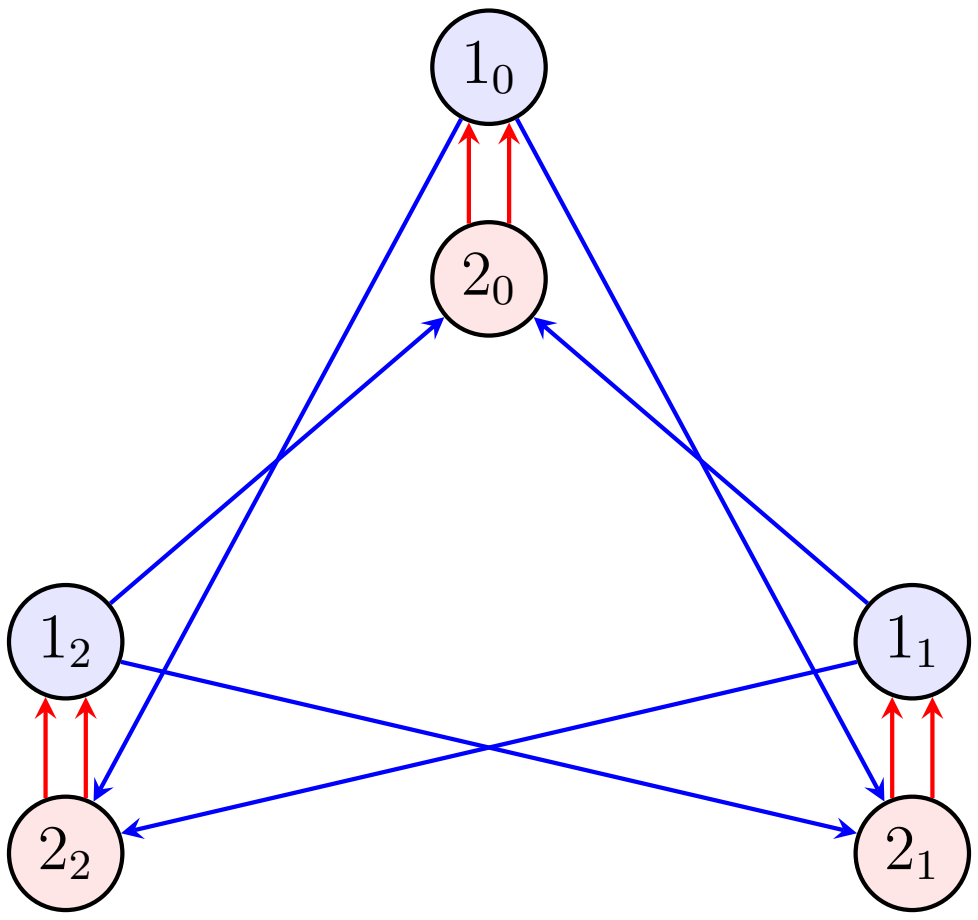

By eq.~\eqref{eq: McKay rule}, with $\rho_A = \chi_1\oplus\chi_{-1}$ and $\rho_B = 2\chi_0$, where $\chi_j$ is the representation on which $g$ acts as $\omega^j$, the quiver has $2n$ nodes $1_j$, $2_j$, with arrows:
\begin{equation}\label{Zn quiver}
    A:\ 1_j\rightarrow2_{j+1}\,,\quad1_j\rightarrow2_{j-1}\,,\qquad B:\ 2_j\rightrightarrows1_j\,,\qquad j\in\mathbb{Z}_n\,.
\end{equation}
For $n = 2$ the two $A$-arrows leaving $1_j$ have the same target, and we recover the quiver of the cone over $\mathbb{F}_0$ of figure~\ref{fig: F0 quiver}. The quiver for $n = 3$ is depicted in figure~\ref{fig: Z3 quiver}. In general, the Smith normal form of $\mathcal{B}$ has $2(n-2)$ entries equal to $1$, two entries equal to $n$ and two vanishing entries, so that the defect group is:
\begin{equation}\label{Zn defect group}
    \mathbb{D} = \mathbb{Z}_n\oplus\mathbb{Z}_n\,.
\end{equation}

\subsubsection*{$D_{n+2}$: binary dihedral groups and pure $Spin(2n+4)$}

The binary dihedral group $\hat{D}_n$, which has order $4n$, is generated by:
\begin{equation}\label{Dn hat generators}
    a = \begin{pmatrix}\zeta & 0\\ 0 & \zeta^{-1}\end{pmatrix},\qquad b = \begin{pmatrix}0 & -1\\ 1 & 0\end{pmatrix},\qquad\zeta = e^{\frac{i\pi}{n}}\,,
\end{equation}
with relations:
\begin{equation}
  a^{2n} = \mathbbm{1},\quad b^2 = a^n = -\mathbbm{1},\quad bab^{-1} = a^{-1}.   
\end{equation}
Its $n+3$ conjugacy classes are:
\begin{equation}\label{Dn hat classes}
    \{\mathbbm{1}\}\,,\qquad\{-\mathbbm{1}\}\,,\qquad\{a^k,a^{-k}\}\,,\ k = 1,\dots,n-1\,,\qquad\{ba^{2j}\}_{j}\,,\qquad\{ba^{2j+1}\}_{j}\,,
\end{equation}
in agreement with the $n+3$ nodes of the affine $D_{n+2}$ Dynkin diagram. For $n = 2$ we recover the quaternion group $Q_8\cong\hat{D}_2$, generated by:
\begin{equation}\label{Q8 matrices}
    I = \begin{pmatrix} i & 0 \\ 0 & -i\end{pmatrix},\qquad J = \begin{pmatrix} 0 & -1 \\ 1 & 0\end{pmatrix},\qquad K = I\cdot J\,,
\end{equation}
with the five conjugacy classes:
\begin{equation}
\{\mathbbm{1}\},\quad \{-\mathbbm{1}\},\quad \{\pm I\},\quad \{\pm J\},\quad\{\pm K\}.    
\end{equation}

The element $-\mathbbm{1} = a^n$ fixes the exceptional curve, while the elements $a^k$, with $k\neq0,n$, and $ba^j$, whose eigenvalues are $\zeta^{\pm k}$ and $\pm i$, respectively, fix two points of the exceptional curve with ages one and two. As an example, consider the element $g = (I,\mathbbm{1})$ in $Q_8$. Its fixed points $p_i = [e_1]$ and $p_{-i} = [e_2]$ are the origins of $U_1$ and $U_2$, and by eq.~\eqref{ADE weights} with $\lambda = i$:
\begin{equation}\label{Q8 ages}
    p_i:\ (-1,i,i)\,,\ \ \text{age} = \tfrac{2+1+1}{4} = 1\,,\qquad p_{-i}:\ (-1,-i,-i)\,,\ \ \text{age} = \tfrac{2+3+3}{4} = 2\,.
\end{equation}
Equivalently, at $p_i$ the compensated element~\eqref{compensated g} is $g' = (-iI,\,i\mathbbm{1})$, with spectrum $(1,-1,i,i)$, while at $p_{-i}$ it is $g' = (iI,-i\mathbbm{1})$, with spectrum $(-1,1,-i,-i)$. Around $p_i$ the element $g$ thus acts as $\frac14(2,1,1)$, and around $p_{-i}$ as $\frac14(2,3,3)$. As we have mentioned, this is a new feature compared to the usual case of $\mathbb{C}^3/\Gamma$, where the fixed locus of every element is a connected linear subspace with a single age. For $Q_8$ we then find $|\mathcal{S}_1^{\mathbb{P}^1}| = 1$, from the class of $-\mathbbm{1}$, and $|\mathcal{S}_1^{\text{pt}}| = |\mathcal{S}_2| = 3$, from the classes of $\pm I$, $\pm J$ and $\pm K$, obtaining:
\begin{equation}
b_2 = 5, \quad b_4 = 4 \quad \Rightarrow \quad r = 4,\quad f = 1,     
\end{equation}
as expected for pure $Spin(8)$. In general, eq.~\eqref{ADE ranks} gives $r = n+2$ and $f = 1$, the rank of $Spin(2n+4)$ and its instanton symmetry.

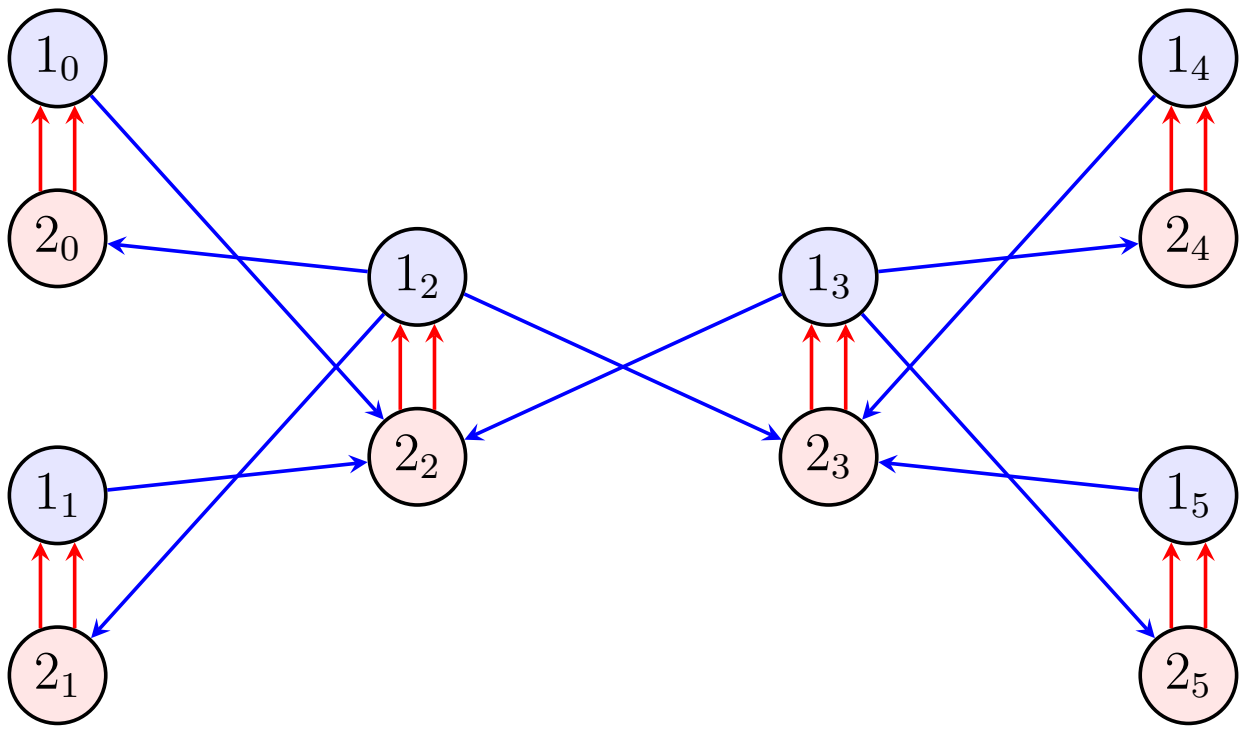
\begin{figure}[H]
    \centering
    \scalebox{0.85}{
    \begin{tikzpicture}[
        gauge1/.style={circle, draw, minimum size=7.5mm, inner sep=1pt, fill=blue!10, thick},
        gauge2/.style={circle, draw, minimum size=7.5mm, inner sep=1pt, fill=red!10, thick},
        Aarrow/.style={->, thick, >=stealth, blue},
        Barrow/.style={->, thick, >=stealth, red}
    ]
    \foreach \n/\x/\y in {
        0/-4.4/1.7, 1/-4.4/-1.7,
        2/-1.6/0,   3/1.6/0,
        4/4.4/1.7,  5/4.4/-1.7
    } {
        \node[gauge1] (1_\n) at (\x, \y+0.7) {$1_{\n}$};
        \node[gauge2] (2_\n) at (\x, \y-0.7) {$2_{\n}$};
        \draw[Barrow] (2_\n.110) -- (1_\n.250);
        \draw[Barrow] (2_\n.70) -- (1_\n.290);
    }

    \draw[Aarrow] (1_2.340) -- (2_3.160);
    \draw[Aarrow] (1_3.200) -- (2_2.20);

    \draw[Aarrow] (1_0) -- (2_2);
    \draw[Aarrow] (1_2) -- (2_0);
    \draw[Aarrow] (1_1) -- (2_2);
    \draw[Aarrow] (1_2) -- (2_1);

    \draw[Aarrow] (1_3) -- (2_4);
    \draw[Aarrow] (1_4) -- (2_3);
    \draw[Aarrow] (1_3) -- (2_5);
    \draw[Aarrow] (1_5) -- (2_3);
    \end{tikzpicture}
    }
    \caption{McKay quiver for the untwisted $\hat{D}_3$ orbifold of the conifold, with $12$ nodes, which engineers pure $Spin(10)$. Every node of the affine $D_5$ Dynkin diagram is replaced by a Kronecker subquiver (red arrows, representing the $B$-fields), while the $A$-fields (blue arrows) connect the subquivers according to the affine adjacency matrix.}
    \label{fig: D5 quiver}
\end{figure}

The quiver is obtained from the affine $D_{n+2}$ Dynkin diagram by replacing every node with a Kronecker subquiver. It is depicted for $n = 2$ in figure~\ref{fig: Q8xZ2 quiver}, and for $n = 3$ ($\hat{D}_3$, engineering pure $Spin(10)$) in figure~\ref{fig: D5 quiver}. Its defect group depends on the parity of $n$:
\begin{equation}\label{Dn defect group}
    \mathbb{D} = \begin{cases}
        (\mathbb{Z}_2\oplus\mathbb{Z}_2)\oplus(\mathbb{Z}_2\oplus\mathbb{Z}_2)\,, & n\text{ even}\,,\\
        \mathbb{Z}_4\oplus\mathbb{Z}_4\,, & n\text{ odd}\,,
    \end{cases}
\end{equation}
in agreement with the center of $Spin(2n+4)$, which is $\mathbb{Z}_2\oplus\mathbb{Z}_2$ for $n$ even and $\mathbb{Z}_4$ for $n$ odd. We verified eqs.~\eqref{Zn defect group} and~\eqref{Dn defect group} explicitly for $n\leq6$ with the companion notebook.

\subsubsection*{$E_{6,7,8}$: binary polyhedral groups}

The binary tetrahedral group $\hat{E}_6$, of order 24, is obtained by adding to the generators $I,J$ of eq.~\eqref{Q8 matrices} the element of order three:
\begin{equation}\label{E6 generator S}
    S = -\frac{1}{2}\left(\mathbbm{1}+I+J+K\right) = \frac{1}{2}\begin{pmatrix}
        -1-i & 1+i \\
        -1+i & -1+i
    \end{pmatrix}.
\end{equation}
The group $\hat{E}_6$ has seven conjugacy classes:
\begin{equation}\label{E6 classes}
    \{\mathbbm{1}\}\,,\quad\{-\mathbbm{1}\}\,,\quad C_4 = \{\pm I,\pm J,\pm K\}\,,\quad C_3^\pm\,,\quad C_6^\pm = -C_3^\pm\,,
\end{equation}
where $C_3^+\ni S$ and $C_3^-\ni S^2 = S^{-1}$ contain four elements each. The eigenvalues are $\pm i$ on $C_4$, $(\omega,\omega^2)$ on $C_3^\pm$ and $(-\omega,-\omega^2)$ on $C_6^\pm$, with $\omega = e^{2\pi i/3}$. Note that $S$ and $S^{-1}$ have the same spectrum, but they are not conjugate in $\hat{E}_6$. The binary octahedral group $\hat{E}_7$, of order 48, is obtained by adding the element $(\mathbbm{1}+I)/\sqrt{2}$, and the binary icosahedral group $\hat{E}_8$, of order 120, is generated by $S$ and by the element
\begin{equation}
   \frac12\left(\varphi\,\mathbbm{1}+\varphi^{-1}I+J\right),  
\end{equation}
where $\varphi = \frac{1+\sqrt5}{2}$ is the golden ratio.

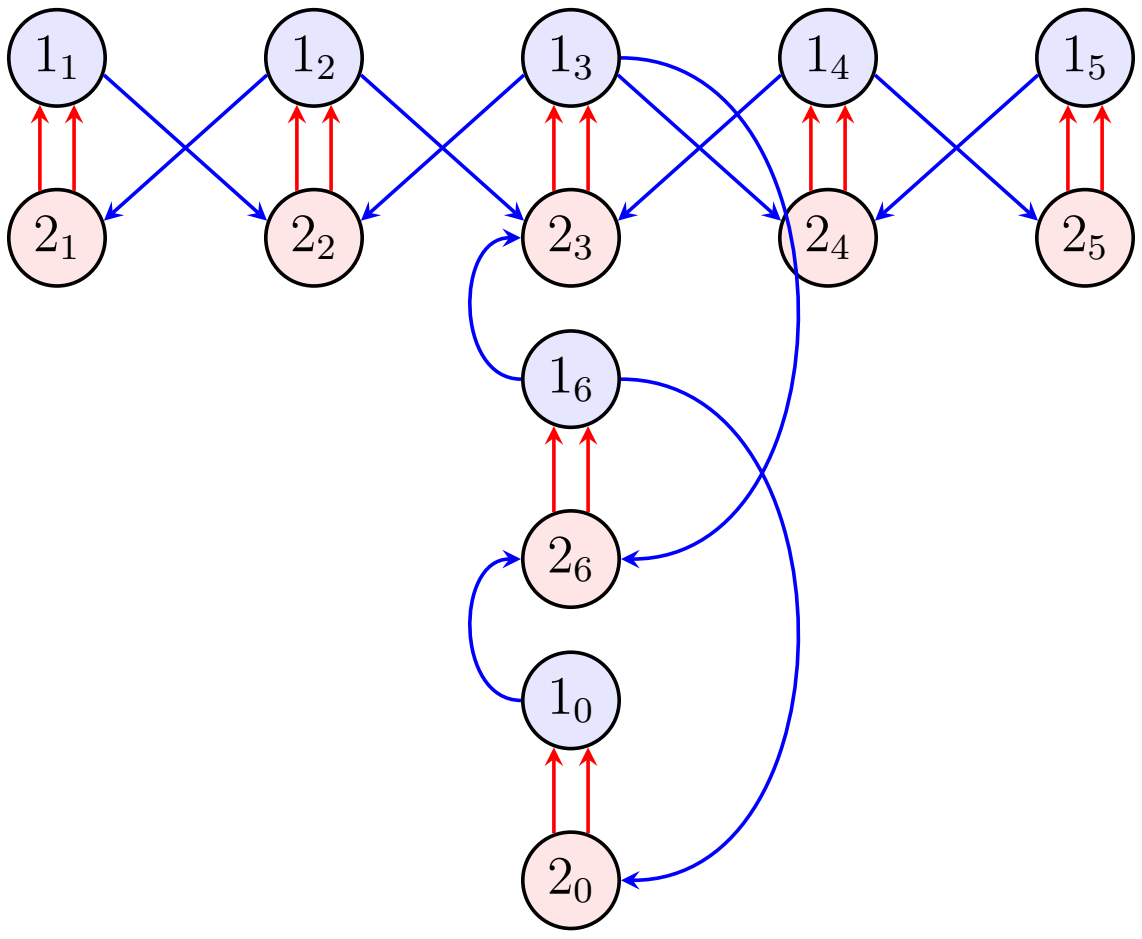
\begin{figure}[H]
    \centering
    \scalebox{0.85}{
    \begin{tikzpicture}[
        gauge1/.style={circle, draw, minimum size=7.5mm, inner sep=1pt, fill=blue!10, thick},
        gauge2/.style={circle, draw, minimum size=7.5mm, inner sep=1pt, fill=red!10, thick},
        Aarrow/.style={->, thick, >=stealth, blue},
        Barrow/.style={->, thick, >=stealth, red}
    ]
    \foreach \n/\x/\y in {
        1/-4/0, 2/-2/0, 3/0/0, 4/2/0, 5/4/0,
        6/0/-2.5, 0/0/-5
    } {
        \node[gauge1] (1_\n) at (\x, \y+0.7) {$1_{\n}$};
        \node[gauge2] (2_\n) at (\x, \y-0.7) {$2_{\n}$};
        \draw[Barrow] (2_\n.110) -- (1_\n.250);
        \draw[Barrow] (2_\n.70) -- (1_\n.290);
    }

    \foreach \src/\dst in {1/2, 2/3, 3/4, 4/5} {
        \draw[Aarrow] (1_\src.340) -- (2_\dst.160);
        \draw[Aarrow] (1_\dst.200) -- (2_\src.20);
    }

    \foreach \src/\dst in {3/6, 6/0} {
        \draw[Aarrow] (1_\src.0) to[out=0, in=0, looseness=1.2] (2_\dst.0);
        \draw[Aarrow] (1_\dst.180) to[out=180, in=180, looseness=1.2] (2_\src.180);
    }

    \end{tikzpicture}
    }
    \caption{McKay quiver for the untwisted $\hat{E}_6$ orbifold of the conifold. Every node of the affine $E_6$ Dynkin diagram is replaced by a Kronecker subquiver (red arrows, representing the $B$-fields), while the $A$-fields (blue arrows) connect the subquivers according to the affine adjacency matrix.}
    \label{fig: E6 quiver}
\end{figure}

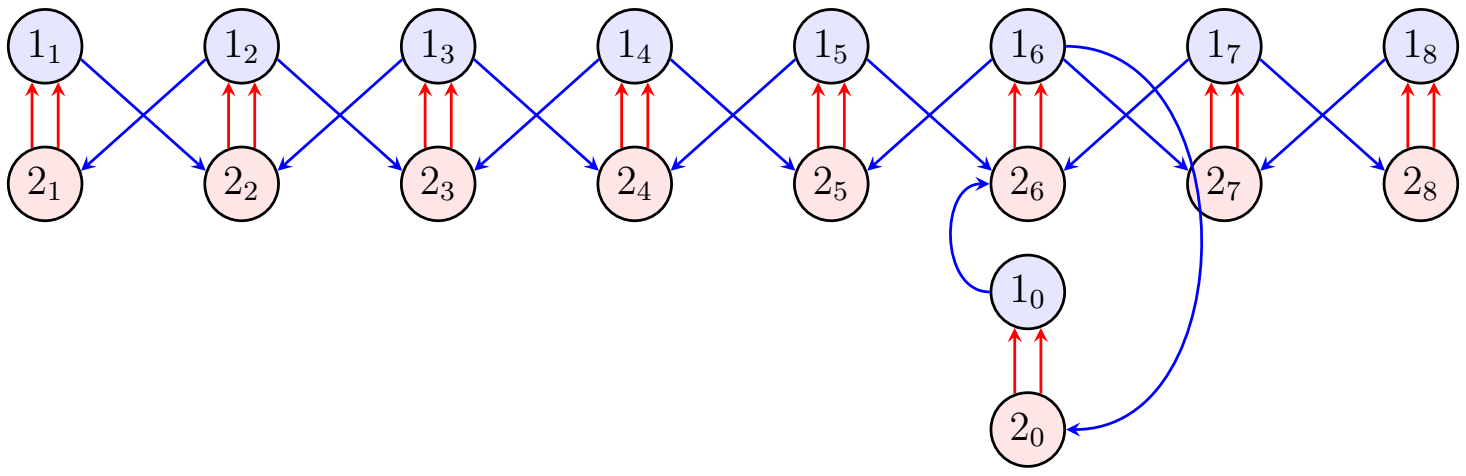
\begin{figure}[H]
    \centering
    \scalebox{0.65}{
    \begin{tikzpicture}[
        gauge1/.style={circle, draw, minimum size=7.5mm, inner sep=1pt, fill=blue!10, thick},
        gauge2/.style={circle, draw, minimum size=7.5mm, inner sep=1pt, fill=red!10, thick},
        Aarrow/.style={->, thick, >=stealth, blue},
        Barrow/.style={->, thick, >=stealth, red}
    ]
    \foreach \n/\x/\y in {
        1/-10/0, 2/-8/0, 3/-6/0, 4/-4/0, 5/-2/0, 6/0/0, 7/2/0, 8/4/0,
        0/0/-2.5
    } {
        \node[gauge1] (1_\n) at (\x, \y+0.7) {$1_{\n}$};
        \node[gauge2] (2_\n) at (\x, \y-0.7) {$2_{\n}$};
        \draw[Barrow] (2_\n.110) -- (1_\n.250);
        \draw[Barrow] (2_\n.70) -- (1_\n.290);
    }

    \foreach \src/\dst in {1/2, 2/3, 3/4, 4/5, 5/6, 6/7, 7/8} {
        \draw[Aarrow] (1_\src.340) -- (2_\dst.160);
        \draw[Aarrow] (1_\dst.200) -- (2_\src.20);
    }

    \foreach \src/\dst in {6/0} {
        \draw[Aarrow] (1_\src.0) to[out=0, in=0, looseness=1.2] (2_\dst.0);
        \draw[Aarrow] (1_\dst.180) to[out=180, in=180, looseness=1.2] (2_\src.180);
    }
    \end{tikzpicture}
    }
    \caption{McKay quiver for the untwisted $\hat{E}_8$ orbifold of the conifold, with $18$ nodes. As in figure~\ref{fig: E6 quiver}, the red arrows represent the $B$-fields and the blue arrows the $A$-fields.}
    \label{fig: E8 quiver}
\end{figure}

The quivers, depicted in figures~\ref{fig: E6 quiver}, \ref{fig: E7 quiver} and~\ref{fig: E8 quiver}, have $14$, $16$ and $18$ nodes, respectively, and engineer theories of rank $6$, $7$ and $8$. The Smith normal form of $\mathcal{B}$ has two entries equal to $3$ for $\hat{E}_6$, two entries equal to $2$ for $\hat{E}_7$, and no torsion entries for $\hat{E}_8$, so that:
\begin{equation}\label{E defect groups}
    \mathbb{D}_{\hat{E}_6} = \mathbb{Z}_3\oplus\mathbb{Z}_3\,,\qquad\mathbb{D}_{\hat{E}_7} = \mathbb{Z}_2\oplus\mathbb{Z}_2\,,\qquad\mathbb{D}_{\hat{E}_8} = 0\,,
\end{equation}
in agreement with the centers $\mathbb{Z}_3$, $\mathbb{Z}_2$ and $0$ of the simply-connected groups $E_6$, $E_7$ and $E_8$.

\begin{figure}[H]
    \centering
    \scalebox{0.75}{
    \begin{tikzpicture}[
        gauge1/.style={circle, draw, minimum size=7.5mm, inner sep=1pt, fill=blue!10, thick},
        gauge2/.style={circle, draw, minimum size=7.5mm, inner sep=1pt, fill=red!10, thick},
        Aarrow/.style={->, thick, >=stealth, blue},
        Barrow/.style={->, thick, >=stealth, red}
    ]
    \foreach \n/\x/\y in {
        1/-6/0, 2/-4/0, 3/-2/0, 4/0/0, 5/2/0, 6/4/0, 7/6/0,
        0/0/-2.5
    } {
        \node[gauge1] (1_\n) at (\x, \y+0.7) {$1_{\n}$};
        \node[gauge2] (2_\n) at (\x, \y-0.7) {$2_{\n}$};
        \draw[Barrow] (2_\n.110) -- (1_\n.250);
        \draw[Barrow] (2_\n.70) -- (1_\n.290);
    }

    \foreach \src/\dst in {1/2, 2/3, 3/4, 4/5, 5/6, 6/7} {
        \draw[Aarrow] (1_\src.340) -- (2_\dst.160);
        \draw[Aarrow] (1_\dst.200) -- (2_\src.20);
    }

    \foreach \src/\dst in {4/0} {
        \draw[Aarrow] (1_\src.0) to[out=0, in=0, looseness=1.2] (2_\dst.0);
        \draw[Aarrow] (1_\dst.180) to[out=180, in=180, looseness=1.2] (2_\src.180);
    }
    \end{tikzpicture}
    }
    \caption{McKay quiver for the untwisted $\hat{E}_7$ orbifold of the conifold, with $16$ nodes. As in figure~\ref{fig: E6 quiver}, the red arrows represent the $B$-fields and the blue arrows the $A$-fields.}
    \label{fig: E7 quiver}
\end{figure}

The results of this section are summarized in the following table:
\begin{equation}\label{tab: ADE}
    \begin{array}{cccccc}
        \hat{G} & \mathfrak{g} & |I| & r & f & \mathbb{D} \\
        \hline
        \mathbb{Z}_n & A_{n-1} & n & n-1 & 1 & \mathbb{Z}_n\oplus\mathbb{Z}_n \\
        \hline
        \hat{D}_n,\ n\text{ even} & D_{n+2} & n+3 & n+2 & 1 & (\mathbb{Z}_2\oplus\mathbb{Z}_2)^{\oplus2} \\
        \hline
        \hat{D}_n,\ n\text{ odd} & D_{n+2} & n+3 & n+2 & 1 & \mathbb{Z}_4\oplus\mathbb{Z}_4 \\
        \hline
        \hat{E}_6 & E_6 & 7 & 6 & 1 & \mathbb{Z}_3\oplus\mathbb{Z}_3 \\
        \hline
        \hat{E}_7 & E_7 & 8 & 7 & 1 & \mathbb{Z}_2\oplus\mathbb{Z}_2 \\
        \hline
        \hat{E}_8 & E_8 & 9 & 8 & 1 & 0
    \end{array}
\end{equation}
In all cases the defect group is $\mathbb{D} = Z(G)\oplus Z(G)$, which is consistent with the expectation that the one-form symmetry of the pure $G$ gauge theory is the center $Z(G)$, with the defect group accounting for both the line operators and their magnetic duals \cite{Morrison:2020ool,Albertini:2020mdx}.

\subsection{Non-faithful actions and Seiberg's $E_7$ theory}\label{sec: E7 Seiberg}

As discussed in section~\ref{sec: unfaithful orbifolds}, the group $\Gamma$ acting on the arrows of the conifold quiver may contain elements which act trivially on the conifold geometry, and in this case the BPS quiver splits into disconnected components. In this section we study an example in which this cannot be avoided: an orbifold of the conifold by an abelian group $\hat{\Gamma}$, whose lift to the arrows of the quiver is necessarily non-abelian, and hence non-faithful. We will show that M-theory on the resulting threefold engineers Seiberg's rank-one $E_7$ theory \cite{Seiberg:1996bd,Morrison:1996xf,Douglas:1996xp,DeWolfe:1999hj}.\\

\indent Consider the group $\hat{\Gamma}\cong\mathbb{Z}_2^3$ acting on the coordinates $(x,y,z,w)$ of $\mathbb{C}^4$, generated by:
\begin{equation}\label{E7S generators}
\begin{split}
    &G_1\colon(x,y,z,w)\to(-x,-y,z,w)\,,\qquad G_2\colon(x,y,z,w)\to(y,x,w,z)\,,\\
    &G_3\colon(x,y,z,w)\to(-x,-y,-z,-w)\,.
\end{split}
\end{equation}
The generators $G_1$ and $G_2$ generate the dihedral group $D_2\cong\mathbb{Z}_2\times\mathbb{Z}_2$, while $G_3$ acts as $M\to-M$. The three generators commute, preserve the quadric $q = xy-zw$ and have unit determinant. Hence, $\hat{\Gamma}$ is a finite subgroup of $\SO(q)$, and by section~\ref{sec: automorphisms} it defines an untwisted orbifold of the conifold.

We lift the generators to the pairs:
\begin{equation}\label{E7S lifts}
    g_1 = (I,I)\,,\quad g_2 = (\sigma,\sigma)\,,\quad g_3 = (\mathbbm{1},-\mathbbm{1})\,,\qquad\text{with: }\sigma = \begin{pmatrix} 0 & 1 \\ 1 & 0\end{pmatrix},
\end{equation}
where $I$ is the matrix of eq.~\eqref{Q8 matrices}, and $g_3$ is the lift of $M\to-M$ used in section~\ref{sec: small resolution}. All of them satisfy the Calabi-Yau condition~\eqref{eq: CY condition}. Each lift is defined only up to rescaling, but it can be checked that no choice makes the lifted group abelian. In other words, the scalars cancel in the commutator, and for any lift we find:
\begin{equation}\label{E7S commutator}
    g_1\,g_2\,g_1^{-1}g_2^{-1} = \left(I\sigma I^{-1}\sigma^{-1},\ I\sigma I^{-1}\sigma^{-1}\right) = (-\mathbbm{1},-\mathbbm{1}) = c\,,
\end{equation}
where $c$ is the element of the kernel $\mathcal{K}$. In other words, $G_1$ and $G_2$ commute on the geometry, while their lifts commute only up to $c$, which acts trivially on $\mathcal{C}$, while flipping the sign of every arrow.

The group generated by the lifts~\eqref{E7S lifts} is:
\begin{equation}\label{E7S Gamma}
    \Gamma = \langle g_1,g_2\rangle\times\langle g_3\rangle\cong D_4\times\mathbb{Z}_2\,,\qquad|\Gamma| = 16\,.
\end{equation}
Here $\langle g_1,g_2\rangle\cong D_4$ is the dihedral group of order 8, made of diagonal pairs $(h,h)$, while $g_3$ is central, of order two, and it is not a diagonal pair. Every element of $\Gamma$ can then be written uniquely as $(h,\pm h)$, with $h\in D_4$. The only elements of this form which are of the type~\eqref{kernel K} are $(\mathbbm{1},\mathbbm{1})$ and $c = g_1^2$, so that the kernel of the action is:
\begin{equation}
  \mathcal{K} = \{\mathbbm{1},c\}\cong\mathbb{Z}_2.   
\end{equation}
Therefore, $\hat{\Gamma} = \Gamma/\mathcal{K}\cong\mathbb{Z}_2^3$ is abelian, whereas $\Gamma$ is not, and the lift is unfaithful in the sense of section~\ref{sec: unfaithful orbifolds}.\\

We now construct the quiver through the Chan-Paton projection reviewed in section~\ref{sec: Chan-Paton}. The group $D_4$ has four one-dimensional irreducible representations $\mathbf{1}_{ab}$, with $a,b = \pm$, on which $g_1$ and $g_2$ act as $a$ and $b$, respectively, and one two-dimensional irreducible representation $\mathbf{2}$, given by $(h,h)\mapsto h$. Denoting by $\mathbf{1}^\pm$ the trivial and the sign representations of $\langle g_3\rangle\cong\mathbb{Z}_2$, the ten irreducible representations of $\Gamma$ are:
\begin{equation}\label{E7S irreps}
    \mathbf{1}^\pm_{ab} = \mathbf{1}_{ab}\otimes\mathbf{1}^\pm\,,\qquad\mathbf{2}^\pm = \mathbf{2}\otimes\mathbf{1}^\pm\,,
\end{equation}
in agreement with:
\begin{equation}
  |\Gamma|=8\cdot1^2+2\cdot2^2.    
\end{equation}
Since $g_3$ acts trivially on $A$ and as $-1$ on $B$, the doublets transform as $\rho_A = \mathbf{2}^+$ and $\rho_B = \mathbf{2}^-$. The relevant tensor products follow from those of $D_4$,
\begin{equation}\label{E7S tensor}
    \mathbf{1}_{ab}\otimes\mathbf{2} = \mathbf{2}\,,\qquad\mathbf{2}\otimes\mathbf{2} = \mathbf{1}_{++}\oplus\mathbf{1}_{+-}\oplus\mathbf{1}_{-+}\oplus\mathbf{1}_{--}\,,
\end{equation}
while the $\mathbb{Z}_2$ labels multiply.

\begin{figure}[H]
    \centering
    \scalebox{0.75}{
    \begin{tikzpicture}[
        gauge1/.style={circle, draw, minimum size=8mm, inner sep=0.5pt, fill=blue!10, thick, font=\footnotesize},
        gauge2/.style={circle, draw, minimum size=8mm, inner sep=0.5pt, fill=red!10, thick, font=\footnotesize},
        Aarrow/.style={->, thick, >=stealth, blue},
        Barrow/.style={->, thick, >=stealth, red},
        Marrow/.style={->, thick, >=stealth}
    ]
    \node[gauge2] (2p) at (0,1.05) {$2^+$};
    \node[gauge2] (2m) at (0,-1.05) {$2^-$};
    \foreach \n/\ab/\ang in {1/{++}/140, 2/{+-}/163, 3/{-+}/197, 4/{--}/220} {
        \node[gauge1] (1p_\n) at ({3.6*cos(\ang)},{2.0*sin(\ang)}) {$1^+_{\ab}$};
        \draw[Aarrow] (1p_\n) -- (2p);
        \draw[Barrow] (2m) -- (1p_\n);
    }
    \foreach \n/\ab/\ang in {1/{++}/40, 2/{+-}/17, 3/{-+}/-17, 4/{--}/-40} {
        \node[gauge1] (1m_\n) at ({3.6*cos(\ang)},{2.0*sin(\ang)}) {$1^-_{\ab}$};
        \draw[Aarrow] (1m_\n) -- (2m);
        \draw[Barrow] (2p) -- (1m_\n);
    }
    \node at (0,-2.6) {(a)};

    \begin{scope}[xshift=9.4cm]
        \node[gauge2] (M2p) at (0,1.05) {$2^+$};
        \node[gauge2] (M2m) at (0,-1.05) {$2^-$};
        \foreach \n/\ab/\ang in {1/{++}/140, 2/{+-}/163, 3/{-+}/197, 4/{--}/220} {
            \node[gauge1] (M1p_\n) at ({3.6*cos(\ang)},{2.0*sin(\ang)}) {$1^+_{\ab}$};
            \draw[Marrow] (M2p) -- (M1p_\n);
            \draw[Marrow] (M1p_\n) -- (M2m);
        }
        \foreach \n/\ab/\ang in {1/{++}/40, 2/{+-}/17, 3/{-+}/-17, 4/{--}/-40} {
            \node[gauge1] (M1m_\n) at ({3.6*cos(\ang)},{2.0*sin(\ang)}) {$1^-_{\ab}$};
            \draw[Marrow] (M2p) -- (M1m_\n);
            \draw[Marrow] (M1m_\n) -- (M2m);
        }
        \foreach \t in {-36,-12,12,36} {
            \pgfmathtruncatemacro{\s}{90+\t}
            \pgfmathtruncatemacro{\e}{270-\t}
            \draw[Marrow] (M2m.\s) -- (M2p.\e);
        }
        \node at (0,-2.6) {(b)};
    \end{scope}
    \end{tikzpicture}
    }
    \caption{BPS quiver for the orbifold of the conifold by $\hat{\Gamma}\cong\mathbb{Z}_2^3$ of section~\ref{sec: E7 Seiberg}, which engineers Seiberg's $E_7$ theory. (a) One of the two isomorphic components given by the Chan-Paton projection, with $n = 10$ nodes. The red arrows represent the $B$-fields and the blue arrows the $A$-fields. (b) The quiver obtained from (a) by mutating at the four nodes $1^+_{ab}$.}
    \label{fig: E7 Seiberg quiver}
\end{figure}
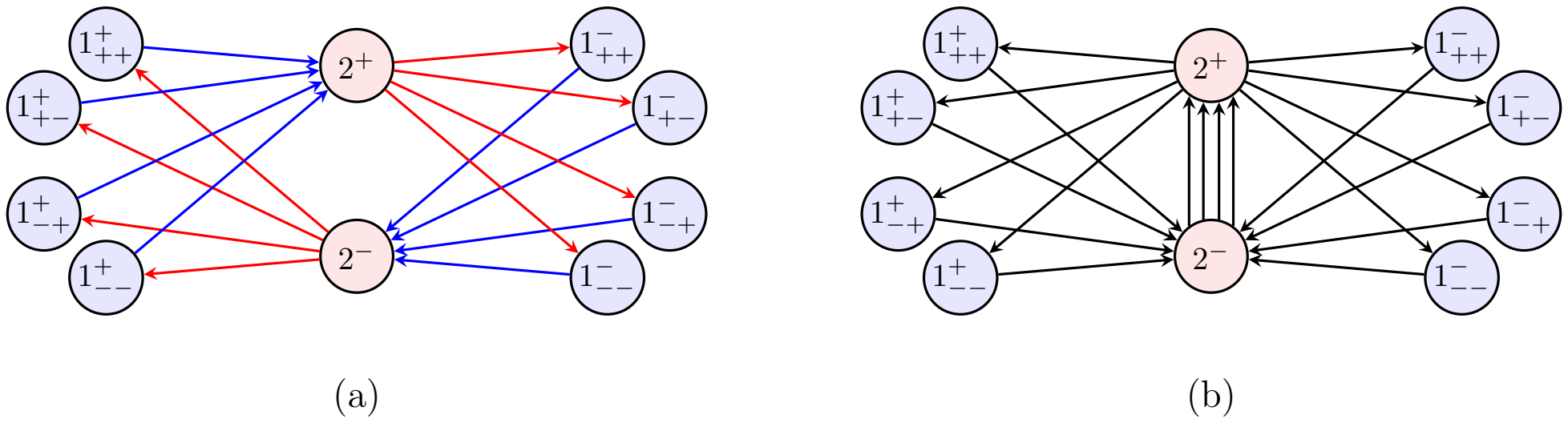

The central element $c = g_1^2$ acts as $a^2 = 1$ on the one-dimensional representations and as $-1$ on the two-dimensional ones. In the notation of section~\ref{sec: unfaithful orbifolds}, $\Irr_+(\Gamma) = \{\mathbf{1}^\pm_{ab}\}$ and $\Irr_-(\Gamma) = \{\mathbf{2}^\pm\}$, and the quiver splits into two components with ten nodes each. In the first component, the nodes of type $1$ carry the representations $\mathbf{1}^\pm_{ab}$, while the nodes of type $2$ carry the representations $\mathbf{2}^\pm$. 
By eq.~\eqref{eq: McKay rule}, the arrows follow from the tensor products
\begin{equation}
    \mathbf{1}^\varepsilon_{ab}\otimes\rho_A = \mathbf{2}^\varepsilon\,,\qquad\mathbf{2}^\varepsilon\otimes\rho_B = \bigoplus_{a,b}\mathbf{1}^{-\varepsilon}_{ab}\,,
\end{equation}
which give:
\begin{equation}\label{E7S arrows}
    A\colon\ 1^\varepsilon_{ab}\longrightarrow2^\varepsilon\,,\qquad B\colon\ 2^\varepsilon\longrightarrow1^{-\varepsilon}_{ab}\,,\qquad\varepsilon = \pm\,.
\end{equation}
Each one-dimensional node has a single incoming and a single outgoing arrow, and the quiver, depicted in figure~\ref{fig: E7 Seiberg quiver}(a), is made of the oriented four-cycles:
\begin{equation}
 1^+_{ab}\to2^+\to1^-_{cd}\to2^-\to1^+_{ab}.    
\end{equation}
The superpotential associated to the quiver is obtained by plugging the projected fields into eq.~\eqref{eq: conifold W}, and it is quartic. The second component, with $\mathbf{2}^\pm$ on the nodes of type $1$ and $\mathbf{1}^\pm_{ab}$ on those of type $2$, is isomorphic to the first one. Note that, contrary to the example of section~\ref{sec: unfaithful orbifolds}, this isomorphism is not given by the tensor product with a one-dimensional representation: since $c$ is a commutator by eq.~\eqref{E7S commutator}, all the one-dimensional representations of $\Gamma$ are trivial on it, and none of them exchanges $\Irr_+(\Gamma)$ and $\Irr_-(\Gamma)$.

Each component has $n = 10$ nodes, and the Smith normal form of its Dirac pairing $\mathcal{B}$ has two entries equal to $1$ and eight vanishing entries. Hence $\operatorname{rank}\mathcal{B} = 2$, the defect group is trivial, $\mathbb{D} = 0$, and eqs.~\eqref{nodes formula} and~\eqref{rank B formula} give:
\begin{equation}\label{E7S quiver ranks}
    r = 1\,,\qquad f = 7\,.
\end{equation}

Mutating the orbifold quiver of figure~\ref{fig: E7 Seiberg quiver}(a) at the four disconnected nodes $1^+_{ab}$ yields the quiver of figure~\ref{fig: E7 Seiberg quiver}(b), which matches the known BPS quiver of Seiberg's $E_7$ theory \cite{Alim:2011kw,Alim:2011ae,Beaujard:2020sgs}. We now compare with the geometry, using the method of section~\ref{sec: small resolution}. The non-trivial elements of $\hat{\Gamma}$, their lifts and their fixed loci on $\tilde{\mathcal{C}}$ are:
\begin{equation}\label{tab: E7S elements}
    \begin{array}{ccccc}
        \textbf{element} & \textbf{lift }(L,R) & \textbf{fixed locus }W & \boldsymbol{(d_u,d_v)} & \textbf{age} \\
        \hline
        G_1 & (I,I) & \text{two lines} & (1,1) & 1\text{ and }1 \\
        \hline
        G_2 & (\sigma,\sigma) & \text{two lines} & (1,1) & 1\text{ and }1 \\
        \hline
        G_1G_2 & (I\sigma,I\sigma) & \text{two lines} & (1,1) & 1\text{ and }1 \\
        \hline
        G_3 & (\mathbbm{1},-\mathbbm{1}) & \text{exceptional }\mathbb{P}^1 & (2,0) & 1 \\
        \hline
        G_1G_3 & (I,-I) & \text{two lines} & (1,1) & 1\text{ and }1 \\
        \hline
        G_2G_3 & (\sigma,-\sigma) & \text{two lines} & (1,1) & 1\text{ and }1 \\
        \hline
        G_1G_2G_3 & (I\sigma,-I\sigma) & \text{two lines} & (1,1) & 1\text{ and }1
    \end{array}
\end{equation}
Here $G_3$ fixes the entire exceptional $\mathbb{P}^1$ with weights $(1,-1,-1)$ and age one, as discussed in section~\ref{sec: small resolution}. Each of the remaining six elements has order two on the geometry and fixes two non-compact fiber lines, one over each of the two fixed points of $L$ on $\mathbb{P}^1$. By eq.~\eqref{eq: weights SU2}, the local weights along every fixed line are a permutation of $(1,-1,-1)$, so that all fixed components have age one. 
Although $\hat{\Gamma}$ is abelian, the two lines fixed by each of these six elements give a single sector. For example we can see this explicitly for $G_1$, lifted to $g_1 = (I,I)$. The eigenvectors of $I$ are $e_1$ and $e_2$, with eigenvalues $i$ and $-i$, and by eq.~\eqref{fixed locus def} the two fixed lines are:
\begin{equation}
  M\propto e_1e_2^T,\quad\quad M\propto e_2e_1^T,   
\end{equation}
namely the $z$-axis and the $w$-axis of the conifold. The element acting as:
\begin{equation}
    G_2\colon(x,y,z,w)\mapsto(y,x,w,z) 
\end{equation}
commutes with $G_1$ on the geometry, and it exchanges the two axes. On the quiver, this is possible because the lift $g_2 = (\sigma,\sigma)$ anticommutes with $g_1$, i.e.\ $g_2g_1g_2^{-1} = c\,g_1$, as discussed below eq.~\eqref{centralizer formula}. The same happens for the other five elements, with $h = g_2$ for $G_1G_3$ and $h = g_1$ for the remaining four. Each of the six elements thus gives a single non-compact sector of age one and, together with $(G_3,\mathbb{P}^1)$ and the absence of isolated fixed points, we obtain:
\begin{equation}
    |\mathcal{S}_1^{\mathbb{P}^1}| = 1\,,\qquad|\mathcal{S}_1^{\text{pt}}| = |\mathcal{S}_2| = 0\,,\qquad|\mathcal{S}_1^{\text{nc}}| = 6\,.
\end{equation}
By eqs.~\eqref{general formula betti} and~\eqref{r f sectors} we then find the Betti numbers and the related ranks of the Coulomb branch and flavor symmetry of the 5d SCFT:
\begin{equation}\label{E7S ranks}
    b_2 = 1+7 = 8\,,\quad b_4 = 1\,,\qquad r = 1\,,\quad f = 1+6 = 7\,,
\end{equation}
in agreement with the BPS quiver~\eqref{E7S quiver ranks}.

\subsection{A Goursat subgroup of $\hat{E}_6\times\hat{E}_6$}\label{sec: Goursat}

By Goursat's lemma, reviewed in section~\ref{Sec: Untwisted orbifolds}, a generic untwisted orbifold is obtained by gluing two finite subgroups of $SU(2)$ along a common quotient. Here we study the simplest non-diagonal example in which the binary tetrahedral group $\hat{E}_6$ of section~\ref{sec: ADE} acts on both doublets $A$ and $B$, glued along the quotient $\hat{E}_6/\mathbb{Z}_2\cong A_4$ by its center $\{\pm\mathbbm{1}\}\cong\mathbb{Z}_2$. A complete list of Goursat subgroups of products of binary polyhedral groups is given in section~\ref{sec: Goursat table}.

Choosing:
\begin{equation}
  H_1 = H_2 = \hat{E}_6,\quad \text{and} \quad N_1 = N_2 = \mathbb{Z}_2,   
\end{equation}
the gluing isomorphism on $A_4$ fixes $R$ in terms of $L$ up to a sign. Since every automorphism of $A_4$ is induced by conjugation in $SU(2)$, a linear change of basis on $B$ (which acts on $M$ by right multiplication and leaves the threefold unchanged) brings the gluing isomorphism to the identity, yielding the order-48 group:
\begin{equation}\label{Z2E6 Gamma}
    \Gamma = \left\{(L,\epsilon L)\ \text{ s.t. }\ L\in\hat{E}_6,\ \epsilon = \pm1\right\} \cong \hat{E}_6\times\mathbb{Z}_2\,,
\end{equation}
where the $\mathbb{Z}_2$ factor is generated by $g_3 = (\mathbbm{1},-\mathbbm{1})$. Using eq.~\eqref{kernel K}, the elements acting trivially on the conifold are $(\mathbbm{1},\mathbbm{1})$ and $c = (-\mathbbm{1},-\mathbbm{1})$, while $g_3$ acts as $-\mathbbm{1}_4$. Therefore the action on the quiver is non-faithful, where the kernel and  quotient acting faithfully are:
\begin{equation}\label{Z2E6 kernel}
    \mathcal{K} = \left\{(\mathbbm{1},\mathbbm{1}),\,c\right\} \cong \mathbb{Z}_2\,,\qquad \hat{\Gamma} = \Gamma/\mathcal{K} \cong A_4\times\mathbb{Z}_2\,,\qquad |\hat{\Gamma}| = 24\,.
\end{equation}
Indeed, since $c\,(L,\epsilon L) = (-L,\epsilon(-L))$, the sign $\epsilon$ is well-defined on $\hat{\Gamma}$, while $L$ is defined up to a sign as an element of $A_4$.

Explicitly, in the basis~\eqref{Z2E6 Gamma}, the group $\Gamma$ is generated by $g_3 = (\mathbbm{1},-\mathbbm{1})$ together with $(I,I)$, $(J,J)$ and $(S,S)$, where $I$, $J$ and $S$ are the generators of $\hat{E}_6$ in eqs.~\eqref{Q8 matrices} and~\eqref{E6 generator S}. On the conifold coordinates ordered as 
\begin{equation}
 (A_1B_1,A_1B_2,A_2B_1,A_2B_2) = (x,z,w,y)   
\end{equation}
by eq.~\eqref{conifold MF}, these act via the Kronecker products $G_3 = -\mathbbm{1}_4$ and:
\begin{equation}\label{Z2E6 meson generators}
    G_I = \operatorname{diag}(-1,1,1,-1)\,,\qquad
    G_J = \begin{pmatrix}0&0&0&1\\0&0&-1&0\\0&-1&0&0\\1&0&0&0\end{pmatrix},\qquad
    G_S = \frac{1}{2}\begin{pmatrix}i&-i&-i&i\\1&1&-1&-1\\1&-1&1&-1\\-i&-i&-i&-i\end{pmatrix}.
\end{equation}

We start by analyzing the data of the geometry of the orbifold. To this end, recall from section~\ref{sec: ADE} that $\hat{E}_6$ has seven conjugacy classes:
\begin{equation}
\begin{split}
   & \{\mathbbm{1}\}, \quad \{-\mathbbm{1}\},\quad C_4 = \{\pm I,\pm J,\pm K\}\hspace{0.2cm}  (\text{eigenvalues }\pm i),\\
    & C_3^\pm\hspace{0.2cm} (\text{eigenvalues }\omega,\omega^2),\quad C_6^\pm = -C_3^\pm. 
\end{split}
\end{equation}
Using $(L,\epsilon L)\sim(-L,-\epsilon L)$ to pick 
\begin{equation}
 L\in\{\mathbbm{1}\}\cup C_4\cup C_3^\pm,    
\end{equation}
the eight conjugacy classes of $\hat{\Gamma}\cong A_4\times\mathbb{Z}_2$ are labeled by a class of $A_4$ and by the sign $\epsilon$.

For a generic element $g = (L,\epsilon L)$ with eigenvalues $\lambda^{\pm1}$ of $L$, eq.~\eqref{eq: weights SU2} (with $\mu = \epsilon\lambda$) gives the tangent weights at the component $W_\lambda$:
\begin{equation}\label{Z2E6 weights}
    \left(\lambda^{-2},\ \epsilon\lambda^2,\ \epsilon\right),
\end{equation}
while on $W_{\lambda^{-1}}$ one replaces $\lambda\to\lambda^{-1}$. It can be checked using \eqref{fixed locus def} that a line in the fiber of the conifold resolution is fixed ($d_v = 1$) whenever $\epsilon = +1$, or when $\epsilon = -1$ and $\lambda^2 = -1$ (i.e.\ $L\in C_4$). For $\epsilon = -1$ and $L\in C_3^\pm$, instead, $d_v = 0$ and $g$ fixes two isolated points on $\mathbb{P}^1$, acting locally as $\frac{1}{6}(1,2,3)$ (and hence with age one) and $\frac{1}{6}(4,3,5)$ (with age two). Employing eq.~\eqref{centralizer formula}, the two fixed components of $(L,\epsilon L)$ are exchanged by $(h,\epsilon' h)$ if 
\begin{equation}
  hLh^{-1} = -L.   
\end{equation}
This occurs for $L\in C_4$ (since $I$ and $J$ anticommute), identifying the two fixed lines into a single sector, whereas it never occurs for $L\in C_3^\pm$, since $-L$ has order 6. The non-trivial conjugacy classes of $\hat{\Gamma}$ and their sectors~\eqref{sector sets} are summarized as follows:
\begin{equation}\label{tab: classes Z2E6}
    \begin{array}{cccccc}
       \textbf{elements} & \#\textbf{ classes} & \textbf{fixed locus }W & \boldsymbol{(d_u,d_v)} & \textbf{age} & \textbf{sectors} \\
      \hline
        (\mathbbm{1},-\mathbbm{1}) & 1 & \text{base }\mathbb{P}^1 & (2,0) & 1 & 1 \text{ in } \mathcal{S}_1^{\mathbb{P}^1} \\
        \hline
        (L,\pm L),\ L\in C_4 & 2 & \text{two lines (exchanged)} & (1,1) & 1\text{ and }1 & 2 \text{ in } \mathcal{S}_1^{\text{nc}} \\
        \hline
        (L,L),\ L\in C_3^\pm & 2 & \text{two lines} & (1,1) & 1\text{ and }1 & 4 \text{ in } \mathcal{S}_1^{\text{nc}} \\
        \hline
        (L,-L),\ L\in C_3^\pm & 2 & \text{two points on }\mathbb{P}^1 & (1,0) & \makecell{1 \\ 2} & \makecell{2 \text{ in } \mathcal{S}_1^{\text{pt}} \\ 2 \text{ in } \mathcal{S}_2} \\
    \end{array}
\end{equation}
In total we obtain:
\begin{equation}
 |\mathcal{S}_1^{\mathbb{P}^1}| = 1,\quad |\mathcal{S}_1^{\text{pt}}| = |\mathcal{S}_2| = 2,\quad |\mathcal{S}_1^{\text{nc}}| = 6.    
\end{equation}
Eqs.~\eqref{general formula betti} and~\eqref{r f sectors} then yield:
\begin{equation}\label{rf Z2E6}
    b_2 = 10\,,\qquad b_4 = 3\,,\qquad r = 3\,,\qquad f = 7\,,
\end{equation}
consistently with a flavor algebra $\mathfrak{su}(2)^{\oplus2}\oplus\mathfrak{su}(3)^{\oplus2}\oplus\mathfrak{u}(1)$.\\

\begin{figure}[H]
    \centering
    \begin{tikzpicture}[scale=0.95,
        gauge1/.style={circle, draw, minimum size=8.5mm, inner sep=0pt, fill=blue!10, thick, font=\footnotesize},
        gauge2/.style={circle, draw, minimum size=8.5mm, inner sep=0pt, fill=red!10, thick, font=\footnotesize},
        Aarrow/.style={->, thick, >=stealth, blue},
        Barrow/.style={->, thick, >=stealth, red}
    ]
    \node[gauge1] (3p) at (0,0.6) {$\mathbf{3}^+$};
    \node[gauge1] (3m) at (0,-0.6) {$\mathbf{3}^-$};
    \node[gauge2] (sap) at (3,0.6) {$\mathbf{2}^+$};
    \node[gauge2] (sam) at (3,-0.6) {$\mathbf{2}^-$};
    \node[gauge1] (rap) at (6,0.6) {$\mathbf{1}^+$};
    \node[gauge1] (ram) at (6,-0.6) {$\mathbf{1}^-$};
    \node[gauge2] (sbp) at (-2.298,2.528) {$\mathbf{2}'^{+}$};
    \node[gauge2] (sbm) at (-2.298,1.328) {$\mathbf{2}'^{-}$};
    \node[gauge1] (rbp) at (-4.596,4.457) {$\mathbf{1}'^{+}$};
    \node[gauge1] (rbm) at (-4.596,3.257) {$\mathbf{1}'^{-}$};
    \node[gauge2] (scp) at (-2.298,-1.328) {$\mathbf{2}''^{+}$};
    \node[gauge2] (scm) at (-2.298,-2.528) {$\mathbf{2}''^{-}$};
    \node[gauge1] (rcp) at (-4.596,-3.257) {$\mathbf{1}''^{+}$};
    \node[gauge1] (rcm) at (-4.596,-4.457) {$\mathbf{1}''^{-}$};
    \foreach \r/\s in {3/sa, 3/sb, 3/sc, ra/sa, rb/sb, rc/sc} {
        \draw[Aarrow] (\r p) -- (\s p);
        \draw[Aarrow] (\r m) -- (\s m);
        \draw[Barrow] (\s p) -- (\r m);
        \draw[Barrow] (\s m) -- (\r p);
    }
    \end{tikzpicture}
    \caption{One of the two isomorphic components of the McKay quiver for the Goursat group $\hat{E}_6\times\hat{E}_6$ glued along $A_4$. The nodes of type 1 (blue) carry the representations $\boldsymbol{\rho}^\pm$, with $\boldsymbol{\rho}\in\{\mathbf{1},\mathbf{1}',\mathbf{1}'',\mathbf{3}\}$, while the nodes of type 2 (red) carry the representations $\boldsymbol{\sigma}^\pm$, with $\boldsymbol{\sigma}\in\{\mathbf{2},\mathbf{2}',\mathbf{2}''\}$, arranged along the affine $E_6$ Dynkin diagram. Every edge is replaced by an oriented four-cycle of two $A$-arrows (blue) and two $B$-arrows (red).}
    \label{fig: Goursat E6 quiver}
\end{figure}
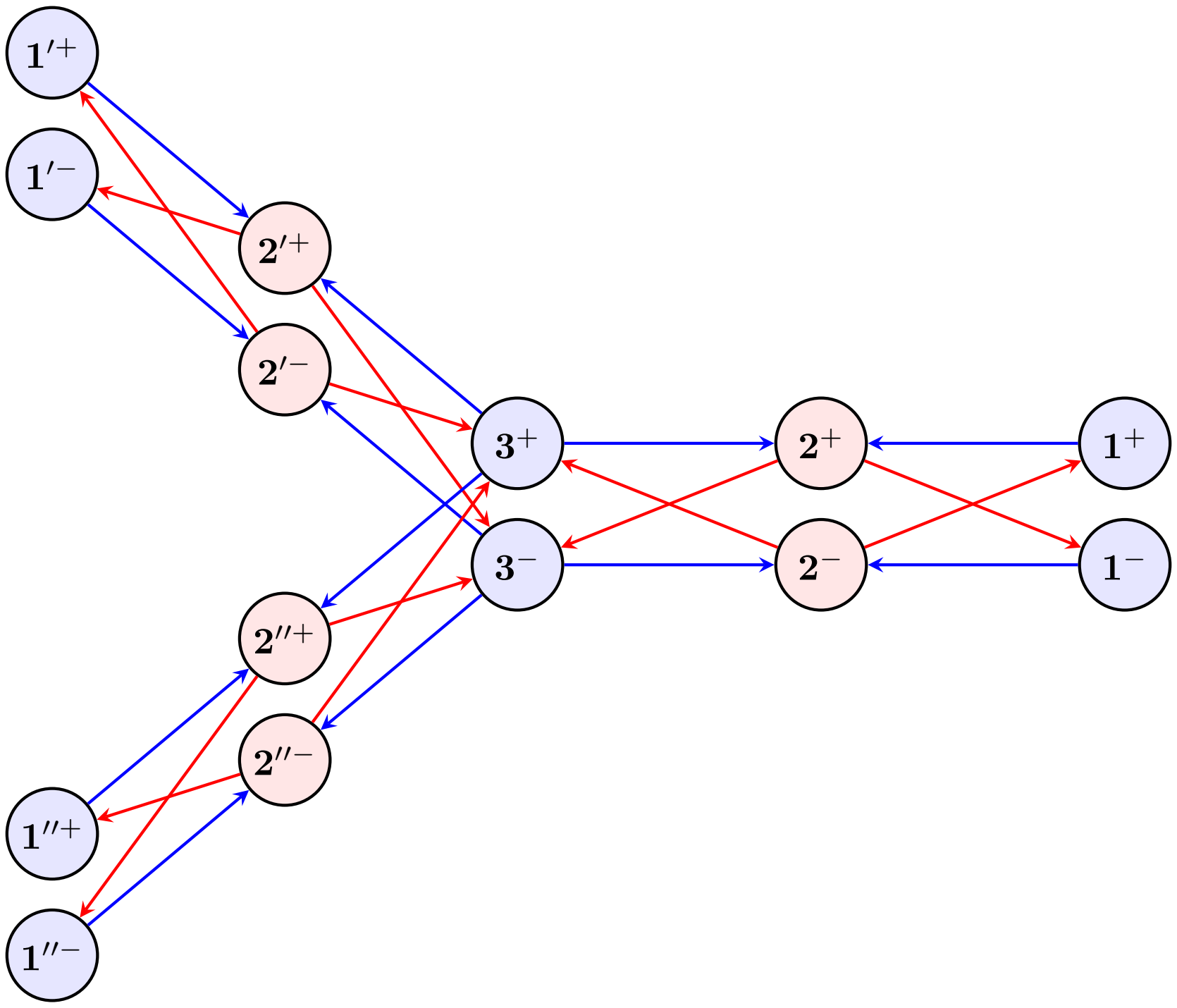

We proceed by drawing the BPS quiver corresponding to the orbifold action considered above. Take $\mathbf{1}$, $\mathbf{1}'$, $\mathbf{1}''$, $\mathbf{2}$, $\mathbf{2}'$, $\mathbf{2}''$ and $\mathbf{3}$ to denote the seven irreducible representations of $\hat{E}_6$ (with $\mathbf{2}$ the defining one), and $\mathbf{1}^\pm$ those of the $\mathbb{Z}_2$ factor in eq.~\eqref{Z2E6 Gamma}. The fourteen irreducible representations of $\Gamma$ are $\boldsymbol{\rho}^\pm = \boldsymbol{\rho}\otimes\mathbf{1}^\pm$, and the doublets transform as:
\begin{equation}\label{E6 Goursat doublets}
    \rho_A = \mathbf{2}^+\,,\qquad\rho_B = \mathbf{2}^-\,.
\end{equation}
Because $c = (-\mathbbm{1},-\mathbbm{1})$ acts as $-1$ on $\mathbf{2}$, $\mathbf{2}'$, $\mathbf{2}''$ and as $+1$ on the remaining four representations, the quiver splits into two isomorphic 14-node components (section~\ref{sec: unfaithful orbifolds}). In the component where nodes of type $1$ carry $\boldsymbol{\rho}^\pm$ (with $\boldsymbol{\rho}\in\{\mathbf{1},\mathbf{1}',\mathbf{1}'',\mathbf{3}\}$) and nodes of type $2$ carry $\boldsymbol{\sigma}^\pm$ (with $\boldsymbol{\sigma}\in\{\mathbf{2},\mathbf{2}',\mathbf{2}''\}$), eq.~\eqref{eq: McKay rule} gives the arrows:
\begin{equation}\label{E6 Goursat arrows}
    A\colon\ \boldsymbol{\rho}^\varepsilon\longrightarrow\boldsymbol{\sigma}^\varepsilon\,,\qquad B\colon\ \boldsymbol{\sigma}^\varepsilon\longrightarrow\boldsymbol{\rho}^{-\varepsilon}\,,\qquad\varepsilon = \pm\,,
\end{equation}
for every adjacent pair $(\boldsymbol{\rho},\boldsymbol{\sigma})$ in the affine $E_6$ Dynkin diagram. The quiver is thus obtained from the affine $E_6$ diagram by doubling each node into $\boldsymbol{\rho}^\pm$ or $\boldsymbol{\sigma}^\pm$ and replacing every edge with the oriented four-cycle
\begin{equation}
\boldsymbol{\rho}^+\to\boldsymbol{\sigma}^+\to\boldsymbol{\rho}^-\to\boldsymbol{\sigma}^-\to\boldsymbol{\rho}^+\,,
\end{equation}
as shown in figure~\ref{fig: Goursat E6 quiver}. The Smith normal form of $\mathcal{B}$ has six entries equal to $1$ and eight vanishing entries. Hence $\operatorname{rank}\mathcal{B} = 6$, the defect group is trivial, and eqs.~\eqref{nodes formula} and~\eqref{rank B formula} reproduce $r = 3$ and $f = 7$, matching eq.~\eqref{rf Z2E6}.

\section{Further examples: Goursat subgroups and BPS quivers}\label{sec: examples}

In this section we collect further examples of untwisted orbifolds of the conifold. We first list the Goursat subgroups of the products of binary polyhedral groups, which provide a reference for the classification of section~\ref{Sec: Untwisted orbifolds}. We then show that the diagonal Goursat subgroups engineer compound Du Val singularities, whose quivers are mass deformations of the $\mathcal{N}=2$ orbifolds $\mathbb{C}^2/\hat{G}\times\mathbb{C}$. Finally, we report the results for three classes of examples: the dependence of the rank on the gluing, Seiberg's rank-one theories, and an orbifold with a non-trivial defect group. All the quivers and defect groups can be computed with the companion notebook \texttt{Conifold.ipynb}, which also generates the Goursat subgroups through the function \texttt{SubdirectProducts} of GAP~\cite{GAP4}.

\subsection{Goursat subgroups of products of binary polyhedral groups}\label{sec: Goursat table}

In this section we consider Goursat's lemma~\eqref{eq: Goursat} and we take $H_1 = \hat{G}_1$ and $H_2 = \hat{G}_2$, i.e.\ we consider the subgroups: 
\begin{equation}
  \Gamma\subseteq\hat{G}_1\times\hat{G}_2   
\end{equation}
which project onto both factors, since the other ones are of the same type for smaller groups. Such a $\Gamma$ is specified by two normal subgroups $N_i\trianglelefteq\hat{G}_i$ and by an isomorphism $\phi$ between the quotients $\hat{G}_1/N_1\cong\hat{G}_2/N_2\equiv Q$, which we denote by $\hat{G}_1\times_Q\hat{G}_2$ when the choice of $\phi$ is clear from the context. Its order is:
\begin{equation}
    |\Gamma| = |\hat{G}_1|\,|N_2| = \frac{|\hat{G}_1|\,|\hat{G}_2|}{|Q|}\,.
\end{equation}
Acting on $A$ through $\hat{G}_1\subset SU(2)$ and on $B$ through $\hat{G}_2\subset SU(2)$, every such $\Gamma$ defines an untwisted orbifold of the conifold.\\

It is important to remark that different Goursat subgroups may define the same orbifold. To see this explicitly, consider the normalizer of $\hat{G}$ in $SU(2)$:
\begin{equation}
    N_{SU(2)}(\hat{G}) = \left\{g\in SU(2)\ \middle|\ g\hat{G}g^{-1} = \hat{G}\right\}.
\end{equation}
Conjugating $\Gamma$ by an element of $N_{SU(2)}(\hat{G}_1)\times N_{SU(2)}(\hat{G}_2)$ gives a subgroup with the same projections, which acts on the conifold through a conjugate subgroup of $\SO(q)$. The resulting threefolds are isomorphic, as well as the related BPS quivers, since the representations $\rho_A$ and $\rho_B$ are only conjugated.
In the following we count the Goursat subgroups up to this equivalence, i.e.\ up to the automorphisms of $\hat{G}_1$ and $\hat{G}_2$ induced by their normalizers in $SU(2)$. Besides the inner automorphisms, these are:
\begin{itemize}
    \item for $\mathbb{Z}_m$ ($m\geq3$), the inversion $g\to g^{-1}$, induced by conjugation with the matrix $J$ of eq.~\eqref{Q8 matrices};
    \item for $\hat{D}_n$ ($n\geq3$), the outer automorphism $a\to a$, $b\to ba$, induced by conjugation in $N_{SU(2)}(\hat{D}_n) = \hat{D}_{2n}$;
    \item for $Q_8$ and $\hat{E}_6$, all outer automorphisms, since $N_{SU(2)}(Q_8) = N_{SU(2)}(\hat{E}_6) = \hat{E}_7$;
    \item for $\hat{E}_7$ and $\hat{E}_8$, no outer automorphism, since $N_{SU(2)}(\hat{E}_{7,8}) = \hat{E}_{7,8}$ (their outer automorphisms exchange the defining representation with its Galois conjugate).
\end{itemize}
The possible common quotients are determined by the quotients of the finite subgroups of $SU(2)$:
\begin{equation}\label{tab: quotients}
    \begin{array}{ll}
        \hat{G} & Q = \hat{G}/N \\
        \hline
        \mathbb{Z}_m & \mathbb{Z}_d\,,\ \ d\mid m \\
        \hline
        \hat{D}_n & 1\,,\ \ \mathbb{Z}_2\,,\ \ D_k\,,\ \ k\mid n\ \text{and}\ k\geq2\,,\ \ \hat{D}_j\,,\ \ j\mid n\ \text{and}\ n/j\text{ odd} \\
        \hline
        \hat{E}_6 & 1\,,\ \ \mathbb{Z}_3\,,\ \ A_4\,,\ \ \hat{E}_6 \\
        \hline
        \hat{E}_7 & 1\,,\ \ \mathbb{Z}_2\,,\ \ S_3\,,\ \ S_4\,,\ \ \hat{E}_7 \\
        \hline
        \hat{E}_8 & 1\,,\ \ A_5\,,\ \ \hat{E}_8
    \end{array}
\end{equation}
where $D_k$ is the dihedral group of order $2k$, with $D_2\cong\mathbb{Z}_2\times\mathbb{Z}_2$ and $D_3\cong S_3$, and $\hat{D}_j$ is the binary dihedral group of order $4j$, with $\hat{D}_1\cong\mathbb{Z}_4$ and $\hat{D}_2\cong Q_8$. To count the inequivalent Goursat subgroups, we sum over the common quotients $Q$ of table~\eqref{tab: quotients}. For each of them, we count the pairs $(N_1,N_2)$ with:
\begin{equation}
  \hat{G}_1/N_1\cong\hat{G}_2/N_2\cong Q,   
\end{equation}
and the gluings $\phi$ between the two quotients, up to the automorphisms induced by the normalizers listed above. This gives the following closed formulae:
\begin{equation}\label{Goursat closed}
\begin{split}
    P(\mathbb{Z}_n\times\mathbb{Z}_m) &= \left\lfloor\tfrac{\gcd(n,m)}{2}\right\rfloor+1\,,\\
    P(\hat{D}_n\times\hat{D}_m) &= 1+w_n\,w_m+\sum_{\substack{k\mid\gcd(n,m)\\ k\geq2}}c_k+\sum_{\substack{j\mid\gcd(n,m)\\ n/j,\ m/j\text{ odd}}}\hat{c}_j\,,\\
    P(\hat{D}_n\times\mathbb{Z}_m) &= 1+w_n\,\delta_{2\mid m}+\delta_{4\mid m}\,\delta_{2\nmid n}\,,\qquad P(\hat{D}_n\times\hat{E}_7) = 1+w_n+\delta_{3\mid n}\,,\\
    P(\mathbb{Z}_n\times\hat{E}_6) &= 1+\delta_{3\mid n}\,,\qquad P(\mathbb{Z}_n\times\hat{E}_7) = 1+\delta_{2\mid n}\,.
\end{split}
\end{equation}
Here $\delta_{2\mid m} = 1$ if $m$ is even and $0$ otherwise (with the same convention for the other divisibility subscripts), and the multiplicities counting the inequivalent gluings along $Q = \mathbb{Z}_2$, $D_k$ and $\hat{D}_j$ read:\footnote{The coefficient $w_n$ counts the inequivalent normal subgroups of $\hat{D}_n$ with quotient $\mathbb{Z}_2$. For $n\geq4$ even there are three of them, which are $\langle a\rangle$, $\langle a^2,b\rangle$ and $\langle a^2,ab\rangle$, where the last two are exchanged by $b\to ba$. For $n$ odd only $\langle a\rangle$ exists, while for $Q_8$ all three are exchanged by $\hat{E}_7$. Analogously, when one factor is $Q_8$, its normalizer $\hat{E}_7$ identifies the two gluings along $D_2$ and along $\hat{D}_2$, reducing $c_2$ and $\hat{c}_2$ from $2$ to $1$.}
\begin{align}
\begin{gathered}
    w_n = \begin{cases}
        2\,, & n\geq4\text{ even}\,\\
        1\,, & n\text{ odd or }n=2\,
    \end{cases}
    \qquad
    c_k = \begin{cases}
        \frac12\varphi_E(k)\,, & k\geq3\,\\
        2\,, & k=2\text{ and }n,m\neq2\,\\
        1\,, & k=2\text{ and }2\in\{n,m\}\,
    \end{cases}
    \\
    \qquad
    \hat{c}_j = \begin{cases}
        \frac12\varphi_E(2j)\,, & j\geq3\,\\
        2\,, & j=2\text{ and }n,m\neq2\,\\
        1\,, & j=1\,,\text{ or }j=2\text{ with }2\in\{n,m\}\,
    \end{cases}
\end{gathered}
\end{align}
where $\varphi_E$ is Euler's totient function. In all remaining cases, namely $\hat{D}_n\times\hat{E}_6$, $\hat{D}_n\times\hat{E}_8$, $\mathbb{Z}_n\times\hat{E}_8$ and the products of two distinct exceptional groups, the two factors share no non-trivial quotient, and only the direct product arises. We verified eq.~\eqref{Goursat closed} in GAP via \texttt{SubdirectProducts} by computing the $N_{SU(2)}(\hat{G}_1)\times N_{SU(2)}(\hat{G}_2)$ orbits for $\hat{D}_n\times\hat{D}_m$ and $\mathbb{Z}_n\times\mathbb{Z}_m$ ($2\leq n\leq m\leq8$), for $\hat{D}_n\times\mathbb{Z}_m$ and $\hat{D}_n\times\hat{E}_{6,7,8}$ ($n\leq6$, $m\leq8$), and for $\mathbb{Z}_n\times\hat{E}_{6,7,8}$ ($n\leq12$).

\subsubsection*{Cyclic and binary dihedral groups}
For $\mathbb{Z}_n\times\mathbb{Z}_m$, every divisor $d$ of $\gcd(n,m)$ corresponds to the common quotient $Q = \mathbb{Z}_d$, and the gluings are labeled by the automorphisms $u\to\ell u$ of $\mathbb{Z}_d$, with $\gcd(\ell,d) = 1$. Since the inversion is realized by conjugation, $\ell$ and $-\ell$ give the same orbifold. Hence, $d\geq3$ gives $\frac12\varphi_E(d)$ inequivalent subgroups, while $d = 1,2$ give one subgroup each, with:
\begin{equation}\label{Goursat cyclic}
    |\Gamma| = \frac{nm}{d}\,,\qquad\Gamma\cong\mathbb{Z}_{\operatorname{lcm}(n,m)}\times\mathbb{Z}_{\gcd(n,m)/d}\,.
\end{equation}
For instance, the orbifold by $\mathbb{Z}_5$ with 
\begin{equation}
  (L,R) = (\mathrm{diag}(\zeta_5,\zeta_5^{-1}),\mathrm{diag}(\zeta_5^2,\zeta_5^{-2}))  
\end{equation}
of section~\ref{sec: anomalies} corresponds to $d = 5$ and $\ell = \pm2$.

For the binary dihedral groups, the number of inequivalent Goursat subgroups depends on the common divisors of $n$ and $m$. Its values for $2\leq n\leq m\leq8$ are:
\begin{equation}\label{tab: DD counts}
    \begin{array}{c|ccccccc}
        n\backslash m & 2 & 3 & 4 & 5 & 6 & 7 & 8 \\
        \hline
        2 & 4 & 2 & 4 & 2 & 5 & 2 & 4 \\
        3 &  & 5 & 3 & 3 & 4 & 3 & 3 \\
        4 &  &  & 10 & 3 & 7 & 3 & 8 \\
        5 &  &  &  & 7 & 3 & 3 & 3 \\
        6 &  &  &  &  & 13 & 3 & 7 \\
        7 &  &  &  &  &  & 9 & 3 \\
        8 &  &  &  &  &  &  & 14
    \end{array}
\end{equation}
For instance, $Q_8\times Q_8$ has four inequivalent Goursat subgroups, one for each common quotient: $Q = Q_8$, giving the diagonal subgroup of order 8 of section~\ref{sec: diagonal}, $Q = \mathbb{Z}_2\times\mathbb{Z}_2$, of order 16, $Q = \mathbb{Z}_2$, of order 32, and $Q = 1$, giving the direct product of section~\ref{sec: Q8xQ8}. Similarly, $\hat{D}_3\times\hat{D}_3$ has five inequivalent Goursat subgroups, one for each common quotient $Q = \hat{D}_3$, $S_3$, $\mathbb{Z}_4$, $\mathbb{Z}_2$ and $1$, of order 12, 24, 36, 72 and 144, respectively, and for $n = m = p$ an odd prime eq.~\eqref{Goursat closed} gives $P = p+2$. Note that for $n = m$ the exchange of the two factors maps the conifold to itself, and identifies some further orbifolds. For instance, it reduces the 10 inequivalent subgroups of $\hat{D}_4\times\hat{D}_4$ to 9.

\subsubsection*{Exceptional groups}
For the products of the binary polyhedral groups of type $E$, the inequivalent Goursat subgroups are listed in table~\eqref{tab: Goursat EE}, together with their isomorphism type as given by GAP, in which $\rtimes$ denotes a semidirect product whose action we do not specify. The column $\#$ counts the inequivalent subgroups with the given common quotient. For $\hat{E}_6\times\hat{E}_6$ each common quotient gives a single orbifold, since all the automorphisms of $\hat{E}_6$ are realized by conjugation in $\hat{E}_7$. For $\hat{E}_7\times\hat{E}_7$ and $\hat{E}_8\times\hat{E}_8$, instead, the gluings along $\hat{E}_7$, $\hat{E}_8$ and $A_5$ come in two inequivalent versions, related by the outer automorphism which exchanges the defining representation with its Galois conjugate. Moreover, since every isomorphism maps $-\mathbbm{1}$ to $-\mathbbm{1}$, all the groups of table~\eqref{tab: Goursat EE} contain the element $c \in \mathcal{K}$, so that the corresponding lifts are non-faithful.
\begin{equation}\label{tab: Goursat EE}
    \begin{array}{ccccl}
        \hat{G}_1\times\hat{G}_2 & Q & |\Gamma| & \# & \Gamma\cong \\
        \hline
        \hat{E}_6\times\hat{E}_6 & \hat{E}_6 & 24 & 1 & \hat{E}_6\ \text{(diagonal, section~\ref{sec: diagonal})} \\
         & A_4 & 48 & 1 & \hat{E}_6\times\mathbb{Z}_2\ \text{(section~\ref{sec: Goursat})} \\
         & \mathbb{Z}_3 & 192 & 1 & (Q_8\times Q_8)\rtimes\mathbb{Z}_3 \\
         & 1 & 576 & 1 & \hat{E}_6\times\hat{E}_6\ \text{(section~\ref{sec: E6xE6})} \\
        \hline
        \hat{E}_6\times\hat{E}_7 & 1 & 1152 & 1 & \hat{E}_6\times\hat{E}_7 \\
        \hline
        \hat{E}_6\times\hat{E}_8 & 1 & 2880 & 1 & \hat{E}_6\times\hat{E}_8 \\
        \hline
        \hat{E}_7\times\hat{E}_7 & \hat{E}_7 & 48 & 2 & \hat{E}_7\ \text{(diagonal)} \\
         & S_4 & 96 & 1 & \hat{E}_7\times\mathbb{Z}_2 \\
         & S_3 & 384 & 1 & Q_8\rtimes\hat{E}_7 \\
         & \mathbb{Z}_2 & 1152 & 1 & \hat{E}_6\rtimes\hat{E}_7 \\
         & 1 & 2304 & 1 & \hat{E}_7\times\hat{E}_7 \\
        \hline
        \hat{E}_7\times\hat{E}_8 & 1 & 5760 & 1 & \hat{E}_7\times\hat{E}_8 \\
        \hline
        \hat{E}_8\times\hat{E}_8 & \hat{E}_8 & 120 & 2 & \hat{E}_8\ \text{(diagonal)} \\
         & A_5 & 240 & 2 & \hat{E}_8\times\mathbb{Z}_2 \\
         & 1 & 14400 & 1 & \hat{E}_8\times\hat{E}_8
    \end{array}
\end{equation}

\subsection{Diagonal Goursat subgroups and cDV singularities}\label{sec: diagonal}

Here we consider the diagonal Goursat subgroups of section~\ref{sec: Goursat table}, obtained by gluing two copies of a binary polyhedral group $\hat{G}$ along the whole group, $Q = \hat{G}$, with $\phi$ the identity:
\begin{equation}\label{diagonal Goursat}
    \Gamma = \left\{(h,h)\ \middle|\ h\in\hat{G}\right\}\cong\hat{G}\,,
\end{equation}
so that both doublets transform in the defining representation, $\rho_A = \rho_B = \rho$. We consider explicitly $\hat{G} = Q_8$ and $\hat{G} = \hat{E}_6$. In both cases $\Gamma$ contains $c$, entailing that the group trivially acting on the geometry is:
\begin{equation}
  \mathcal{K} = \langle c\rangle\cong\mathbb{Z}_2.   
\end{equation}
Then the group $\hat{\Gamma} = \hat{G}/\mathbb{Z}_2$ acts on the conifold as $M\to hMh^T$, where we have $\hat{\Gamma}\cong\mathbb{Z}_2\times\mathbb{Z}_2$ for the case of $Q_8$, and $\hat{\Gamma}\cong A_4$ for $\hat{E}_6$.

In order to extract the Betti numbers of the orbifolded geometry, we use the fact that every non-trivial element $(h,h)$ has $\operatorname{spec}L = \operatorname{spec}R$, and that it fixes two lines in the fiber, of type $(d_u,d_v) = (1,1)$ and with age one. For the elements of order four, such as $(I,I)$, the centralizer contains $(J,J)$, which anticommutes with $(I,I)$ and exchanges the two lines, in such a way that each class gives a single sector. For the elements of order three, such as $(S,S)$ and $(S^2,S^2)$, the two lines produce two distinct sectors, as for the Goursat group of section~\ref{sec: Goursat}. There are no compact sectors, and therefore we find that the Betti numbers are:
\begin{equation}\label{diagonal ranks}
\begin{split}
    Q_8:&\quad|\mathcal{S}_1^{\text{nc}}| = 3\,,\qquad b_2 = 4\,,\quad b_4 = 0\,,\qquad r = 0\,,\quad f = 4\,,\\
    \hat{E}_6:&\quad|\mathcal{S}_1^{\text{nc}}| = 1+2+2 = 5\,,\qquad b_2 = 6\,,\quad b_4 = 0\,,\qquad r = 0\,,\quad f = 6\,.
\end{split}
\end{equation}

We can now concretely identify the threefolds $\mathcal{C}/\hat{\Gamma}$. Computing the $\hat{\Gamma}$-invariant ring on the conifold (for instance with \texttt{Singular}), we obtain the following hypersurfaces in $\mathbb{C}^4$:
\begin{equation}\label{diagonal cDV}
\begin{split}
    Q_8:&\quad x^2 = y z\left(w^2 - y - z\right),\\
    \hat{E}_6:&\quad x^2 = w^4 y^2 - 4 y^3 - 4 w^6 z^2 + 18 w^2 y z^2 - 27 z^4\,,
\end{split}
\end{equation}
which are written in terms of invariant coordinates $(x,y,z,w)$ on $\mathbb{C}^4$. Setting $w = 0$ reduces eq.~\eqref{diagonal cDV} to $x^2 + y z(y+z) = 0$ and $x^2 + 4y^3 + 27z^4 = 0$ respectively, i.e.\ to the $D_4$ and $E_6$ surface singularities. Hence the two threefolds are compound Du Val (cDV) singularities of type $cD_4$ and $cE_6$, respectively. In particular, no crepant divisor lies over the origin \cite{reid1983minimal}, compatibly with the fact that these are rank 0 theories.\\
 
\begin{figure}[H]
    \centering
    \begin{tikzpicture}[scale=0.8,
        gauge1/.style={circle, draw, minimum size=8.5mm, inner sep=0pt, fill=blue!10, thick, font=\footnotesize},
        gauge2/.style={circle, draw, minimum size=8.5mm, inner sep=0pt, fill=red!10, thick, font=\footnotesize},
        Aarrow/.style={->, thick, >=stealth, blue},
        Barrow/.style={->, thick, >=stealth, red}
    ]
    \node[gauge2] (c) at (0,0) {$\mathbf{2}$};
    \node[gauge1] (l1) at (135:2.3) {$\mathbf{1}_{++}$};
    \node[gauge1] (l2) at (45:2.3) {$\mathbf{1}_{+-}$};
    \node[gauge1] (l3) at (-45:2.3) {$\mathbf{1}_{-+}$};
    \node[gauge1] (l4) at (-135:2.3) {$\mathbf{1}_{--}$};
    \foreach \l in {l1,l2,l3,l4} {
        \draw[Aarrow] (\l) to[bend left=15] (c);
        \draw[Barrow] (c) to[bend left=15] (\l);
    }
    \node at (0,-3.2) {(a)};

    \begin{scope}[xshift=7.6cm]
        \node[gauge1] (t) at (0,0) {$\mathbf{3}$};
        \node[gauge2] (s1) at (0:2.1) {$\mathbf{2}$};
        \node[gauge1] (r1) at (0:4.2) {$\mathbf{1}$};
        \node[gauge2] (s2) at (120:2.1) {$\mathbf{2}'$};
        \node[gauge1] (r2) at (120:4.2) {$\mathbf{1}'$};
        \node[gauge2] (s3) at (240:2.1) {$\mathbf{2}''$};
        \node[gauge1] (r3) at (240:4.2) {$\mathbf{1}''$};
        \foreach \r/\s in {t/s1, t/s2, t/s3, r1/s1, r2/s2, r3/s3} {
            \draw[Aarrow] (\r) to[bend left=15] (\s);
            \draw[Barrow] (\s) to[bend left=15] (\r);
        }
        \node at (0,-4.4) {(b)};
    \end{scope}
    \end{tikzpicture}
    \caption{One of the two isomorphic components of the McKay quiver for the diagonal Goursat subgroups of (a) $Q_8\times Q_8$ and (b) $\hat{E}_6\times\hat{E}_6$. Nodes of type 1 (blue) carry the non-spinorial representations, and nodes of type 2 (red) the spinorial ones. Every edge of the affine $D_4$ and $E_6$ Dynkin diagrams carries a pair of opposite arrows, one $A$-arrow (blue) and one $B$-arrow (red).}
    \label{fig: diagonal quivers}
\end{figure}
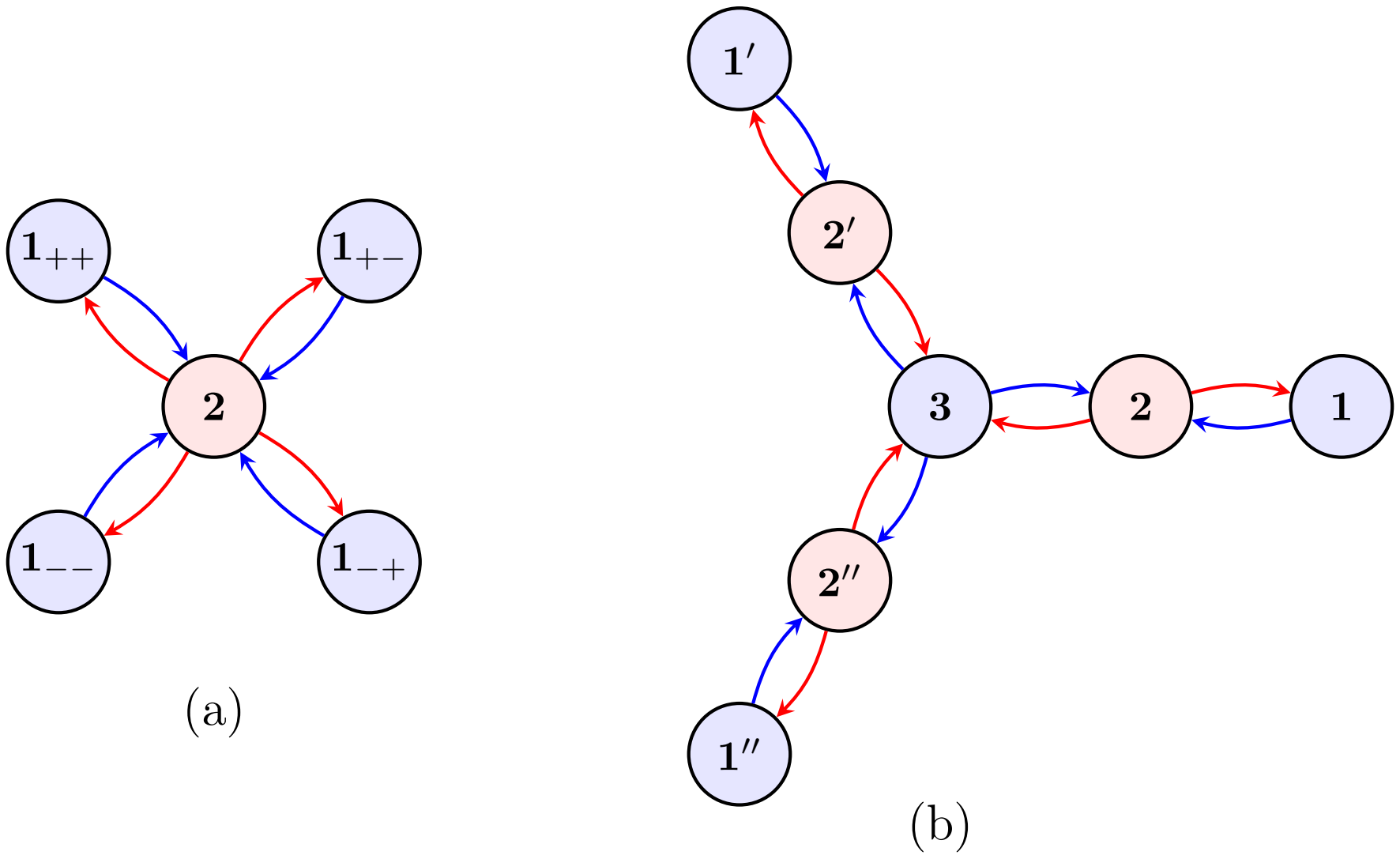

From the point of view of the BPS quiver, with $\rho_A = \rho_B = \rho$, every edge of the affine Dynkin diagram of $\hat{G}$ carries a pair of opposite arrows, namely one $A$-arrow and one $B$-arrow (figure~\ref{fig: diagonal quivers}). Hence $\mathcal{B} = 0$, the related defect group is trivial, and eqs.~\eqref{nodes formula} and~\eqref{rank B formula} give:
\begin{equation}
 r = 0,\quad\quad f = |I|-1,    
\end{equation}
matching eq.~\eqref{diagonal ranks}.

The relation with $\mathcal{N}=2$ quivers can be made clear adopting the point of view of the superpotential. Consider rewriting the conifold superpotential~\eqref{eq: conifold W} as:
\begin{equation}\label{W conifold mu}
    W = \frac12\left[\mathrm{tr}\left(\epsilon^{ij}A_iB_j\right)^2 - \mathrm{tr}\left(\epsilon^{ij}B_iA_j\right)^2\right].
\end{equation}
Then both $\epsilon^{ij}A_iB_j$ and $\epsilon^{ij}B_iA_j$ are invariant under the diagonal action~\eqref{diagonal Goursat}. Applying the Chan-Paton projection in \eqref{eq: CP projection} they become block-diagonal, and each block gives the moment map $\mu_k$ at node $k$ of the affine Dynkin diagram. Picking a normalization of the arrows such that $\sum_k\mathrm{tr}\,\mu_k = 0$, we obtain:
\begin{equation}\label{W diagonal}
    W = \sum_{k\in I}\frac{1}{2\,\chi_k(-\mathbbm{1})}\,\mathrm{tr}\,\mu_k^2\,,
\end{equation}
where $\chi_k(-\mathbbm{1}) = \pm d_k$ is the character of $\rho_k$ on the central element (with the opposite overall sign in the second component).

In terms of D3-branes probing $\mathbb{C}^2/\hat{G}\times\mathbb{C}$, eq.~\eqref{W diagonal} is obtained from the parent $\mathcal{N}=2$ affine quiver theory~\cite{Douglas:1996sw}, with superpotential 
\begin{equation}
  W_{\mathcal{N}=2} = \sum_k\mathrm{tr}\,\Phi_k\mu_k,  
\end{equation}
by turning on adjoint mass terms of the form:
\begin{equation}
 -\frac12\sum_k m_k\,\mathrm{tr}\,\Phi_k^2    
\end{equation}
with $m_k = \chi_k(-\mathbbm{1})$ (which automatically satisfy $\sum_k d_k m_k = 0$) and integrating out $\Phi_k = \mu_k/m_k$. 
The diagonal orbifolds of the conifold are therefore mass deformations of $\mathbb{C}^2/\hat{G}\times\mathbb{C}$, generalizing the Klebanov-Witten deformation for $\hat{G} = \mathbb{Z}_2$ \cite{Klebanov:1998hh}. This also explains the geometry. On the moduli space of a D3-brane, the F-terms of the bifundamentals of the $\mathcal{N}=2$ quiver force $\Phi_k = \phi\,\mathbbm{1}$ at every node, with a common $\phi\in\mathbb{C}$, and the F-terms of $\Phi_k$ then give:
\begin{equation}
  \mu_k = m_k\,\phi\,\mathbbm{1}\,,\qquad m_k = \chi_k(-\mathbbm{1})\,.
\end{equation}
At fixed $\phi$, these are the complex moment map equations of Kronheimer's construction \cite{Kronheimer1989TheCO} with parameters $(m_k\phi)_k$, which satisfy $\sum_k d_k m_k\phi = 0$. The D3-brane moduli space at fixed $\phi$ is therefore a deformation of $\mathbb{C}^2/\hat{G}$. As $\phi$ varies, these deformations form a one-parameter family, whose total space has a Du Val singularity of type $\hat{G}$ over $\phi = 0$: this is the cDV threefold of eq.~\eqref{diagonal cDV}. Since the vector $(m_k)$ is orthogonal to some of the roots, the deformed surfaces at $\phi\neq0$ remain singular, consistently with the non-compact sectors found above.

\subsection{Examples}\label{sec: further examples}

We conclude this section with three classes of examples, for which we only report the results. In all cases the counting of sectors of section~\ref{sec: small resolution} and the BPS quiver give the same values of $r$ and $f$.

\subsubsection*{Goursat subgroups of $Q_8\times Q_8$ and $\hat{E}_6\times\hat{E}_6$}\label{sec: Q8xQ8}\label{sec: E6xE6} The inequivalent Goursat subgroups of $Q_8\times Q_8$ and $\hat{E}_6\times\hat{E}_6$ are labeled by the common quotient $Q$, and they yield:
\begin{equation}\label{tab: gluing}
    \begin{array}{cccccccc}
        \hat{G}_1\times\hat{G}_2 & Q & |\Gamma| & |\mathcal{S}_1^{\mathbb{P}^1}| & |\mathcal{S}_1^{\text{pt}}| & |\mathcal{S}_1^{\text{nc}}| & |\mathcal{S}_2| & (r,f) \\
        \hline
        Q_8\times Q_8 & 1 & 64 & 4 & 3 & 9 & 3 & (7,10) \\
         & \mathbb{Z}_2 & 32 & 2 & 1 & 6 & 1 & (3,7) \\
         & \mathbb{Z}_2\times\mathbb{Z}_2 & 16 & 1 & 0 & 6 & 0 & (1,7) \\
         & Q_8 & 8 & 0 & 0 & 3 & 0 & (0,4) \\
        \hline
        \hat{E}_6\times\hat{E}_6 & 1 & 576 & 6 & 13 & 9 & 13 & (19,10) \\
         & \mathbb{Z}_3 & 192 & 2 & 3 & 7 & 3 & (5,8) \\
         & A_4 & 48 & 1 & 2 & 6 & 2 & (3,7) \\
         & \hat{E}_6 & 24 & 0 & 0 & 5 & 0 & (0,6)
    \end{array}
\end{equation}
All these groups contain $c$, and their quivers split into two isomorphic components, with $2r+f+1$ nodes, $\operatorname{rank}\mathcal{B} = 2r$ and trivial defect group. The rank of the engineered theory decreases as the gluing grows, while the flavor rank is much less sensitive to it. The gluings along $A_4$ and $\hat{E}_6$ are the examples of sections~\ref{sec: Goursat} and~\ref{sec: diagonal}, while the group
\begin{equation}
    Q_8\times_{\mathbb{Z}_2\times\mathbb{Z}_2}Q_8 = \left\{(h,\pm h)\ \middle|\ h\in Q_8\right\}
\end{equation}
has the same action on the conifold as the $\mathbb{Z}_2^3$ orbifold of section~\ref{sec: E7 Seiberg}. The two lifts differ by the baryonic rescaling $(L,R)\to(iL,-iR)$, which maps for instance $(I\sigma,I\sigma) = (-iJ,-iJ)$ to $(J,-J)$.

\subsubsection*{Seiberg's rank-one theories} 
Several Goursat subgroups engineer theories of rank one, which can be identified from their flavor rank \cite{Seiberg:1996bd,Morrison:1996xf,DeWolfe:1999hj,Jefferson:2018irk}. We display them in the following Table:
\begin{equation}\label{tab: rank one}
    \begin{array}{cccccc}
        \Gamma & \text{generators} & \hat{\Gamma} & \left(|\mathcal{S}_1^{\mathbb{P}^1}|,|\mathcal{S}_1^{\text{pt}}|,|\mathcal{S}_1^{\text{nc}}|\right) & (r,f) & \text{theory} \\
        \hline
        \mathbb{Z}_2\times\mathbb{Z}_2 & (-\mathbbm{1},\mathbbm{1}),\ (\mathbbm{1},-\mathbbm{1}) & \mathbb{Z}_2 & (1,0,0) & (1,1) & E_1 \\
        \hat{D}_3\times_{\mathbb{Z}_4}\mathbb{Z}_4 & (a,-\mathbbm{1}),\ (J,I) & S_3 & (0,1,2) & (1,3) & E_3 \\
        \hat{D}_4\times_{\hat{D}_4}\hat{D}_4 & (a,-a),\ (J,J) & D_4 & (0,1,3) & (1,4) & E_4 \\
        \mathbb{Z}_4\times_{\mathbb{Z}_2}\mathbb{Z}_4 & (I,I),\ (\mathbbm{1},-\mathbbm{1}) & \mathbb{Z}_2^2 & (1,0,4) & (1,5) & E_5 \\
        \hat{D}_6\times_{\hat{D}_6}\hat{D}_6 & (a,-a),\ (J,J) & D_6 & (0,1,5) & (1,6) & E_6 \\
        Q_8\times_{\mathbb{Z}_2^2}Q_8 & (I,I),\ (J,J),\ (\mathbbm{1},-\mathbbm{1}) & \mathbb{Z}_2^3 & (1,0,6) & (1,7) & E_7
    \end{array}
\end{equation}
where $a$ is the generator~\eqref{Dn hat generators} of $\hat{D}_n$, with $\zeta = e^{i\pi/n}$ and $n = 3,4,6$, respectively. In all cases $\Gamma$ is a Goursat subgroup of the product of two finite subgroups of $SU(2)$, acting on the two doublets as specified by the generators. For instance, for $E_4$ and $E_6$ we have:
\begin{equation}
  \Gamma = \{(h,\chi(h)h)\,|\,h\in\hat{D}_n\},   
\end{equation}
where $\chi$ is the character of $\hat{D}_n$ with $\chi(a) = -1$ and $\chi(b) = 1$, showing that two copies of $\hat{D}_n$ are glued along the automorphism $a\to-a$. Hence $\rho_A$ is the defining representation of $\hat{D}_n$, while $\rho_B = \chi\otimes\rho_A$ is the two-dimensional representation sitting at the opposite end of the affine $D_{n+2}$ diagram: this is different with respect to the diagonal subgroup we have studied in section~\ref{sec: diagonal}, for which $\rho_A = \rho_B$. This is the reason why the two orbifolds have different ranks: for $\rho_A = \rho_B$ every edge carries a pair of opposite arrows and $\mathcal{B} = 0$, while here the $A$- and $B$-arrows connect different nodes.

\subsubsection*{A non-trivial defect group} 
When the groups acting on the two doublets do not share the central element, the lift can be faithful and the defect group non-trivial. As an example, consider the direct product:
\begin{equation}
 \Gamma = Q_8\times\mathbb{Z}_3,    
\end{equation}
with $Q_8$ acting on $A$ and:
\begin{equation}
  \mathbb{Z}_3 = \langle\mathrm{diag}(\omega,\omega^{-1})\rangle,\quad \text{with: }\omega = e^{2\pi i/3},   
\end{equation}
acting on $B$. Since $\mathbb{Z}_3$ does not contain $-\mathbbm{1}$, the kernel $\mathcal{K}$ is trivial and $\hat{\Gamma}\cong\Gamma$, of order 24. We find:
\begin{equation}\label{Q8xZ3 data}
\begin{gathered}
    |\mathcal{S}_1^{\mathbb{P}^1}| = 5\,,\qquad|\mathcal{S}_1^{\text{pt}}| = |\mathcal{S}_2| = 9\,,\qquad|\mathcal{S}_1^{\text{nc}}| = 0\,,\\
    r = 14\,,\qquad f = 1\,,\qquad\mathbb{D} = \left(\mathbb{Z}_2\oplus\mathbb{Z}_2\oplus\mathbb{Z}_3\right)^{\oplus2},
\end{gathered}
\end{equation}
and the quiver is connected, with 30 nodes and $\operatorname{rank}\mathcal{B} = 28$. The singularity is isolated, since there are no non-compact sectors, and the defect group has the form $Z\oplus Z$, with $Z = \mathbb{Z}_2^2\times\mathbb{Z}_3$ the product of the centers of $Spin(8)$ and $SU(3)$, which are the gauge groups engineered by $Q_8$ and $\mathbb{Z}_3$ acting on a single doublet in section~\ref{sec: ADE}.

\section{Anomalies of the one-form symmetry from the quiver}\label{sec: anomalies}

Whenever the defect group computed in sections~\ref{sec: M-theory} and~\ref{sec: examples} thanks to the BPS quiver is non-trivial, the 5d SCFT engineered by M-theory on $X = \mathcal{C}/\hat{\Gamma}$ has a discrete one-form symmetry, whose anomalies are encoded in the interaction terms of its symmetry theory (SymTFT) \cite{BenettiGenolini:2020doj,Gukov:2020btk,Apruzzi:2021nmk,Genolini:2022mpi,DelZotto:2024tae,Cvetic:2024dzu,Banerjee:2026sym,Hubner:2026cqt}. In this section we compute these anomalies for the orbifolds of the conifold that we have considered, following the quiver approach of \cite{Chakrabhavi:2026iku}. Employing this philosophy, the anomaly is extracted from the matrix-valued Hilbert series of the path algebra of the brane-probe quiver, without resolving the singularity, and it reproduces the relative $\eta$-invariants of the boundary $\partial X$ \cite{Cvetic:2025lat}. As we will see, for the orbifolds of the conifold this computation offers a simple result: the combination of anomaly coefficients computed by the quiver always vanishes, as a consequence of the fact that the conifold is a quadric hypersurface.

\subsection{The anomaly coefficient from the matrix Hilbert series}

We denote by $B_2$ the background two-form gauge field of the one-form symmetry. For isolated singularities, the anomaly terms of the SymTFT read \cite{Chakrabhavi:2026iku}:
\begin{equation}\label{eq: SymTFT anomaly}
    S_{\text{anom}} = 2\pi\int_{6d}\left(\beta\,B_2\cup B_2\cup B_2+\gamma\,B_2\cup\frac{p_1}{4}\right),
\end{equation}
where the first term is the cubic anomaly of the one-form symmetry and the second one is its mixed anomaly with gravity. The combination
\begin{equation}\label{eq: alpha def}
    \alpha = \beta+\gamma\quad\text{mod }1
\end{equation}
is computed by the relative $\eta$-invariant \cite{Cvetic:2025lat}:
\begin{equation}\label{eq: relative eta}
    \alpha_L = \frac12\left(\eta_L(\partial X)-\eta_\emptyset(\partial X)\right)\quad\text{mod }1\,,
\end{equation}
where $\eta_L(\partial X)$ is the $\eta$-invariant of the Dirac operator on $\partial X$, twisted by the flat line bundle $L$ associated with the symmetry defect, and $\eta_\emptyset(\partial X)$ is the untwisted one.

Note that $\alpha = 0$ does not imply the absence of anomalies, since $\beta$ and $\gamma$ can cancel each other out. In the case of threefolds with non-isolated singularities, eq.~\eqref{eq: SymTFT anomaly} contains additional terms mixing $B_2$ with the flavor symmetry, which are captured by a refined version of $\alpha$, and we refer the reader to \cite{Chakrabhavi:2026iku} for their discussion.

In the work \cite{Chakrabhavi:2026iku} it was shown that $\alpha$ can be computed directly from the quiver gauge theory of D3-branes probing $X$. To see this we assign to every arrow $a$ the scaling dimension $\Delta_a = \frac32R_a$ of the corresponding bifundamental, implying that the superpotential has dimension $\Delta = 3$, and we also introduce the following weighted adjacency matrix:
\begin{equation}
\mathcal{A}(t)_{ij} = \sum_{a\colon i\to j}t^{\Delta_a}.     
\end{equation}
The matrix-valued Hilbert series of the path algebra modulo the F-term relations is then given by:
\begin{equation}\label{eq: Hilbert series}
    H(t) = \left(\mathbbm{1}-\mathcal{A}(t)+t^3\mathcal{A}(t^{-1})^T-t^3\,\mathbbm{1}\right)^{-1},
\end{equation}
where the entry $H_{ij}(t)$ counts the paths from node $i$ to node $j$, modulo the relations, weighted by their scaling dimension. In eq.~\eqref{eq: Hilbert series} the term $\mathcal{A}(t)$ accounts for the arrows, the term $t^3\mathcal{A}(t^{-1})^T$ for the F-term relations $\partial_aW$, and the last term encodes the Calabi-Yau condition. For instance, for $\mathbb{C}^3$ the quiver has a single node with three loops of weight $t$, and eq.~\eqref{eq: Hilbert series} gives the Hilbert series of $\mathbb{C}^3$:
\begin{equation}
    H(t) = \frac{1}{1-3t+3t^2-t^3} = \frac{1}{(1-t)^3}\,.
\end{equation}
We denote by $0$ the node associated with the trivial representation of $\Gamma$. The diagonal entry $H_{00}(t)$ counts the gauge-invariant mesonic operators, and it is the Hilbert series of $X$, while the off-diagonal entries $H_{0i}(t)$ count open paths, and play the role of Hilbert series twisted by the representation $\rho_i$. The anomaly coefficient then reads \cite{Chakrabhavi:2026iku}:
\begin{equation}\label{eq: alpha quiver}
    \alpha_i = \operatorname*{Res}_{t=1}\frac{H_{0i}(t)-H_{00}(t)}{1-t}\quad\text{mod }1\,,
\end{equation}
where $\rho_i$ is a one-dimensional representation of $\Gamma$. Tensoring with $\rho_i$ maps irreducible representations to irreducible representations and, by eq.~\eqref{eq: McKay rule}, this operation preserves the number of arrows between any two nodes. It is therefore a symmetry of the quiver, known as the quantum symmetry, and the node $i$ is the image of the node $0$ under it. The representation $\rho_i$ labels a generator of the one-form symmetry, and we refer to \cite{Dramburg:2025tlb} for additional details.\\
\indent For isolated singularities the leading poles of $H_{0i}(t)$ and $H_{00}(t)$ at $t = 1$ cancel in the difference, which is regular at $t = 1$. Then eq.~\eqref{eq: alpha quiver} reduces to:
\begin{equation}\label{eq: alpha constant}
    \alpha_i = -\left[H_{0i}(t)-H_{00}(t)\right]_{t=1}\quad\text{mod }1\,,
\end{equation}
which means that $\alpha_i$ is determined by the constant part of $H_{0i}(t)-H_{00}(t)$ at $t = 1$. The subtraction of $H_{00}(t)$ removes the universal untwisted contribution, exactly as the subtraction of $\eta_\emptyset$ in the geometric formula.

\subsection{Orbifolds of $\mathbb{C}^3$}

We first recall how expression \eqref{eq: alpha quiver} works for the $\mathbb{C}^3/\Gamma$ setting, where all the bifundamental arrows have $\Delta = 1$. The corresponding Hilbert series reads:
\begin{equation}
    H(t)^{-1} = \mathbbm{1}-\mathcal{A}\,t+\mathcal{A}^Tt^2-t^3\,\mathbbm{1}. 
\end{equation}
In this case the matrix Hilbert series can be written in terms of the characters $\chi_i$ of the group $\Gamma$, generalizing the Molien series \cite{Chakrabhavi:2026iku}:
\begin{equation}\label{eq: Molien}
    H_{ij}(t) = \frac{1}{|\Gamma|}\sum_{g\in\Gamma}\frac{\chi_i(g)\,\chi_j(g^{-1})}{\det\left(\mathbbm{1}-t\,\rho(g)\right)},
\end{equation}
where $\rho$ is the three dimensional representation of $\Gamma$ acting on $\mathbb{C}^3$, up to conventions involving complex conjugation. For $i = 0$ and a one-dimensional $\rho_i$, the contribution of the identity cancels in the difference, and we are left with:
\begin{equation}
    H_{0i}(t)-H_{00}(t) = \frac{1}{|\Gamma|}\sum_{g\neq1}\frac{\chi_i(g^{-1})-1}{\det\left(\mathbbm{1}-t\,\rho(g)\right)}\,.
\end{equation}
When $\Gamma$ acts freely on $\mathbb{C}^3\setminus\{0\}$, every term is finite at $t = 1$, and eq.~\eqref{eq: alpha constant} reproduces the representation-theoretic formula for the twisted $\eta$-invariants of $S^5/\Gamma$~\cite{Degeratu:2001,Degeratu:2009}. As an example, for $\mathbb{C}^3/\mathbb{Z}_3$ with weights $(1,1,1)$ one finds:
\begin{equation}
    H_{00}(t) = \frac{1+7t^3+t^6}{(1-t^3)^3}\,,\qquad H_{01}(t) = \frac{3\,(t+2t^4)}{(1-t^3)^3}\,,
\end{equation}
thus showing that:
\begin{equation}
    \lim_{t\to1}\left(H_{01}(t)-H_{00}(t)\right) = \frac19\,,
\end{equation}
although $H_{00}(t)$ and $H_{01}(t)$ separately diverge at $t = 1$. In this way we obtain that the anomaly coefficient is $\alpha = -\frac19$ mod 1, in agreement with the geometric values $\beta = \frac{1}{18}$ and $\gamma = -\frac16$ \cite{Chakrabhavi:2026iku}.

For free actions, the constant part entering eq.~\eqref{eq: alpha constant} can be expressed in terms of the Dirac pairing alone. Indeed, eq.~\eqref{eq: Molien} shows that only the identity contributes to the poles at $t = 1$, so that:
\begin{equation}
    H(t) = \frac{dd^T}{|\Gamma|}\,\frac{1}{(1-t)^3}+E+O(1-t)\,,\qquad E = \sum_{[g]\neq[1]}\frac{P_{[g]}}{\det\left(\mathbbm{1}-\rho(g)\right)}\,,
\end{equation}
where $d$ is the vector of the dimensions of the irreducible representations and $P_{[g]}$ are the orthogonal projectors on the eigenvectors of $\mathcal{A}$ labeled by the conjugacy classes. Since the eigenvalues of $H(t)^{-1}$ at $t = 1$, namely of:
\begin{equation}
   \mathcal{A}^T-\mathcal{A} = -\mathcal{B}, 
\end{equation}
on the same projectors are $\det(\mathbbm{1}-\rho(g))$, which vanish only for $g = \mathbbm{1}$ when the action is free, the constant term is the Moore-Penrose pseudo-inverse $E = -\mathcal{B}^+$.

The leading pole cancels in $H_{0i}-H_{00}$, since $d_0 = d_i = 1$, and using the antisymmetry of $\mathcal{B}^+$ we obtain:
\begin{equation}\label{eq: alpha pseudo-inverse}
    \alpha_i = \left(\mathcal{B}^+\right)_{0i}\quad\text{mod }1\,.
\end{equation}
Thus, for orbifolds of $\mathbb{C}^3$ with an isolated singularity, the antisymmetrized adjacency matrix $\mathcal{B}$ determines both the one-form symmetry, through the torsion of its cokernel, and the anomaly coefficient $\alpha$, through its pseudo-inverse. We have checked eq.~\eqref{eq: alpha pseudo-inverse} explicitly for several cyclic examples, such as $\mathbb{C}^3/\mathbb{Z}_5$ with weights $(1,1,3)$, for which it produces $\alpha = \pm\frac15$, in agreement with \cite{Chakrabhavi:2026iku}.

\subsection{Orbifolds of the conifold}

We now turn to the orbifolds of the conifold. All the bifundamentals have $R = \frac12$, inherited from the Klebanov-Witten theory \cite{Klebanov:1998hh}, corresponding to $\Delta = \frac34$, and eq.~\eqref{eq: Hilbert series} becomes:
\begin{equation}\label{eq: H conifold}
    H(t) = \left(\mathbbm{1}-\mathcal{A}\,t^{3/4}+\mathcal{A}^Tt^{9/4}-t^3\,\mathbbm{1}\right)^{-1}.
\end{equation}
We take as node $0$ the node $1_0$, associated with the trivial representation at the first gauge node of the parent quiver. As a check, for the conifold itself one finds:
\begin{equation}
 H_{1_01_0}(t) = (1+t^{3/2})/(1-t^{3/2})^3,    
\end{equation}
which is the Hilbert series of the conifold, with mesons of scaling dimension $\frac32$. The quantum symmetry acts on the two sets of nodes separately, since tensoring with a one-dimensional representation $\rho_i$ maps $1_j\to1_{j\otimes i}$, so that the relevant entries are $H_{1_01_i}(t)$.

In analogy with eq.~\eqref{eq: Molien}, the paths from $1_i$ to $1_j$ are counted by the functions on the conifold transforming in the appropriate representation of $\Gamma$. This gives:
\begin{equation}\label{eq: Molien conifold}
    H_{1_i1_j}(t) = \frac{1}{|\Gamma|}\sum_{g\in\Gamma}\chi_i(g)\,\chi_j(g^{-1})\,\frac{1-t^3}{\det\left(\mathbbm{1}-t^{3/2}g_{(4)}\right)}\,,
\end{equation}
where $g_{(4)} = L(g)\otimes R(g)$ is the action of $g$ on the mesons $(x,y,z,w)$, up to complex conjugation conventions, and the numerator accounts for the equation $xy-zw = 0$, which has scaling dimension $3$ and is invariant under $\Gamma$. We have checked eq.~\eqref{eq: Molien conifold} against the inverse of the matrix in eq.~\eqref{eq: H conifold} in several examples. For a one-dimensional $\rho_i$ we then find:
\begin{equation}
    H_{1_01_i}(t)-H_{1_01_0}(t) = \frac{1}{|\Gamma|}\sum_{g\in\Gamma}\left(\chi_i(g^{-1})-1\right)\frac{1-t^3}{\det\left(\mathbbm{1}-t^{3/2}g_{(4)}\right)}\,.
\end{equation}
We now wish to evaluate the terms of this sum at $t = 1$. There are two kinds of elements:
\begin{itemize}
    \item the elements of $\mathcal{K}$ have $g_{(4)} = \mathbbm{1}$, and their denominator vanishes at $t = 1$. However, their coefficient vanishes, since $\chi_i(g) = 1$ for all $g\in\mathcal{K}$ whenever $1_i$ lies in the same connected component as $1_0$;
    \item for all the other elements, the numerator $1-t^3$ vanishes at $t = 1$, while the denominator vanishes only if $g_{(4)}$ has an eigenvalue equal to one. Such an eigenvalue corresponds to a fixed rank-one matrix $M$, namely to a line of the conifold fixed by $g$, which does not exist if $X$ has an isolated singularity.
\end{itemize}
For example, for the case of $\mathcal{C}/\mathbb{Z}_3$ with action given by $(L,R) = (\mathrm{diag}(\omega,\omega^{-1}),\mathbbm{1})$, the generator acts on the mesons with eigenvalues $(\omega,\omega,\omega^2,\omega^2)$, and we get:
\begin{equation}
    \det\left(\mathbbm{1}-g_{(4)}\right) = (1-\omega)^2(1-\omega^2)^2 = 9\,.
\end{equation}
The denominator is finite at $t = 1$, and the contribution of this element vanishes because of the factor $1-t^3$. Hence, if $X$ has an isolated singularity, every term vanishes at $t = 1$, and using eq.~\eqref{eq: alpha constant} we can conclude that:
\begin{equation}\label{eq: alpha conifold}
    \alpha_i = 0\quad\text{mod }1
\end{equation}
for every untwisted orbifold of the conifold with an isolated singularity, and for every generator of its one-form symmetry. The contrast with $\mathbb{C}^3/\Gamma$ is due to the fact that the conifold is a quadric hypersurface: the factor $1-t^3$ coming from its equation suppresses all the twisted sectors at $t = 1$. Geometrically, the quiver prescription of \cite{Chakrabhavi:2026iku} thus predicts that the $\eta$-invariants of $T^{1,1}/\hat{\Gamma}$ twisted by the flat line bundles associated with the one-form symmetry coincide with the untwisted one, modulo 2.

We have checked eq.~\eqref{eq: alpha conifold} by inverting the matrix in eq.~\eqref{eq: H conifold} for all the orbifolds of this work with a non-trivial defect group:
\begin{equation}\label{tab: alpha conifold}
    \begin{array}{ccc}
        \textbf{orbifold} & \textbf{defect group} & \boldsymbol{\alpha} \\
        \hline
        \mathcal{C}/\mathbb{Z}_2,\ M\to-M\ \ (\text{cone over }\mathbb{F}_0) & \mathbb{Z}_2\oplus\mathbb{Z}_2 & 0 \\
        \hline
        \mathcal{C}/\mathbb{Z}_n,\ (L,R) = (\mathrm{diag}(\zeta_n,\zeta_n^{-1}),\mathbbm{1}),\ n = 3,4,5 & \mathbb{Z}_n\oplus\mathbb{Z}_n & 0 \\
        \hline
        \mathcal{C}/\mathbb{Z}_5,\ (L,R) = (\mathrm{diag}(\zeta_5,\zeta_5^{-1}),\mathrm{diag}(\zeta_5^2,\zeta_5^{-2})) & \mathbb{Z}_5\oplus\mathbb{Z}_5 & 0 \\
        \hline
        \mathcal{C}/Q_8\ \ (\text{section~\ref{sec: ADE}}) & (\mathbb{Z}_2\oplus\mathbb{Z}_2)^{\oplus2} & 0 \\
        \hline
        \mathcal{C}/\hat{E}_6,\ \mathcal{C}/\hat{E}_7\ \ (\text{section~\ref{sec: ADE}}) & \mathbb{Z}_3\oplus\mathbb{Z}_3,\ \mathbb{Z}_2\oplus\mathbb{Z}_2 & 0 \\
        \hline
        \mathcal{C}/(Q_8\times\mathbb{Z}_3)\ \ (\text{section~\ref{sec: further examples}}) & \left(\mathbb{Z}_2\oplus\mathbb{Z}_2\oplus\mathbb{Z}_3\right)^{\oplus2} & 0
    \end{array}
\end{equation}
where $\zeta_n = e^{2\pi i/n}$. The remaining orbifolds of sections~\ref{sec: M-theory} and~\ref{sec: examples} have non-isolated singularities and a trivial defect group, and therefore they do not have a one-form symmetry to begin with: the $\mathbb{Z}_2^3$ orbifold of section~\ref{sec: E7 Seiberg}, the Goursat group of section~\ref{sec: Goursat}, the diagonal Goursat subgroups, the Goursat subgroups of $Q_8\times Q_8$ and $\hat{E}_6\times\hat{E}_6$, and the $E_3$, $E_4$, $E_5$ and $E_6$ orbifolds of table~\eqref{tab: rank one}.\\

\indent As an independent check, we compute $\beta$ and $\gamma$ for the cone over $\mathbb{F}_0$ from its crepant resolution, following appendix~A of \cite{Chakrabhavi:2026iku}. The resolution has a single compact divisor $D = \mathbb{F}_0$. Given that $D|_D = K_{\mathbb{F}_0}$, we have:
\begin{equation}
   D\cdot C = K_{\mathbb{F}_0}\cdot C\in2\mathbb{Z} 
\end{equation}
for every compact curve $C\subset\mathbb{F}_0$, and hence $D$ generates the $\mathbb{Z}_2$ one-form symmetry. Its triple self-intersection and its intersection with the first Pontryagin class are:
\begin{equation}
    D^3 = K_{\mathbb{F}_0}^2 = 8\,,\qquad D\cdot p_1 = -2\left(\chi(\mathbb{F}_0)-K_{\mathbb{F}_0}^2\right) = 8\,,
\end{equation}
and one consequently finds:
\begin{equation}\label{F0 beta gamma}
    \beta = \frac{D^3}{6\cdot2^3} = \frac16\,,\qquad\gamma = -\frac{D\cdot p_1}{24\cdot2} = -\frac16\,,
\end{equation}
which gives $\alpha = \beta+\gamma = 0$, in agreement with eq.~\eqref{eq: alpha conifold}. Since on spin manifolds $(\beta,\gamma)$ is only defined up to shifts by $\left(\frac{k}{6},-\frac{k}{6}\right)$, with $k\in\mathbb{Z}$, the values~\eqref{F0 beta gamma} are equivalent to $\beta = \gamma = 0$, and the $\mathbb{Z}_2$ one-form symmetry of the cone over $\mathbb{F}_0$ is free of anomalies. More generally, $\alpha = 0$ can hide separately non-trivial cubic and mixed gravitational anomalies only when $6\gamma\notin\mathbb{Z}$. Extracting $\beta$ and $\gamma$ separately for the higher-rank non-abelian orbifolds of the conifold is left to future work.

\bibliography{draft}

\end{document}